\documentclass[11pt,a4paper]{article}
\usepackage[margin=23mm]{geometry}
\usepackage{setspace}
\usepackage[T1]{fontenc}
\usepackage{lmodern}
\usepackage{graphicx,amsmath,amssymb,amsthm,bm,booktabs,placeins,array}
\usepackage[authoryear,round]{natbib}
\setcitestyle{aysep={},citesep={;}}
\usepackage{caption}
\usepackage[hidelinks]{hyperref}
\hypersetup{pdftitle={A Sign-Guided Lasso for Multi-Response Regression with Correlated Predictors},
pdfauthor={Artur Sepp}}
\newsavebox{\tablebox}
\newcommand{\fitwidth}[1]{\sbox{\tablebox}{#1}\ifdim\wd\tablebox>\linewidth
\resizebox{\linewidth}{!}{\usebox{\tablebox}}\else\usebox{\tablebox}\fi}
\theoremstyle{plain}
\newtheorem{theorem}{Theorem}
\newtheorem{proposition}{Proposition}
\newtheorem{lemma}{Lemma}
\newtheorem{corollary}{Corollary}
\begin{document}
\addtocontents{toc}{\protect\setcounter{tocdepth}{-2}}
\title{A Sign-Guided Lasso for Multi-Response Regression\\[0.15em]with Correlated Predictors}
\author{Artur Sepp\thanks{Corresponding author. Quantitative Analytics, LGT Bank,
Bleicherweg 30, 8002 Zurich, Switzerland.
Email: \href{mailto:artur.sepp@lgt.com}{\texttt{artur.sepp@lgt.com}}.
ORCID: \href{https://orcid.org/0000-0002-7038-1748}{0000-0002-7038-1748}.}\\[0.25em]
\small Quantitative Analytics, LGT Bank, Zurich, Switzerland}
\date{November 2026}
\begingroup
\singlespacing
\maketitle
\endgroup
\begin{abstract}
\normalsize
We develop the sign-guided Lasso for multi-response regression of asset
returns on correlated factors in short samples. A gate pools the
multi-factor evidence on each loading across a learned asset cluster.
It imposes the pooled sign where that evidence is strong and a zero where
it is weak, and a sparse-group Lasso refits the loadings under these
restrictions. We establish when each restriction helps. A single-factor
sign has a different target and can oppose the loading under correlated
factors. We derive the exact Gaussian risk of the gated estimate and prove
it is the feasible gate's local asymptotic risk. For an independent gate,
exclusion beats release exactly when the loading is below its standard
error. In simulations the single-factor rule assigns the wrong sign to
58\% of active loadings where targets conflict, against 0.06\% for the gate. When loadings differ within groups, the gate raises the error
in factor-premium contributions by 13\% on average ($-15\%$ at 60
weak-signal months, $+46\%$ at 120 strong-signal months). Cooperative
Lasso then has lower error. In a 247-ETF backtest, fixing private-equity loadings
at zero leaves annual net gains of 0.28--0.59 percentage points with supplied
premiums (all intervals span zero) and negative differences with trailing premiums.
\end{abstract}

\section{Introduction} \label{sec:intro}

An expected-return forecast from a factor model combines a loading vector
with factor-premium inputs and a declared treatment of residual alpha. Write
$\bm\beta_{k\cdot}=(\beta_{k1},\ldots,\beta_{kM})^\top$ for asset $k$'s
loading vector, so that the loading matrix has row $\bm\beta_{k\cdot}^\top$,
and write the forecast in a common horizon and in excess-return units as
$\mu_k=\bm\beta_{k\cdot}^{\top}\bm\pi+a_k$. A loading error
$\bm\delta_k=\widehat{\bm\beta}_{k\cdot}-\bm\beta_{k\cdot}$ enters this
forecast through the premium-weighted sum $\bm\delta_k^\top\bm\pi$, not
through the reconstruction error of observed returns by which regularized
estimators are usually selected. The two errors need not order estimators
alike, and that difference is the subject of this paper. We study the
setting of our backtest: eleven correlated factors, 60 to 120 monthly
observations and 247 assets.

We regularize the loadings with the sign-guided Lasso, which takes its
signs from the multi-factor regression, the regression of an asset's
returns on all factors together.
Its gate pools the evidence of that regression on each loading across a
learned cluster of assets, and converts
it into a sign restriction where the pooled evidence is strong and into an
exclusion where it is weak. A sparse-group Lasso then refits asset-specific
magnitudes under those restrictions with chronological tuning.

Consider an equity fund with population loadings $1$ on a market factor and
$0.3$ on a value factor, where the two standardized factors have correlation
$-0.5$. The single-factor slope, from the regression on the value factor
alone, is $0.3-0.5=-0.2$, whereas the loading is $0.3$. A nonpositive sign
restriction derived from the single-factor slope excludes the true
loading. For a positive value premium it also restricts that factor's forecast
contribution to the wrong side of zero. More observations cannot
remove the difference between the single-factor and multi-factor targets.

We report three outcomes of a loading estimator: the reconstruction of
returns given observed factors, the expected-return forecast from premium
inputs available at the decision date, and portfolio performance under
fixed accounting rules.

Pooling loading information across similar assets is established practice.
\citet{Vasicek:1973} and \citet{Blume:1975} shrink market betas toward a
cross-sectional mean, \citet{Frazzini+Pedersen:2014} shrink them toward one,
\citet{Cosemans+etal:2016} shrink them toward a prior built from firm
fundamentals, and \citet{Welch:2022} winsorizes the returns that enter the
beta regression. \citet{Bonhomme+Manresa:2015} and
\citet{Su+Shi+Phillips:2016} estimate latent groups of panel units that
share time effects or slope coefficients, and \citet{Fan+Furger+Xiu:2016}
use industry classifications to threshold the residual covariance of a
factor model. These approaches pool magnitudes or covariances. We pool the
evidence on the sign of a loading and leave its magnitude to the asset.

The univariate-guided Lasso (UniLasso) of
\citet{Chatterjee+Hastie+Tibshirani:2025} takes the sign of each single-factor
regression as the restriction, sign-constrained least squares
\citep{Sharpe:1992,Meinshausen:2013,Slawski+Hein:2013} takes signs as supplied, and
cooperative Lasso \citep{Chiquet+Grandvalet+Charbonnier:2012} rewards
directional coherence through the penalty.
\citet{Campbell+Thompson:2008} restrict coefficient signs in predictive
regressions of the equity premium.
\citet{Fan+Lv:2008} screen each
predictor by its own correlation with the response before a penalized fit. The refit we use
is a sparse-group Lasso \citep{Yuan+Lin:2006,Simon+etal:2013}, for which
\citet{Babii+Ghysels+Striaukas:2022} give oracle inequalities in time-series
regressions. Its groups come from a clustering of the responses, in the
spirit of the cluster-based penalties of \citet{Buhlmann+etal:2013} and the
structured multi-response penalties of \citet{Obozinski+Taskar+Jordan:2010},
\citet{Rothman+Levina+Zhu:2010} and \citet{Kim+Xing:2012}. Relative to this
work, the sign-guided Lasso replaces the single-factor sign target of
UniLasso by the multi-factor target, and pools the screening statistic
across a learned group where these methods treat each response alone.
The single-factor sign-guided Lasso, our comparator in both studies, takes
each sign from the pooled regression on that factor alone and is otherwise
the same procedure.

A gate followed by a refit is a pretest estimator. The exact risk of pretest
estimators in the Gaussian linear model is classical
\citep{Judge+Bock:1983,Magnus+Durbin:1999,Danilov+Magnus:2004}, and
\citet{Hjort+Claeskens:2003} and \citet{Leeb+Potscher:2005} study estimators
after model selection along local parameter sequences.
\citet{Knight+Fu:2000} give the limit law of Lasso-type estimators and
\citet{Andrews:1999} that of estimators with a parameter on a boundary. We
treat a gate whose test statistic is pooled across responses:
Section~\ref{sec:theory} gives its exact Gaussian risk and shows that the
same risk is the limit for the feasible gate. For an independent gate, our crossover reduces to the
mean-squared-error criterion of \citet{ToroVizcarrondo+Wallace:1968}
for a single zero restriction. On the
decision side,
\citet{Jorion:1986}, \citet{Kan+Zhou:2007} and
\citet{DeMiguel+Garlappi+Uppal:2009} measure the cost of estimation error
in portfolio choice, and \citet{Granger+Pesaran:2000} argue that a forecast
is judged by the decision loss it induces.
\citet{Kozak+Nagel+Santosh:2020} shrink the coefficients of a stochastic
discount factor, and \citet{Barillas+Shanken:2017} show that the comparison
of traded-factor models depends on how each model prices the factors of the
other. Proposition~\ref{prop:span} is a loading-level counterpart: a
restriction on a loading changes the forecast through the premium of the
restricted factor that the other factors do not span.

We derive the exact coordinate risk of the pooled gate with sign clipping in
a fixed-design Gaussian model, with the same-sample dependence between gate
and estimate retained, and the crossover at which exclusion beats release
(Proposition~\ref{prop:risk} and Corollary~\ref{cor:crossover}). We prove
that this risk is the local asymptotic risk of the feasible gate, whose
scales are estimated and whose groups are learned from the same
observations (Theorem~\ref{thm:limit}). We prove that the penalized refit
stays within a distance proportional to its penalty of the constrained
weighted-least-squares (WLS) fit (Lemma~\ref{lem:refit} and
Corollary~\ref{cor:deployed}). We show that a restriction changes the
expected-return forecast through the unspanned premium of the restricted
factors (Proposition~\ref{prop:span}). We evaluate 23 procedures in the Monte Carlo study and eight separately tuned procedures
in the rolling backtest. Fixed-penalty controls isolate the effects of gate interventions.

We characterize when each of the two restrictions helps. The sign
restriction helps when its evidence has the multi-factor target. Where
single-factor and multi-factor signs conflict in the Monte Carlo study, the
pooled single-factor rule assigns the wrong direction to 57.72\% of active
coefficients, against 0.06\% for the sign-guided Lasso. The single-factor
rule then has 11.51 times the component loss, the mean squared error of the
factor-premium contributions. In the 247-ETF panel of the backtest the two
pooled signs are opposite in 74.3\% of the cases where both pass for
high-yield credit. When simulated loadings differ within groups, as in this panel,
37.3\% of passing single-factor directions are wrong, against 16.1\% of
multi-factor ones.

Exclusion helps when the excluded loadings are small relative to their
standard errors (Corollary~\ref{cor:crossover}). With stable loadings,
common signs within each sleeve and eight of eleven loadings equal to zero,
the sign-guided Lasso reduces the component loss of the ungated
hierarchical-clustering group Lasso (HCGL) by 5.2\% to 80.4\% across eight
conditions, where the interval of the smallest reduction includes zero,
and the expected-return loss by 6.8\% to 69.3\% (online Appendix,
Section~\ref{app:comparators-gate}). Where the signs
align, cooperative Lasso and pooled-slope shrinkage have 24\% and 22\%
lower component loss. With dense loadings that differ within groups, the
gate changes the component loss of ungated HCGL by $-14.9\%$ at 60
weak-signal months and by $+45.6\%$ at 120 strong-signal months, and the
change rises with the ratio of loading to standard error across four
conditions. The mean change is $+13.0\%$. Cooperative Lasso has lower
component loss in all four (Section~\ref{sec:sim-heterogeneous}). Exclusion
carries these effects: adding the sign restriction changes the component
loss by at most 1.9\% in any condition.

With supplied premiums and private equity in the baseline factor model, the
fixed-penalty HCGL gate raises mean net compound annual return by 0.79 to
0.90 percentage points across the three mandates. Only Conservative's
pointwise 95\% interval excludes zero. Fixing every private-equity loading
at zero and retaining the original screen gives HCGL gains of 0.50, 0.28
and 0.59 points for Conservative, Balanced and Growth. All three intervals
span zero. With trailing-mean premiums the point estimates are negative
under both loading specifications.
We implement the studies with the open-source \texttt{factorlasso} package
and the paper's replication code.\footnote{Package repository:
\url{https://github.com/ArturSepp/factorlasso}, functions
\texttt{compute\_\allowbreak sign\_\allowbreak guided\_\allowbreak gate} and
\texttt{fit\_\allowbreak pooled\_\allowbreak loading\_\allowbreak shrinkage}.
The paper's reference implementations are
\texttt{pooled\_\allowbreak sign\_\allowbreak gate} and
\texttt{pooled\_\allowbreak shrinkage} in the replication code, whose gates
agreed with the archived implementation to $10^{-11}$. In version 1.1.0,
\texttt{LassoModel} names the two rules for \texttt{auto\_sign\_method}.
\texttt{'multi\_factor\_sign\_guided'} uses pooled multi-factor slopes and
\texttt{'single\_factor\_sign\_guided'} (the default) uses pooled single-factor
slopes. The backtest uses the open-source \texttt{qis}
library and the \texttt{optimalportfolios} solver.}

Section~\ref{sec:methods} defines the forecast target, losses and algorithm.
Section~\ref{sec:theory} gives the analytical results.
Sections~\ref{sec:simulation} and \ref{sec:application} report the
Monte Carlo study and the rolling backtest, and Section~\ref{sec:discussion}
states what the results change for practice and their limits.

\section{Expected-return forecasts and their estimation} \label{sec:methods}

\subsection{Factor model, forecast target and losses} \label{sec:setup}

Let $\bm{Y} \in \mathbb{R}^{T \times N}$ collect $N$ asset returns observed over
$T$ dates, and let $\bm{X} \in \mathbb{R}^{T \times M}$ collect $M$ factor
returns observed over the same dates. The multi-response regression model is
\begin{equation} \label{eq:setup}
	\bm{Y} \;=\; \bm 1\bm\alpha^\top+\bm{X}\, \bm{\beta}^\top + \bm{\varepsilon},
\end{equation}
where $\bm{\beta} \in \mathbb{R}^{N \times M}$ is the loading matrix,
$\bm\alpha\in\mathbb{R}^N$ holds the intercepts, and
$\bm{\varepsilon} \in \mathbb{R}^{T \times N}$ is the residual. We write
$\bm{x}_j \in \mathbb{R}^T$ for the $j$-th factor column, $\bm{y}_k \in
\mathbb{R}^T$ for the $k$-th asset column, $\beta_{kj}$ for the $(k, j)$ entry,
and $\bm\Sigma_F$ for the factor covariance. We partition the $N$ assets into
clusters $\{\mathcal{C}_1, \ldots, \mathcal{C}_G\}$ and write $\mathcal{C}(k)$
for the cluster of asset $k$ and $m=|\mathcal C|$ for its size.

\paragraph{Forecast information and units.}
At decision date $t$, let $\widehat{\bm\pi}_{t,h}$ contain premium inputs
available at that date for horizon $h$, and let
$\widehat{\bm a}_{t,h}$ be the residual component admitted by the forecasting
rule. After recovering original-return units (the online Appendix,
Section~\ref{app:forecast-units-proof}), the forecast is
\begin{equation}\label{eq:forecast}
 \widehat{\bm\mu}_{t,h}
 =\widehat{\bm\beta}_t\widehat{\bm\pi}_{t,h}
  +\widehat{\bm a}_{t,h}.
\end{equation}
The factor set and the premium inputs are those of the multi-asset
tradable-factor capital market assumptions of \citet{sepp2027matf}.
The admitted component $\widehat{\bm a}_{t,h}$ carries the horizon
conversion and any policy that excludes residual alpha for particular
assets, and it is not the regression intercept $\widehat{\bm\alpha}$.
Factor premiums, alpha, cash and returns share one horizon, one excess-return
convention and one declared return variable, log or simple.

For the declared target
$\bm\mu=\bm\beta\bm\pi+\bm a$, we write
$\bm\Delta=\widehat{\bm\beta}-\bm\beta$,
$\bm d_\pi=\widehat{\bm\pi}-\bm\pi$ and
$\bm d_a=\widehat{\bm a}-\bm a$. The forecast error decomposes exactly as
$\widehat{\bm\mu}-\bm\mu=\bm\Delta\bm\pi+\bm\beta\bm d_\pi+\bm\Delta\bm d_\pi+\bm d_a$.
A fixed-premium experiment sets $\bm d_\pi=0$ and isolates part of this
problem. The full mean loss
$L_{\mu,\mathrm{full}}=N^{-1}\|\bm\Delta\bm\pi+\bm d_a\|_2^2$ then adds the
alpha loss and a cross term to $L_\mu$ below.

For fixed premiums and a fixed admitted residual component, the loading-induced
losses are
\begin{equation}\label{eq:losses}
 L_{\mathrm{pred}}=\frac{1}{N}\operatorname{tr}\!\bigl(\bm\Delta\bm\Sigma_F\bm\Delta^\top\bigr),\qquad
 L_{\mu}=\frac{1}{N}\bigl\|\bm\Delta\bm\pi\bigr\|_2^2,\qquad
 L_{\mathrm{attr}}=\frac{1}{N}\bigl\|\bm\Delta\operatorname{diag}(\bm\pi)\bigr\|_F^2 .
\end{equation}
The three are the excess reconstruction risk in centered factor
innovations, the error of the expected-return functional, and the error of
the factor components, in which offsetting mistakes cannot cancel. For
positive-definite $\bm\Sigma_F$ the Cauchy-Schwarz inequality gives
$L_\mu\leq(\bm\pi^\top\bm\Sigma_F^{-1}\bm\pi)L_{\mathrm{pred}}$ and a bound
of the same form for $L_{\mathrm{attr}}$. The bounds do not order
estimators.

The decision link is a regret bound. For two portfolios that maximize
$\bm\mu^\top\bm w$ and $\widehat{\bm\mu}^\top\bm w$ inside a tracking-error
ball of radius $q$, the regret in expected return is at most
$2q(\bm e^\top\bm\Omega_A^{-1}\bm e)^{1/2}$. Here $\bm\Omega_A$ is the asset
covariance and $\bm e=\bm\Delta\bm\pi$ the forecast error under fixed
premiums (the online Appendix, Sections~\ref{app:decision-proofs} and
\ref{app:forecast-loss-proofs}). Proposition~\ref{prop:span} replaces the
bounds by an equality for the effect of a restriction on the forecast.

\subsection{The procedure} \label{sec:procedure}

The sign-guided Lasso is defined by five steps on a chronological training
panel.
\begin{enumerate}
 \item \textbf{Groups.} Partition the assets by Ward clustering of the
 training responses (Section~\ref{sec:refit}), or use prespecified external
 labels.
 \item \textbf{Pooled multi-factor evidence.} For each group, regress the
 group-mean response jointly on all factors with an intercept and compute the
 date-score statistic $t_{j,\mathcal C}$ of Equation~\eqref{eq:hc1} for every
 factor.
 \item \textbf{Gate.} Map each statistic to a sign $s_{kj}\in\{-1,0,+1\}$ at
 threshold $\tau$ by Equation~\eqref{eq:gate}, shared by all members of the
 group.
 \item \textbf{Action.} Convert passed and weak gates into the restriction
 set $\mathcal K$ of Equation~\eqref{eq:sgl-sign-constraint} under
 release, exclusion or zero-only (Section~\ref{sec:actions}).
 \item \textbf{Refit.} Fit asset-specific loadings and intercepts by the
 penalized objective of Equation~\eqref{eq:sgl-sign} over $\mathcal K$,
 with the penalty selected by chronological validation
(Section~\ref{sec:refit}).
\end{enumerate}
The magnitude-pooling comparator replaces steps 3 to 5 by shrinkage of each
asset's multi-factor WLS slope toward the group mean of step 2
(Section~\ref{sec:actions}). The same five steps with pooled
single-factor regressions in step 2 define the single-factor sign-guided
Lasso, the default rule of the \texttt{factorlasso} package. Where the two are
contrasted we write sign-guided gate and single-factor sign-guided gate
for the same procedure under each.
Single-factor evidence is a target-mismatch comparator, and singleton gate
labels isolate pooling only when the penalty groups and the numerical
penalty are held fixed.

\subsection{Multi-factor and single-factor evidence} \label{sec:evidence}

Let $\bm D=[\bm 1,\bm X]$ be the design with intercept, $\bm W$ a diagonal
matrix of strictly positive finite date weights, and
$\bar{\bm y}_{\mathcal C}=m^{-1}\sum_{k\in\mathcal C}\bm y_k$ the cluster-mean
response. The pooled multi-factor slope vector is the WLS slope of the cluster mean on all factors,
\begin{equation}\label{eq:conditional-slope}
 \widehat{\bm\gamma}_{\mathcal C}
 =\bm S(\bm D^\top\bm W\bm D)^{-1}\bm D^\top\bm W\bar{\bm y}_{\mathcal C}
 =\frac{1}{m}\sum_{k\in\mathcal C}\widehat{\bm\beta}^{\mathrm{WLS}}_{k\cdot},
\end{equation}
where $\bm S$ selects the $M$ slope coordinates. The second equality holds
because WLS is linear in the response, so the gate statistic of the cluster
mean is the statistic of the average member slope. Its date-level HC1 variance
uses the per-date score of the cluster mean,
\begin{equation}\label{eq:hc1}
 \widehat{\bm V}_{\mathcal C}
 =\frac{T}{T-M-1}\,\bm S(\bm D^\top\bm W\bm D)^{-1}
 \Bigl(\sum_{t=1}^T w_t^2\,\bar e_{t,\mathcal C}^{\,2}\,\bm d_t\bm d_t^\top\Bigr)
 (\bm D^\top\bm W\bm D)^{-1}\bm S^\top,
\end{equation}
with $\bm d_t^\top$ row $t$ of $\bm D$, $w_t$ the $t$-th diagonal entry of
$\bm W$ and $\bar e_{t,\mathcal C}$ the WLS residual of the cluster mean at
date $t$ \citep{White:1980,MacKinnon+White:1985}. Pooling the member scores before squaring retains the
contemporaneous dependence of the member residuals. The statistic is
$t_{j,\mathcal C}=\widehat\gamma_{j,\mathcal C}/\sqrt{\widehat V_{jj,\mathcal C}}$.
Exponentially weighted (EW) date weights are deterministic, so a fixed span
does not create a growing effective sample. The lag-zero sandwich is not
robust to serial dependence and is not adjusted for selecting the groups on
the same observations.

The single-factor sign-guided comparator uses separate intercepted single-factor
regressions of the same cluster mean, by OLS under equal date weights and by
WLS otherwise, with date-score variances (the online
Appendix, Section~\ref{app:marginal-statistic}). Its target can have the
opposite sign from the loading even without sampling noise.

Either evidence type produces the sign matrix
\begin{equation} \label{eq:gate}
	s_{kj} \;=\;
	\begin{cases}
		\operatorname{sign}\bigl(\widehat\gamma_{j, \mathcal{C}(k)}\bigr), &
		\widehat\gamma_{j,\mathcal C(k)}\ne0,\quad
        |t_{j, \mathcal{C}(k)}| \;\geq\; \tau, \\
		0, & \text{otherwise},
	\end{cases}
\end{equation}
where $\tau\geq0$ is a regularization parameter and not a significance level.
An exact zero slope remains weak even when $\tau=0$.
Section~\ref{sec:theory} gives the null retention probability at fixed $\tau$.

\subsection{Gate actions} \label{sec:actions}

A passed gate and a weak gate can each be acted on or left alone, which gives
three actions besides the ungated fit. \emph{Release} imposes a passed gate's direction and leaves
a weak cell unrestricted, \emph{zero-only} leaves a passed cell
unrestricted and forces a weak cell to zero, and \emph{exclusion} imposes
the direction and forces a weak cell to zero.
Exclusion is the main screening action, and zero-only fits are diagnostic
controls (Table~\ref{tab:cma-gate-panel}). A soft comparator replaces the hard
direction by the squared hinge $\eta\{\max(0,-s_{kj}\beta_{kj})\}^2$ added to
the loss, which penalizes the wrong-sign part of a loading and leaves its
permitted magnitude free.
Shrinking a loading toward the pooled slope is a different comparator,
because it pools magnitudes as well as directions. We call this comparator
pooled-slope shrinkage and its mechanism magnitude pooling. In a fit's centered
analysis coordinates its target $\bm g_{\mathcal C(k)}$ for asset $k$ is
the mean of the individual joint-WLS slopes in $\mathcal C(k)$. The fit adds the penalty $\lambda\|\bm b_k-\bm g_{\mathcal C(k)}\|_2^2$ to
the weighted least-squares loss of asset $k$, with the intercept
unpenalized and the target recomputed inside each training prefix. Zero penalty recovers the multi-factor WLS fit and the infinite endpoint
equals the pooled target exactly (the online Appendix,
Section~\ref{app:pooled-shrinkage-proof}). The comparator imposes no sign
restriction.

\subsection{Refit, cluster discovery and tuning} \label{sec:refit}

Let $\mathcal U$ be the set of unrestricted cells produced by the action. On
its complement the sign matrix has entries in $\{-1,0,+1\}$ and defines the
constraint set
\begin{equation} \label{eq:sgl-sign-constraint}
	\mathcal{K} =
	\left\{\bm{\beta} :
	\begin{aligned}
	 \beta_{kj} &= 0 &&\text{if } (k,j)\notin\mathcal U,\ s_{kj}=0,\\
	 s_{kj}\beta_{kj} &\geq0 &&\text{if } (k,j)\notin\mathcal U,\
	 s_{kj}\in\{-1,+1\}
	\end{aligned}\right\}.
\end{equation}
We refit with the hierarchical-clustering group Lasso (HCGL) of
\citet{sepp2026rosaa}, which solves
\begin{equation}
\begin{aligned}
	\widehat{\bm{\beta}} \;&=\; \arg\min_{\bm{\beta} \in \mathcal{K}}
	\Biggl\{
	\frac{1}{\sum_tw_t} \sum_{t = 1}^{T}w_t
	\bigl\| \bm{y}_{t} -\bm\alpha- \bm{\beta}\, \bm{x}_{t} \bigr\|_2^2 \\
	&\qquad +\; \lambda\, (1 - \nu) \sum_{g = 1}^{G} q_g\,
	\sum_{k \in \mathcal{C}_g}
	\bigl\| \bm{\beta}_{k\cdot} \bigr\|_2
	+\; \lambda\, \nu \sum_{k = 1}^{N} \sum_{j = 1}^{M}
	\bigl| \beta_{kj} \bigr|
	\Biggr\},
\end{aligned}\label{eq:sgl-sign}
\end{equation}
where $\lambda\geq0$ is the penalty strength, $\nu\in[0,1]$ mixes the group and
cell penalties, and $q_g=\sqrt{|\mathcal C_g|/G}$ is the normalized group
multiplier. The software's prior targets and adaptive weights are not used in
any fit reported here. Conditional on the partition and the signs, the
objective separates across assets, so the $N$ constrained fits run in
parallel. The clusters enter
the refit through the multiplier and through the gate, not through a joint
response norm.
A second penalty family, the factor-cluster group Lasso (FCGL) with a group
norm over each cluster-factor block, serves as a comparator
(the online Appendix,
Table~\ref{tab:s-comparators-gate} and Section~\ref{app:application-results}).

We learn the partition on training responses by Ward linkage
\citep{Ward:1963,Murtagh+Legendre:2014}. The Monte Carlo study uses
$D_{kk'}=\sqrt{2(1-C_{kk'})}$ with $\bm C=\operatorname{corr}(\bm Y)$, the
Euclidean distance between centered unit-length response vectors, and cuts
the tree at 0.6 of the final merge height. The backtest uses
$D_{kk'}=1-C_{kk'}$ with the EW correlation and cuts at 0.6 of the largest
pairwise distance, the \texttt{factorlasso} convention. On the calibration
window the two rules give two and eight groups.

We tune each procedure chronologically on training data only, selecting
one penalty for all assets by validation MSE on the dates after each
training prefix. Preprocessing, clustering and gating are recomputed
inside every prefix, and the online Appendix,
Section~\ref{app:forecast-algorithm}, states the grids, the folds and the
tie and failure rules.
The Monte Carlo study uses training-standardized inputs,
equal date weights for its primary arms, $\tau=2$ and $\nu=0.5$. The
backtest retains raw return units, recursive EW demeaning, $\tau=1$ and
pure group penalties, $\nu=0$ (online Appendix,
Table~\ref{tab:study-settings}).
Neither threshold was tuned. The backtest threshold of one was fixed
before this study was designed. Threshold two lowers the Gaussian-reference null retention probability
from $0.317$ to $0.046$ (Section~\ref{sec:risk}), which makes exclusion the
action under test. Section~\ref{sec:cma-controls} reports the backtest at threshold two.
The backtest reports separately tuned procedures alongside mechanism
controls at the fixed penalty $\lambda=10^{-5}$ with weight-sum loss
normalization. Known loadings never select a tuning parameter or a
cluster.

\section{Analytical properties} \label{sec:theory}

Sections~\ref{sec:targets} to \ref{sec:risk} give the exact law and risk of
a WLS gate and a coordinate-clipped WLS estimate under fixed groups, a fixed
complete design, deterministic analysis units and Gaussian errors with known
covariances. Section~\ref{sec:transfer} removes the Gaussian errors, the
known scales and the fixed groups along a local sequence, bounds the
distance of the penalized refit from constrained WLS, and gives the effect
of a restriction on the forecast. Proofs are in the online Appendix,
Section~\ref{app:theory}, and the consistency argument for the
single-factor sign-guided gate is in Section~\ref{app:marginal-theory}.

\subsection{Multi-factor versus single-factor targets} \label{sec:targets}

In the centered population model with full-rank $\bm\Sigma_F$, the multi-factor
cluster regression targets the cluster-mean loading
$\bm\gamma_{\mathcal C}=m^{-1}\sum_{k\in\mathcal C}\bm\beta_{k\cdot}$. The
single-factor regression on factor $j$ instead targets
\begin{equation}\label{eq:marginal-target}
 b_{j,\mathcal C}=\gamma_{j,\mathcal C}+\sum_{\ell\neq j}
 \frac{(\bm\Sigma_F)_{j\ell}}{(\bm\Sigma_F)_{jj}}\,\gamma_{\ell,\mathcal C}.
\end{equation}
The second term is leakage from every correlated factor. The leakage can
reverse the sign of $b_{j,\mathcal C}$ relative to $\gamma_{j,\mathcal C}$
without any sampling noise (the online Appendix,
Figure~\ref{fig:a2-sign-reversal}), and a longer history makes the wrong sign
more precise. The
multi-factor evidence removes the mismatch under the model, and correlated
factors can increase its sampling variance.
The two signs agree whenever the cluster-summed own effect
$(\bm\Sigma_F)_{jj}|\sum_{k\in\mathcal C}\beta_{kj}|$ dominates the
cluster-summed absolute leakage (the online Appendix,
Section~\ref{app:joint-proof}).

Correct cluster-mean signs imply correct member signs only under coherence.
Rows $(1,-1)$ and $(-1,1)$ have pooled target zero although every coordinate
is active, and a correlation cluster alone does not establish coherence.
Part (iii) of Theorem~\ref{thm:limit} gives the cost of its failure.

\subsection{Joint Gaussian law and pooling precision} \label{sec:joint-law}

Write the model of Equation~\eqref{eq:setup} with
$\operatorname{Cov}(\varepsilon_{tk},\varepsilon_{sk'}\mid\bm X)
=\Gamma_{ts}\Omega_{kk'}$ for a known date covariance $\bm\Gamma$ and a known
asset residual covariance $\bm\Omega$. Let
$\bm L=\bm S(\bm D^\top\bm W\bm D)^{-1}\bm D^\top\bm W$ and
$\bm V=\bm L\bm\Gamma\bm L^\top$, so that
$\widehat{\bm\beta}=\bm Y^\top\bm L^\top$ is the WLS loading matrix. Let
$\bm A$ be a fixed $H\times N$ matrix of nonnegative pooling weights whose
rows sum to one and $\bm G=\bm A\widehat{\bm\beta}$ the matrix of pooled slopes.
The weights $\bm W$ and all analysis scales are deterministic, and
$\bm D^\top\bm W\bm D$ is positive definite. The covariance factors
$\bm\Gamma$ and $\bm\Omega$ are positive semidefinite. For external groups
these conditions are imposed conditional on the external information, with
the stated Gaussian error law unchanged.

\begin{proposition}[joint law of fitted and pooled slopes]\label{prop:joint-law}
If $\bm X$ is fixed, the weighted rank condition above holds and the error array is
jointly Gaussian with zero conditional mean, then $(\widehat{\bm\beta},\bm G)$
is jointly Gaussian with $E\widehat{\bm\beta}=\bm\beta$, $E\bm G=\bm A\bm\beta$,
\begin{equation}\label{eq:joint-cov}
 \begin{aligned}
 \operatorname{Cov}(\widehat\beta_{kj},\widehat\beta_{k'\ell})&=\Omega_{kk'}V_{j\ell},\\
 \operatorname{Cov}(G_{gj},G_{h\ell})&=(\bm A\bm\Omega\bm A^\top)_{gh}V_{j\ell},\\
 \operatorname{Cov}(\widehat\beta_{kj},G_{g\ell})&=(\bm\Omega\bm A^\top)_{kg}V_{j\ell}.
\end{aligned}
\end{equation}
\end{proposition}
The proof writes every quantity as a linear transformation of the error
array, and the result keeps the same-sample dependence between the gate
and the fitted slope. For one asset $k$, its group $g$ and
factor $j$, the scalar parameters that drive the gate are
\begin{equation}\label{eq:scalar-params}
 \beta=\beta_{kj},\quad \gamma=(\bm A\bm\beta)_{gj},\quad
 s_z^2=\Omega_{kk}V_{jj},\quad
 s_g^2=(\bm A\bm\Omega\bm A^\top)_{gg}V_{jj},\quad
 \rho\,s_zs_g=(\bm\Omega\bm A^\top)_{kg}V_{jj}.
\end{equation}
With $m$ equal-weight members of common residual variance and common
within-cluster residual correlation $r$, the precision gain of pooling
relative to a single member is $\sqrt{m/\{1+(m-1)r\}}$. The gain is
$\sqrt m$ for independent residuals and saturates as $m$ grows for any
positive $r$ (Monte Carlo check in the online Appendix,
Section~\ref{app:precision-check}).

\subsection{Exact risk with sign clipping} \label{sec:risk}

Let the raw individual estimate $Z$ and the pooled gate estimate $G$ be
jointly Gaussian with means $(\beta,\gamma)$, standard deviations $(s_z,s_g)$
and correlation $\rho$, as in Equation~\eqref{eq:scalar-params}. Initially
assume $s_z,s_g>0$ and $|\rho|<1$. For a fixed finite
threshold $\tau\geq0$, a positive gate is $G\geq\tau s_g$ with $G>0$, a
negative gate is $G\leq-\tau s_g$ with $G<0$, and every other gate is weak.
The exclusion and release estimators are
\begin{equation}\label{eq:clipped-estimators}
 T_E(Z,G)=
 \begin{cases}
 \max(Z,0),& \text{positive gate},\\
 \min(Z,0),& \text{negative gate},\\
 0,&\text{weak gate},
 \end{cases}
 \qquad
 T_R(Z,G)=T_E(Z,G)+Z\,\mathbf 1\{\text{weak gate}\}.
\end{equation}
A passed positive gate clips a negative raw estimate to zero, so the risk
is not the risk of $Z$ times a retention indicator.
Both are pretest estimators (Section~\ref{sec:intro}). Here the
test statistic is the pooled slope of a group rather than a function of the
same regression's nuisance coefficients, so $\rho$ is a free parameter of
the problem, and a passed gate clips the sign of the retained estimate.
For a singleton group the gate estimate is the fitted slope, $G=Z$, the clip
never binds, and $T_E$ is the hard-thresholding pretest estimator
$Z\,\mathbf 1\{|Z|\geq\tau s_z\}$.
For $s_g>0$ define $a=-\tau-\gamma/s_g$, $b=\tau-\gamma/s_g$ and
the gate probabilities $p_-=\Phi(a)$, $p_+=\Phi(-b)$ and $p_0=\Phi(b)-\Phi(a)$.
At $\gamma=0$ and $\tau=1$ the null retention probability $p_++p_-$ is
$2\Phi(-1)=0.3173$, and at $\tau=2$ it is $0.0455$.

\begin{proposition}[exact moments and risk]\label{prop:risk}
Under the stated joint Gaussian law and known scales, let
$U=(G-\gamma)/s_g$, $m(u)=\beta+\rho s_zu$ and $d=s_z\sqrt{1-\rho^2}$. Write
$H_q^{+}(m,d)$ and $H_q^{-}(m,d)$ for the $q$-th unnormalized moments of
$\max(Z,0)$ and $\min(Z,0)$ when $Z\sim N(m,d^2)$, namely
$H_1^{+}=m\Phi(m/d)+d\phi(m/d)$, $H_2^{+}=(m^2+d^2)\Phi(m/d)+md\phi(m/d)$,
$H_1^{-}=m\Phi(-m/d)-d\phi(m/d)$ and $H_2^{-}=(m^2+d^2)\Phi(-m/d)-md\phi(m/d)$.
Then for $q\in\{1,2\}$,
\begin{equation}\label{eq:moments}
 \begin{aligned}
 M_{q,E}&=\int_{-\infty}^{a}H_q^{-}\{m(u),d\}\phi(u)\,du
 +\int_{b}^{\infty}H_q^{+}\{m(u),d\}\phi(u)\,du,\\
 M_{q,R}&=M_{q,E}+\int_a^b E\{Z^q\mid U=u\}\phi(u)\,du,
 \end{aligned}
\end{equation}
and for either action $A\in\{E,R\}$ the bias, variance and risk are
$M_{1,A}-\beta$, $M_{2,A}-M_{1,A}^2$ and
$R_A=M_{2,A}-2\beta M_{1,A}+\beta^2$.
\end{proposition}
The degenerate cases $d=0$ (which covers $|\rho|=1$), $s_z=0$ and $s_g=0$
are evaluated directly (the online Appendix, Section~\ref{app:risk-proof}). Response scales
estimated on the fitted observations destroy the exact Gaussian law.
The half-line moments are those of the truncated normal distribution
\citep{Tallis:1961}, and the one-dimensional integrals are evaluated by
quadrature. We condition on the gate variable $U$,
which makes the clipped moments of $Z$ closed form. Conditioning on $Z$
leaves the gate probabilities inside the integrand.

\begin{corollary}[cost of exclusion relative to release]\label{cor:crossover}
Under the conditions of Proposition~\ref{prop:risk},
\begin{equation}\label{eq:crossover}
 R_E-R_R=\beta^2p_0-s_z^2\bigl[p_0+\rho^2\{a\phi(a)-b\phi(b)\}\bigr].
\end{equation}
\end{corollary}
The two estimators agree outside the weak region. Inside it exclusion pays
$\beta^2$ and release pays $(Z-\beta)^2$, whose conditional expectation given
$U=u$ is $s_z^2\{(1-\rho^2)+\rho^2u^2\}$. At $\rho=0$ the difference is
$(\beta^2-s_z^2)p_0$. When $p_0>0$, exclusion has strictly lower risk
exactly when $\beta^2<s_z^2$. This boundary is the mean-squared-error
criterion of \citet{ToroVizcarrondo+Wallace:1968} for a single zero
restriction.
With same-sample dependence the truncated second moment
of $U$ shifts the crossover. No threshold rule based on the group size alone
reproduces this boundary, because $\beta$, $\gamma$, both noise scales and
$\rho$ enter jointly.
The online Appendix plots this boundary
(Figure~\ref{fig:a2-risk-crossover}) and gives the change in risk due to
clipping and the cross moments that the expected-return risk adds to the
component risk $\sum_j\pi_j^2R_j$ (Section~\ref{app:risk-proof}).

\subsection{The feasible gate, the penalized refit and the forecast} \label{sec:transfer}

The exact law of Section~\ref{sec:risk} assumes Gaussian errors, known
scales and fixed groups. The deployed gate learns its groups and estimates
its scales from the dates on which it refits. We remove the three
assumptions in large samples. Let the dates be independent and identically
distributed with $E[\bm\varepsilon_t\mid\bm x_t]=\bm 0$ and finite fourth
moments. Let $N$ and $M$ be fixed and the date weights equal, and let the
loadings follow the local sequence
$\bm\beta_T=\bm\beta_0+T^{-1/2}\bm\theta$ for fixed matrices $\bm\beta_0$ and
$\bm\theta$. A cell with $\beta_{0,kj}=0$ is a weak cell. Its loading
$\theta_{kj}/\sqrt T$ has the order of its standard error, and a gate at a
fixed threshold then makes both kinds of error with positive probability.
We assume that the learned partition settles,
$\Pr(\widehat{\mathcal P}_T=\mathcal P_0)\to1$ for a fixed partition
$\mathcal P_0$. Ward linkage satisfies this condition under a margin
condition on the population merge heights (the online Appendix, Corollary~S1).

For asset $k$ in cluster $\mathcal C\in\mathcal P_0$ and factor $j$, write
$\beta_0=\beta_{0,kj}$, $\theta=\theta_{kj}$,
$\gamma_0=m^{-1}\sum_{k'\in\mathcal C}\beta_{0,k'j}$ and
$\vartheta=m^{-1}\sum_{k'\in\mathcal C}\theta_{k'j}$. Let $s_z^2$, $s_g^2$
and $\rho s_zs_g$ now denote the limits of $T$ times the variance of the
fitted slope, the variance of the pooled slope and their covariance, in the
heteroskedasticity-robust form of Equation~\eqref{eq:supp-sandwich} of the
online Appendix. Under conditional homoskedasticity they are the parameters
of Equation~\eqref{eq:scalar-params} with $\bm V$ replaced by
$\bm\Sigma_F^{-1}$. Let $\widehat T_E$ and $\widehat T_R$ be the estimators
of Equation~\eqref{eq:clipped-estimators} computed with the learned cluster
of asset $k$ and with $\widehat V_{jj}^{1/2}$ of Equation~\eqref{eq:hc1} in
place of $s_g$.

\begin{theorem}[limit experiment of the feasible gate]\label{thm:limit}
Let these conditions hold with $s_z,s_g>0$ and a fixed threshold
$\tau\geq0$.
\begin{enumerate}
\item[(i)] Weak cell. If $\beta_0=\gamma_0=0$, then for each action
$A\in\{E,R\}$,
$\sqrt T(\widehat T_A-\beta_{T,kj})\to_d T_A(Z,G)-\theta$, where $(Z,G)$ is
bivariate normal with means $(\theta,\vartheta)$, standard deviations
$(s_z,s_g)$ and correlation $\rho$. The gate probabilities converge to
$(p_-,p_0,p_+)$ of Section~\ref{sec:risk} at $\gamma=\vartheta$, and
$\lim_{\zeta\to\infty}\lim_{T\to\infty}
E\min\{T(\widehat T_A-\beta_{T,kj})^2,\zeta\}=R_A$, the risk of
Proposition~\ref{prop:risk} at $(\beta,\gamma)=(\theta,\vartheta)$.
\item[(ii)] Strong pooled slope. If $\gamma_0\neq0$, the gate passes with
the sign of $\gamma_0$ with probability tending to one. Then
$\sqrt T(\widehat T_A-\beta_{T,kj})\to_d N(0,s_z^2)$ when
$\beta_0\gamma_0>0$, and when $\beta_0=0$ the limit is $\max(Z,0)-\theta$
for $\gamma_0>0$ and $\min(Z,0)-\theta$ for $\gamma_0<0$, with
$Z\sim N(\theta,s_z^2)$.
\item[(iii)] Member that opposes or is absent from the pooled slope. If
$\beta_0\neq0$ and $\beta_0\gamma_0\leq0$, then
$\widehat T_E-\beta_{T,kj}\to_d-\beta_0B$, where $B$ is a Bernoulli variable
with $\Pr(B=1)=1$ when $\beta_0\gamma_0<0$ and
$\Pr(B=1)=\Phi\{\tau-\operatorname{sign}(\beta_0)\vartheta/s_g\}$ when
$\gamma_0=0$.
\end{enumerate}
\end{theorem}

Part (i) makes Proposition~\ref{prop:risk} the limit experiment of the
deployed gate. In a weak cell the gate attains the exact Gaussian risk with
the local loadings $(\theta,\vartheta)$ in place of $(\beta,\gamma)$ and the
robust limits in place of the known scales. The crossover of
Corollary~\ref{cor:crossover} therefore describes the feasible gate to first
order. The hard step is that the gate is a discontinuous function of
statistics whose scale and whose group come from the same observations. The
continuous mapping theorem fails for a discontinuous map in general. It
applies here because the limit law of the pooled statistic puts no mass on
the two thresholds, and because the learned group enters only through the
event that the partition has settled, on which we never condition. Part
(iii) states what sign coherence buys. A member's loading can oppose its
cluster's pooled slope, or survive while the pooled slope vanishes.
Exclusion then sets a loading of fixed size to zero with a probability that
no threshold removes. With zero local drift that probability is
$\Phi(\tau)$, 0.84 at threshold one and 0.98 at threshold two. The error
of such a member does not vanish with $T$, whereas a pretest on the
asset's own statistic has bounded scaled risk.
Section~\ref{sec:sim-heterogeneous} measures the cost. A screen on the
asset's own statistic detects 0.7\% to 8.0\% of the opposing positions
there (online Appendix, Section~\ref{app:heterogeneous}). The theorem is a
first-order statement for fixed $N$ and
$M$, independent dates and equal date weights, and it does not cover a fixed
EW span. The online Appendix, Section~\ref{app:limit-check}, checks the limit by
Monte Carlo at the calibrated factor correlations.

The refit is not coordinate clipping when the factors are correlated. Write
$\widetilde{\bm\beta}$ for the refit of Equation~\eqref{eq:sgl-sign}, to
keep $\widehat{\bm\beta}$ for the WLS slopes of this section. For a
positive-definite matrix $\bm Q$ let
$\|\bm u\|_{\bm Q}^2=\bm u^\top\bm Q\bm u$, let $P_{\mathcal K}(\bm z)$ be
the $\bm Q$-metric projection of $\bm z$ onto a closed convex set
$\mathcal K$, and let
$T_{\mathcal K,\lambda}(\bm z)=\arg\min_{\bm b\in\mathcal K}
\{\|\bm b-\bm z\|_{\bm Q}^2+\lambda J(\bm b)\}$. After the intercept is
concentrated out, row $k$ of the refit is
$\widetilde{\bm\beta}_{k\cdot}=T_{\mathcal K_k,\lambda}(\widehat{\bm\beta}_{k\cdot})$
with $\bm Q=\widehat{\bm Q}$, the weighted sample covariance of the factors,
$\mathcal K_k$ the restrictions on row $k$ and
$J(\bm b)=(1-\nu)q_g\|\bm b\|_2+\nu\|\bm b\|_1$. The constrained WLS fit is
$P_{\mathcal K_k}(\widehat{\bm\beta}_{k\cdot})$.

\begin{lemma}[the penalized refit stays near constrained WLS]\label{lem:refit}
Let $\bm Q\succ0$, let $\mathcal K$ be nonempty, closed and convex, and let
$J$ be a seminorm with $J(\bm u)\leq c_J\|\bm u\|_{\bm Q}$ for all $\bm u$.
Then
$\|T_{\mathcal K,\lambda}(\bm z)-P_{\mathcal K}(\bm z)\|_{\bm Q}\leq\lambda c_J$
for every $\bm z$ and $\lambda\geq0$. For the penalty of
Equation~\eqref{eq:sgl-sign} one may take
$c_J=\{(1-\nu)q_g+\nu\sqrt M\}\,\lambda_{\min}(\bm Q)^{-1/2}$.
\end{lemma}

\begin{corollary}[the deployed estimator in a weak cell]\label{cor:deployed}
Let cell $(k,j)$ satisfy part (i) of Theorem~\ref{thm:limit}, let every
other cell $(k,\ell)$ of asset $k$ satisfy
$\beta_{0,k\ell}\gamma_{0,\ell}>0$, and let $\sqrt T\lambda_T\to_p0$. Then
the HCGL refit under exclusion satisfies
$\sqrt T(\widetilde\beta_{kj}-\widehat T_E)\to_p0$, so part (i) gives its
limit law and its asymptotic risk.
\end{corollary}

The bound of Lemma~\ref{lem:refit} is deterministic and holds in every
sample, for a learned restriction set and for a penalty selected by
validation. The corollary needs more: a vanishing penalty and one weak cell
in the row. With several weak cells the limit is the
$\bm\Sigma_F$-metric projection of the Gaussian limit onto the cone that the
gates select. We give no closed form for its risk. The backtest fixes
the penalty at $10^{-5}$ in weight-sum normalization
(Section~\ref{sec:cma-setup}). We do not evaluate the bound there, so the
backtest reports empirical procedure comparisons without claiming
endpoint equivalence.

\begin{proposition}[forecast effect of a restriction]\label{prop:span}
Let $\bm Q\succ0$, let $\mathcal R$ be a set of restricted coordinates with
prescribed values $\bm r_{\mathcal R}$ and $\bar{\mathcal R}$ its
complement, and let $\bm b^\star$ minimize $\|\bm b-\bm z\|_{\bm Q}^2$
subject to $\bm b_{\mathcal R}=\bm r_{\mathcal R}$. Then for every premium
vector $\bm\pi$,
\begin{equation}\label{eq:span}
 \bm\pi^\top\bm b^\star=\bm\pi^\top\bm z
 -\bm\psi_{\mathcal R}^\top(\bm z_{\mathcal R}-\bm r_{\mathcal R}),
 \qquad
 \bm\psi_{\mathcal R}=\bm\pi_{\mathcal R}
 -\bm Q_{\mathcal R\bar{\mathcal R}}
 \bm Q_{\bar{\mathcal R}\bar{\mathcal R}}^{-1}\bm\pi_{\bar{\mathcal R}} .
\end{equation}
For sign and zero restrictions the constrained WLS fit satisfies
Equation~\eqref{eq:span} with $\mathcal R$ its active set and
$\bm r_{\mathcal R}=\bm 0$.
\end{proposition}

The vector $\bm\psi_{\mathcal R}$ is the premium left after projecting the
restricted factors on the unrestricted factors using $\bm Q$. When $\bm Q$
is the factor-return covariance and $\bm\pi$ is the corresponding
mean-return vector, $\bm\psi_{\mathcal R}$ equals the intercept in the
regression used by \citet{Huberman+Kandel:1987}.
With the admitted component held fixed, a restriction changes the forecast of asset $k$ by
$-\bm\psi_{\mathcal R}^\top\widehat{\bm\beta}_{k,\mathcal R}$, the removed
loadings times their unspanned premiums. In the setting of
Corollary~\ref{cor:deployed}, with $\bm\xi$ the Gaussian limit of
$\sqrt T(\widehat{\bm\beta}_{k\cdot}-\bm\beta_{T,k\cdot})$ and
$\psi_j=\pi_j-\bm\pi_{-j}^\top\bm\Sigma_{F,-j,-j}^{-1}\bm\Sigma_{F,-j,j}$,
the forecast error of the deployed estimator satisfies
$\sqrt T\,\bm\pi^\top(\widetilde{\bm\beta}_{k\cdot}-\bm\beta_{T,k\cdot})\to_d
\bm\pi^\top\bm\xi-\psi_j\{Z-T_E(Z,G)\}$. The component loss weights the same
loading error by $\pi_j^2$, so the two losses can order an exclusion
differently whenever $\psi_j$ and $\pi_j$ differ. In the calibration of
Section~\ref{sec:simulation} the values of $\psi_j$ for a restriction on one factor range from
$-0.63\%$ to $2.42\%$ a year against premiums of $0.00\%$ to $5.62\%$. Three
of the eleven have the opposite sign to their premium.

Sample splitting gives an exact conditional risk without the local
sequence, because the fit-set slope is independent of every gate-set choice
(the online Appendix, Proposition~S2). The split procedure has 1.82 to 2.06
times the component loss of the same-sample gate in the stable regimes,
and cross-fitting recovers part of that cost (online Appendix,
Table~\ref{tab:sim-controls}), so we deploy the same-sample gate.

\section{Monte Carlo study with known loadings} \label{sec:simulation}
\subsection{Design}\label{sec:design}
We calibrate the generator to the first 60 months of the 247-ETF,
eleven-factor panel of the backtest: 185 equity, 57 fixed-income and five
precious-metal ETFs. In the calibration window the largest pairwise factor
correlation is 0.95 and the condition number of the factor correlation
matrix is 138 (online Appendix, Table~\ref{tab:s-calibration-factors}).
True residual alpha is zero. Each condition has 60 or 120 training months,
a weak or strong calibrated signal, 200 paired replications and 512
held-out months.

We study two populations of loadings. In the first, within each sleeve
every asset loads on the same three factors, the sleeve's three largest
median OLS loadings in the calibration window, with the same direction and
its own calibrated signal variance, and its eight remaining loadings are
zero. In the aligned conditions single-factor and multi-factor signs agree. In
the conflicting conditions the single-factor slope on one factor has the
opposite sign to its loading by construction (online Appendix,
Section~\ref{app:comparators-gate}). In the
second population the loadings differ within groups and none is exactly
zero. Each loading is the asset's estimated loading in the calibration
window, shrunk toward its group mean (online Appendix,
Section~\ref{app:heterogeneous}).

The primary outcome is the component loss and the secondary outcome the
expected-return loss of Equation~\eqref{eq:losses}, in annual units with
residual alpha at its true value. The component loss depends on the factor
basis and gives no weight to a factor with a zero premium. Tuning uses
three chronological prefix folds (the online Appendix,
Section~\ref{app:forecast-algorithm}), and the replication inventory records
the seeds. Factorial conditions share innovations, so regimes average the
four conditions within each seed before paired Monte Carlo analysis, and
percentages are ratios of mean losses. The Monte Carlo design and the
original backtest scenarios were fixed before their reported runs, after
exploratory work on the same data. The single-factor arms of the second
population, the backtest shrinkage comparator and the sampling inference
were added later (online Appendix, Section~\ref{app:reproduction-status}).
The first 40 seeds of the second population were run before it was
extended to 200.

The online Appendix, Table~\ref{tab:s-comparators-gate}, adds reduced-rank
regression and a stress in which every loading reverses sign inside the
training window. Under that reversal zero loadings have lower mean loss than
all 23 fitted procedures on both outcomes. Reduced-rank regression and the
zero-loading reference were added after the original runs. The numerical
review companion holds the complete results of the 23 procedures.

\subsection{Signs from single-factor and multi-factor evidence}\label{sec:sim-signs}
Signs from single-factor evidence are wrong where the two targets conflict.
In the conflicting stable regime the single-factor gate assigns the wrong
direction to 57.72\% of the active coefficients and the multi-factor gate
to 0.06\% (online Appendix, Table~\ref{tab:s-gates}). The single-factor
gate then has 11.51 times the component loss and 8.00 times the
expected-return loss of the multi-factor gate (Table~\ref{tab:comparators}).
UniLasso has 10.89 and 5.98 times the respective losses.

Multi-factor evidence is also the better source of signs for attribution
when loadings differ within groups. The pooled direction opposes the true
loading in 37.3\% of the positions that pass the single-factor screen,
against 16.1\% for the multi-factor screen. At the penalty of ungated
HCGL, single-factor exclusion has 24.5\% ($[22.6,26.4]\%$) higher component
loss than multi-factor exclusion on average. Its expected-return loss is
7.0\% ($[0.8,13.1]\%$) lower (online Appendix, Tables~\ref{tab:r2-signs}
and \ref{tab:r2-loss}).

\subsection{Component loss against comparators}\label{sec:sim-conditional}\label{sec:sim-heterogeneous}
Table~\ref{tab:comparators} compares mean losses in the two stable regimes
of the first population. On the primary component loss, the sign-guided
Lasso improves on ungated HCGL by 53.88\% in the aligned regime and
77.25\% in the conflicting regime. Against ungated FCGL the reductions are
5\% and 68\%. Over the aligned regime cooperative Lasso and
pooled-slope shrinkage have 24\% and 22\% lower component loss than the
sign-guided Lasso, and both have higher loss in the conflicting regime.
The online Appendix, Section~\ref{app:comparators-gate}, gives the results
by condition, the fitted slopes and the rule that admits every intercept.
\begin{table}[htbp]
\centering\small
\caption{Mean loss relative to the sign-guided Lasso over 247 assets in the stable regimes of the first population. AS and CS denote aligned and conflicting loadings. Each regime averages four conditions within each of 200 paired seeds. Bold marks a negative comparator-minus-gate difference whose pointwise 95\% interval excludes zero. A dagger marks an interval spanning zero. The last row gives the gate's absolute loss in units of $10^{-4}$. The online Appendix, Table~\ref{tab:s-comparators-gate}, adds the reversal regimes, reduced-rank regression and zero loadings.}
\label{tab:comparators}
\begin{tabular}{lrrrr}
\toprule
 & \multicolumn{2}{c}{Component loss} & \multicolumn{2}{c}{Expected-return loss} \\
\cmidrule(lr){2-3}\cmidrule(lr){4-5}
Procedure & AS & CS & AS & CS \\
\midrule
OLS & 7.32 & 3.91 & 2.14 & 2.71 \\
Ridge & 2.23 & 4.26 & 1.14 & 3.00 \\
Lasso & 2.30 & 3.88 & 1.69 & 2.73 \\
UniLasso & 2.33 & 10.89 & 1.37 & 5.98 \\
Cooperative Lasso & \textbf{0.76} & 2.44 & 1.08 & 1.78 \\
Ungated HCGL & 2.17 & 4.39 & 1.40 & 3.06 \\
Ungated FCGL & 1.05 & 3.11 & 1.38 & 2.21 \\
Single-factor sign-guided Lasso & 1.80 & 11.51 & 0.98$^{\dagger}$ & 8.00 \\
Pooled-slope shrinkage & \textbf{0.78} & 1.22 & 1.06$^{\dagger}$ & \textbf{0.69} \\
\midrule
Sign-guided Lasso, loss $\times10^{4}$ & 1.287 & 2.410 & 0.504 & 0.398 \\
\bottomrule
\end{tabular}
\end{table}

When loadings differ within groups, the ratio of a loading to its standard
error rises in the order 60 weak, 120 weak, 60 strong and 120 strong. In
that order the tuned sign-guided Lasso changes the component loss of tuned
ungated HCGL by $-14.9\%$, $-5.3\%$, $+12.3\%$ and $+45.6\%$, with a mean
of $+13.0\%$ ($[9.9,16.0]\%$) (online Appendix,
Table~\ref{tab:hetero-arms}). The expected-return loss rises by 45.9\% on
average (online Appendix, Table~\ref{tab:hetero-dissent}). Cooperative Lasso has 18.5\% to 28.9\% lower component loss than
the tuned sign-guided Lasso in all four conditions.

\section{Rolling backtest of forecasts and allocations}\label{sec:application}
\subsection{Setup}\label{sec:cma-setup}
We estimate all 116 monthly origins from the raw return panels with
247 ETFs and eleven factors, an EW estimation span of 120 months,
at least 60 observations and a 120-month history cap. Expected excess
returns equal fitted loadings times the annual supplied factor premiums,
plus 100\% of the signed historical residual alpha for GLD, IAU,
SLV, SGOL and SIVR only. No cash rate is added to the optimization objective.
The eleven factors are equity, rates, investment-grade credit, high-yield
credit, emerging-market credit, FX carry, inflation, commodities, private
equity, rates volatility and FX \citep{sepp2027matf}. The private-equity
(PE) factor is a public-market replication portfolio. Its baseline loading
measures an ETF's conditional sensitivity to the proxy's return.
The shared risk proxy is twelve times the EW asset-return second moment
with span 60. The baseline matched controls use the settings of Section~\ref{sec:refit}, with no
expert loading restrictions or priors, and separately tuned comparisons use
the backtest's own chronological folds and grids.

Benchmarks allocate 20/80/0, 60/35/5 and 85/5/10\% to ACWI/AGG/GLD
for Conservative, Balanced and Growth. Optimized portfolios are long-only,
fully invested, capped at 10\% per ETF, with asset-class bands of
$\pm15$ percentage points clipped to $[0,1]$. Conservative excludes the
five metals ETFs and contains 242 investable assets. The bounded method
comparison uses a forecast tracking error (TRE) of 3\%.

Beginning in December 2016, we refit loadings through each month-end and
use the latest supplied premium dated at least one month earlier. Each
calendar trades at the first supplied close after its annual cutoff. The
twelve calendars share 105 monthly returns from January 2018 to September
2026. We charge 20 basis points per bought or sold notional for strategies
and benchmarks, annualize two-way turnover relative to NAV, and average
each performance statistic across calendars.

The 247 ETFs form a surviving cohort. The dated premiums are the public
capital market assumptions of \citet{sepp2027matf} in their current
vintage, so the exercise measures retrospective performance. A
trailing-mean control uses twelve times the recursive span-120 EW mean of
up to 120 monthly factor log returns ending one month before the cutoff.
This rule uses only returns observed before each decision. The loadings are
identical under both premium rules, so the control separates the effect of
the gate from the effect of one premium vector
(Proposition~\ref{prop:span}).
\subsection{Separately tuned procedures}\label{sec:cma-tuned}
Among procedures tuned with the full factor set and evaluated with supplied
premiums, sign-guided exclusion has the highest mean net compound annual growth
rate (CAGR) in each mandate (online Appendix, Table~\ref{tab:cma-tuned}). It exceeds
tuned ungated HCGL by 0.85, 0.90 and 0.99 percentage points per year
and pooled-slope shrinkage by 0.65, 1.18 and 0.97 points.
All three intervals for the latter comparison include zero
(Table~\ref{tab:cma-inference}). Reconstruction-based tuning chose
zero shrinkage, the individual multi-factor WLS fit, at 115 of 116 origins.
The comparison thus provides
little evidence about portfolios forced to pool loading magnitudes.

\subsection{Signs, zeros, pooling and admitted alpha at a fixed penalty}
\label{sec:cma-mechanism}\label{sec:cma-alpha}
Single-factor and multi-factor evidence disagree often in the panel. Among
ETF--origin observations in groups of two or more, both pooled screens pass
with opposite signs in 32.9\% for high-yield credit and in 19.9\% for rates
volatility. Conditional on both passing,
the shares are 74.3\% and 62.4\%, against 2.3\% to 7.5\% for FX carry,
equity, private equity and FX (online Appendix,
Table~\ref{tab:rolling-signs}). An individual sign opposes its pool in
1.2\% to 3.9\% of observations, and a passing individual signal faces a
weak pool in 5.8\% to 21.0\%.

The gate panel fixes the same-family ungated admitted alpha and varies
sign restrictions, weak-cell exclusion and pooled versus singleton
evidence. These are procedure controls, because separately tuned results
do not identify their individual contributions. The second family's panel
is in the online Appendix, Table~\ref{tab:s-fcgl-gates}.
\begin{table}[htbp]
\centering\small
\caption{Weak-cell exclusion yields larger gains than signs alone in the multi-factor controls, and pooled evidence also outperforms singleton evidence. Entries are mean paired net-CAGR differences in percentage points for HCGL at a fixed penalty. The first four contrasts hold admitted alpha at the same-family ungated value. Own alpha re-estimates admitted alpha with the gated loadings and is followed by its range across the twelve calendars. Conservative has no admitted alpha in its investable universe, so its own-alpha entry equals the combined entry. The contrasts overlap and do not form an additive decomposition. Pooling changes gate evidence while retaining penalty groups.}
\label{tab:cma-gate-panel}
\setlength{\tabcolsep}{3pt}
\fitwidth{\begin{tabular}{llrrrrrl}
\toprule
Evidence & Mandate & Signs only & Zeros only & Combined & Pooled--singleton & Own alpha & Range \\
\midrule
Single-factor sign-guided & Conservative & -0.172 & +0.085 & +0.015 & +0.126 & +0.015 & $[-0.684,0.509]$ \\
Single-factor sign-guided & Balanced & +0.132 & +0.179 & +0.383 & +0.063 & +0.272 & $[0.011,0.528]$ \\
Single-factor sign-guided & Growth & +0.267 & -0.012 & +0.373 & +0.028 & +0.293 & $[-0.262,0.874]$ \\
Sign-guided & Conservative & +0.128 & +0.419 & +0.795 & +0.900 & +0.795 & $[0.384,1.539]$ \\
Sign-guided & Balanced & +0.262 & +0.759 & +0.999 & +0.796 & +0.789 & $[0.046,1.251]$ \\
Sign-guided & Growth & +0.152 & +0.821 & +1.081 & +0.840 & +0.898 & $[-0.020,1.542]$ \\
\bottomrule
\end{tabular}}
\end{table}

The admitted residual alpha of the five metals ETFs changes with the
loadings and can change the portfolio ranking at a fixed loading
difference (the online Appendix, Table~\ref{tab:s-alpha-channels}).
\subsection{Economic value, premium sensitivity and loading geometry}
\label{sec:cma-controls}\label{sec:cma-geometry}
In baseline HCGL, realized tracking error is 3.2\% to 4.2\% against the 3\%
forecast budget and benchmark betas are 1.04 to 1.32, with the gate on or
off (online Appendix, Table~\ref{tab:cma-performance}).
With supplied premiums and own alpha, the sign-guided Lasso raises mean net
CAGR by 0.79 to 0.90 percentage points and annual turnover by 4.7 to
15.0 percentage points (Table~\ref{tab:cma-gate-panel} and the online
Appendix, Table~\ref{tab:cma-performance}). The gain is positive in all twelve calendars for Conservative and
Balanced and eleven for Growth. These calendars share the same return
months. We therefore resample months jointly across calendars and
procedures \citep{Politis+Romano:1994} and give a HAC statistic for the
mean monthly difference \citep{Newey+West:1987}. For the fixed-penalty own-alpha
comparison, only Conservative's interval lies above zero.
\begin{table}[htbp]
\centering\small
\caption{Paired differences in mean net CAGR (annual percentage points), with the Newey--West $t$-statistic for the mean monthly return difference in parentheses and the pointwise 95\% stationary-bootstrap interval for the CAGR difference in brackets. All rows use the same 105 months. The final panel fixes every PE loading at zero and retains the eleven-factor sign screen.}
\label{tab:cma-inference}
\begin{tabular}{lccc}
\toprule
Contrast & Conservative & Balanced & Growth \\
\midrule
\multicolumn{4}{l}{\textit{Fixed penalty, own alpha minus ungated HCGL}} \\
Sign-guided Lasso & $+0.795$ $(2.29)$ & $+0.789$ $(1.81)$ & $+0.898$ $(1.95)$ \\
 & $[0.126,\,1.508]$ & $[-0.154,\,1.781]$ & $[-0.135,\,1.934]$ \\
Single-factor sign-guided Lasso & $+0.015$ $(0.09)$ & $+0.272$ $(0.67)$ & $+0.293$ $(0.73)$ \\
 & $[-0.660,\,0.662]$ & $[-0.638,\,1.154]$ & $[-0.626,\,1.222]$ \\
\addlinespace
\multicolumn{4}{l}{\textit{Separately tuned, sign-guided Lasso minus comparator}} \\
Ungated HCGL & $+0.848$ $(2.54)$ & $+0.902$ $(2.11)$ & $+0.989$ $(2.15)$ \\
 & $[0.215,\,1.528]$ & $[-0.022,\,1.875]$ & $[-0.020,\,2.001]$ \\
Ungated FCGL & $+0.652$ $(2.16)$ & $+0.594$ $(1.94)$ & $+0.489$ $(1.51)$ \\
 & $[0.080,\,1.271]$ & $[-0.058,\,1.255]$ & $[-0.175,\,1.168]$ \\
Cooperative Lasso & $+0.611$ $(2.08)$ & $+0.517$ $(1.76)$ & $+0.551$ $(1.76)$ \\
 & $[0.064,\,1.201]$ & $[-0.100,\,1.144]$ & $[-0.057,\,1.182]$ \\
Pooled-slope shrinkage & $+0.651$ $(1.39)$ & $+1.177$ $(1.87)$ & $+0.966$ $(1.33)$ \\
 & $[-0.332,\,1.616]$ & $[-0.025,\,2.393]$ & $[-0.273,\,2.157]$ \\
\addlinespace
\multicolumn{4}{l}{\textit{Trailing-mean premiums, sign-guided gate on minus off}} \\
Sign-guided Lasso & $-0.263$ $(-1.05)$ & $-0.095$ $(-0.21)$ & $-0.128$ $(-0.31)$ \\
 & $[-0.665,\,0.152]$ & $[-0.745,\,0.620]$ & $[-0.738,\,0.499]$ \\
\addlinespace
\multicolumn{4}{l}{\textit{PE loadings fixed at zero, sign-guided minus ungated HCGL}} \\
Supplied premiums & $+0.498$ $(1.29)$ & $+0.280$ $(0.66)$ & $+0.587$ $(1.14)$ \\
 & $[-0.383,\,1.294]$ & $[-0.813,\,1.393]$ & $[-0.669,\,1.848]$ \\
Trailing-mean premiums & $-0.405$ $(-1.26)$ & $-0.225$ $(-0.77)$ & $-0.349$ $(-0.98)$ \\
 & $[-0.985,\,0.132]$ & $[-0.703,\,0.276]$ & $[-0.973,\,0.246]$ \\
\bottomrule
\end{tabular}
\end{table}

In baseline HCGL the certainty-equivalent gain is positive at risk aversions of
2, 5 and 10 and shrinks with risk aversion (the online Appendix,
Table~\ref{tab:s-fresh-ce}). The second
penalty family reproduces the net-return gains within 0.08 percentage
points.

With trailing-mean premiums the baseline net-CAGR differences are
$-0.26$, $-0.10$ and $-0.13$ points against ungated HCGL and
$-0.18$, $-0.05$ and $-0.09$ points against fixed-penalty cooperative Lasso
(online Appendix, Table~\ref{tab:s-fresh-controls}). All six bootstrap
intervals contain zero.
The gross return contrast with ungated HCGL also changes sign. In the
baseline HCGL comparison with supplied premiums, Conservative
gains
0.76 points of benchmark alpha (95\% interval 0.12 to 1.40) and 0.081 of
cash-excess Sharpe (0.013 to 0.164). The intervals of the equal-weight
mean across mandates span zero for both statistics (online Appendix,
Section~\ref{app:rolling-evidence}).
In baseline HCGL with supplied premiums, the PE proxy receives a 69.2\%
share of the mean squared change in ETF expected returns when the gate is
switched on. The numerator averages the PE component times the total
forecast change across ETFs and dates. This signed share describes forecast
attribution. Portfolio gains depend on the resulting weights and subsequent
returns. The forecast changes correlate 0.029 with next-month excess returns
under supplied premiums and 0.039 under trailing premiums.

We therefore fix every ETF's PE loading at zero in both fits, retain the
original sign screen and reoptimize. With supplied premiums the net-CAGR
gains for HCGL (FCGL) are 0.498 (0.559) points for Conservative, 0.280
(0.315) for Balanced and 0.587 (0.581) for Growth. All six pointwise 95\%
intervals span zero. Annual turnover rises by 14.2 to 21.6 points across
these comparisons. Omitting PE from the screen as well leaves 0.021 points
for Balanced HCGL. With trailing premiums and the original screen the six
differences range from $-0.415$ to $-0.223$ points (online Appendix,
Table~\ref{tab:pe-zero-cagr}).
In the baseline model, a stricter threshold improves Balanced and Growth
returns when alpha is fixed and reduces them when alpha is re-estimated
(the online Appendix).

Portfolio returns, loading smoothness and reconstruction rank procedures
differently. In baseline HCGL the fixed-penalty gate raises loading-step
variation by 14.24\% and standardized next-month reconstruction loss
by 2.91\% relative to the ungated HCGL fit (the online Appendix,
Table~\ref{tab:cma-stability}). The gate moves loadings along the direction the data identify least: the
smallest-eigenvalue direction of the factor correlation matrix holds
42.46\% of the squared gate-on minus gate-off loading difference (the
online Appendix, Figure~\ref{fig:loading-geometry}).

\section{Discussion}\label{sec:discussion}
We introduced the sign-guided Lasso, whose sign and zero restrictions come
from the pooled multi-factor evidence of a learned cluster of assets. We derived
the Gaussian risk of the gated, sign-clipped WLS coordinate, whose
crossover between exclusion and release is at $|\beta|/s_z=1$ for an
independent gate (Corollary~\ref{cor:crossover}). We proved that the
feasible gate attains that risk in a weak cell (Theorem~\ref{thm:limit}).
The penalized refit lies within $\lambda c_J$ of constrained WLS
(Lemma~\ref{lem:refit}), and a restriction moves the forecast through the
unspanned premium of its factor (Proposition~\ref{prop:span}).

The two restrictions help under different conditions. The sign restriction
depends on the target of its evidence. In the conflicting stable regime the
single-factor rule has 11.51 times the component loss of the sign-guided
Lasso. Given multi-factor evidence, the sign restriction adds little to an
exclusion rule: between $-1.1\%$ and $+1.9\%$ of component loss when loadings differ
within groups (online Appendix, Section~\ref{app:heterogeneous}). Imposed
alone at the penalty of ungated HCGL, the pooled
signs raise the component loss of ungated HCGL by 3.3\% on average in
those conditions. Exclusion carries the effect of the gate, and the
ratio of a loading to its standard error gives its direction. With sparse
loadings and common signs the gate lowers the component loss of ungated
HCGL by up to 80.4\%. With dense loadings that differ within groups the change runs
from $-14.9\%$ to $+45.6\%$ as that ratio rises, with a mean of
$+13.0\%$. The boundary of
Corollary~\ref{cor:crossover} has the sign of the zero-penalty difference
between exclusion and release in all twelve stable conditions and misses
its size by 6\% to 26\% with common signs (online Appendix,
Section~\ref{app:heterogeneous}). The penalty of ungated HCGL reverses that
ordering at 60 strong-signal months. In the second population of
Section~\ref{sec:design} the gate sets 80\% to 90\% of the positions that
oppose their group to zero,
and the expected-return loss rises in all four conditions, with one
interval that spans zero.

These results change how signs and exclusions should be used. Where signs
are imposed for attribution and the factors are correlated, they should
come from the multi-factor regression. When loadings differ within groups, single-factor exclusion has 24.5\% higher component loss than multi-factor
exclusion and 7.0\% lower expected-return loss. Our evidence does not support imposing pooled
signs on an ungated fit when loadings differ within groups.
Exclusion is supported for the component loss when loadings are small
relative to their standard errors, with short histories and weak signals.
In the second population cooperative Lasso, which penalizes sign
disagreement without excluding, has 18.5\% to 28.9\% lower component loss
than the gate in every condition.

The portfolio evidence depends on the mandate, the admitted loadings and
the premium inputs. With supplied premiums, only Conservative's baseline
HCGL gain has a pointwise interval above zero. With PE excluded from both
fit and screen, Conservative and Growth retain estimated gains of 0.44 to
0.57 points across penalty families. Balanced gains only 0.02 to 0.19 points.
All these intervals span zero, and with the original screen the estimated
gains turn negative under trailing premiums.
The limits are those of one calibration, one cohort and a first-order
theory. Both simulated populations use the first 60 months of one 247-ETF
universe. The second population understates how often a strong individual signal
faces a weak pool for four of eleven factors, so its measured cost of
exclusion is likely a lower bound. The simulations have two or three groups per dataset and the
backtest 8 to 16. We did not vary the cut fraction of 0.6, the group
multiplier or the equal pooling weights, and the backtest does not test a fixed intensity of pooled-slope
shrinkage. Theorem~\ref{thm:limit} and Corollary~\ref{cor:deployed} hold
for fixed $N$ and $M$, independent dates and equal date weights, and they
do not describe a penalty selected by validation or a fixed EW span. The
backtest uses a surviving cohort,
current-vintage premiums and twelve calendars on the same 105 months. Its
tuning targets reconstruction, and its attribution identifies no causal
premium effect.

\section*{Acknowledgments and declarations}
\noindent\textbf{Acknowledgments.} The author thanks colleagues at LGT Bank
for feedback on the methodology and its applications to portfolio
optimization and capital market assumptions.

\noindent\textbf{Disclosure statement.} The author is employed by LGT
Bank. The bank had no role in the design of the method, the analysis, or
the decision to submit the work for publication. The author declares no
other competing interest. This study uses simulations and market data, and
no human-participant or animal experiment was conducted.

\noindent\textbf{Funding.} This research did not receive any specific grant
from funding agencies in the public, commercial, or not-for-profit sectors.

\noindent\textbf{Author contributions.} Artur Sepp is the sole author.

\noindent\textbf{Use of AI-assisted tools.} The author used Anthropic
Claude (Claude Fable) and OpenAI Codex (GPT Astra) for analysis-code design, drafting, review,
debugging, numerical and derivation checks, and prose editing. The author reviewed the analysis and takes responsibility for its scientific content.

\noindent\textbf{Data and code availability.}
The \texttt{factorlasso} package is public at
\url{https://github.com/ArturSepp/factorlasso}. A versioned replication
archive is planned for release on acceptance. The numerical review
companion includes a synthetic worked example, paired scores, rolling sign
diagnostics, attribution tables, inference and calendar NAVs. Full final-fit outputs, frozen executable
sources and original market inputs are retained separately. The companion
is not a standalone rerun archive. The calibrated generator reproduces the 3,200 datasets of the first population from recorded seeds without the underlying ETF prices.
The second simulated population retains its frozen generator, seed-level losses
and one full audit dataset per condition.
The portfolio optimizations used the open-source CLARABEL solver. The dated
factor premiums are public \citep{sepp2027matf} and are part of the
replication archive, and external distribution of the monthly return panels
remains subject to applicable permissions. No public archive of the present results is
claimed before deposit.

\noindent\textbf{Supplementary materials.} The online Appendix contains the
proofs, the forecast algorithm, the results of both studies that the article uses, the
backtest controls and the computational checks
(Section~\ref{app:reproduction-status}). The replication inventory submitted for journal review describes the
computational materials and their access conditions. The review files
are separate from this preprint.

\clearpage
\singlespacing
\phantomsection
\pdfbookmark[1]{References}{references}

\clearpage
\phantomsection
\pdfbookmark[0]{Online Appendix}{appendix}
\setlength{\emergencystretch}{2em}
\setcounter{section}{0}
\setcounter{equation}{0}
\setcounter{proposition}{0}
\setcounter{figure}{0}
\setcounter{table}{0}
\renewcommand{\theproposition}{S\arabic{proposition}}
\providecommand{\theHproposition}{}
\renewcommand{\theHproposition}{S.\arabic{proposition}}
\renewcommand{\theHsection}{S.\arabic{section}}
\renewcommand{\theHequation}{S.\arabic{equation}}
\renewcommand{\theHtable}{S.\arabic{table}}
\renewcommand{\theHfigure}{S.\arabic{figure}}
\addtocontents{toc}{\protect\setcounter{tocdepth}{2}}
\renewcommand{\thesection}{S\arabic{section}}
\renewcommand{\theequation}{S\arabic{equation}}
\renewcommand{\thetable}{S\arabic{table}}
\renewcommand{\thefigure}{S\arabic{figure}}
\setcounter{tocdepth}{2}
\makeatletter
\renewcommand{\l@section}{\@dottedtocline{1}{0em}{2.8em}}
\renewcommand{\l@subsection}{\@dottedtocline{2}{2.8em}{3.8em}}
\makeatother
\begin{center}
{\LARGE Online Appendix\par}
\vspace{1em}
{\large A Sign-Guided Lasso for Multi-Response Regression\\with Correlated Predictors\par}
\vspace{1em}
Artur Sepp\\
Quantitative Analytics, LGT Bank, Zurich, Switzerland\\
November 2026
\end{center}
\bigskip
This supplement supports the paper's analysis of expected-return forecasts
constructed from estimated factor loadings, factor-premium inputs and an
explicit residual-alpha rule. It contains the reference-theory proofs, an
algorithm specification, the backtest and economic results, the common-sign
simulations and the heterogeneous-loading study. Throughout, HCGL denotes the hierarchical-clustering
group Lasso refit of the main text and FCGL the factor-cluster group Lasso,
its second penalty family.

The tables keep the procedure names of the computations. With the HCGL
refit, sign-guided exclusion is the sign-guided Lasso of the article, and
single-factor sign-guided exclusion is the single-factor sign-guided Lasso.
The captions also call the first sign-guided pooled exclusion, sign-guided
pooling and sign-guided HCGL. Common-sign refers to the first population of
Section~\ref{sec:design} of the article, and heterogeneous to the second.
The matched penalty is the penalty that ungated HCGL selects. Component MSE
is the component loss. Expected-return MSE and the total forecast loss are
the expected-return loss, and the full mean loss adds the estimated
intercept. Historical, lagged historical and trailing premiums are the
trailing-mean premiums of the article. The numerical review companion is
the set of saved tables submitted for review. The replication archive is
planned for release on acceptance, and the replication inventory lists
both.

\clearpage
\begingroup\small
\tableofcontents
\endgroup
\clearpage
\section{Proofs for the sign-guided gate and decision losses}\label{app:theory}

This section proves the analytical statements in the main article.
The finite-sample Gaussian calculations use fixed complete designs, fixed
analysis units, deterministic weights and known covariance matrices. Pooling
weights are fixed or supplied independently of the observations used in those
calculations. The separate split-sample result conditions on all gate data;
the large-sample result instead permits learned groups under an explicit
finite-family coherence condition. Neither argument gives the exact risk of
the learned-group penalized refit. Section~\ref{app:limit-proof} proves the
limit experiment of the feasible gate, and Section~\ref{app:refit-proof} the
refit lemma, the deployed-estimator corollary and the forecast identity.
Section~\ref{app:marginal-theory} gives
the single-factor sign-guided gate argument and its distinct sign-agreement assumption.

\subsection{Loss bounds and allocation regret}\label{app:decision-proofs}

For any row error $\bm\delta$ and positive-definite factor covariance
$\bm\Sigma_F$, write $\bm v=\bm\Sigma_F^{1/2}\bm\delta$. Then
\[
 (\bm\pi^\top\bm\delta)^2
 =\{(\bm\Sigma_F^{-1/2}\bm\pi)^\top\bm v\}^2
 \leq(\bm\pi^\top\bm\Sigma_F^{-1}\bm\pi)\|\bm v\|_2^2,
\]
by Cauchy--Schwarz. Also, with
$\bm D_\pi=\operatorname{diag}(\pi_1^2,\ldots,\pi_M^2)$,
\[
 \bm\delta^\top\bm D_\pi\bm\delta
 =\bm v^\top\bm\Sigma_F^{-1/2}\bm D_\pi\bm\Sigma_F^{-1/2}\bm v
 \leq\lambda_{\max}(\bm\Sigma_F^{-1/2}\bm D_\pi\bm\Sigma_F^{-1/2})
       \|\bm v\|_2^2.
\]
Summing over assets and dividing by $N$ proves the bounds of
Section~\ref{sec:setup} of the article,
\begin{equation}\label{eq:supp-loss-bounds}
 L_\mu\leq\bigl(\bm\pi^\top\bm\Sigma_F^{-1}\bm\pi\bigr)L_{\mathrm{pred}},\qquad
 L_{\mathrm{attr}}\leq\lambda_{\max}\!\bigl(\bm\Sigma_F^{-1/2}\bm D_\pi\bm\Sigma_F^{-1/2}\bigr)L_{\mathrm{pred}}.
\end{equation}
The constant $\bm\pi^\top\bm\Sigma_F^{-1}\bm\pi$ is the squared Sharpe
ratio of the maximal-Sharpe factor combination when premiums, horizon and
covariance refer to the same tradable payoffs. The vector $\bm\pi$ is fixed and expressed
in units compatible with the loading matrix and covariance. These are
deterministic bounds, so expectations preserve them when the losses are
integrable; they do not preserve rankings between estimators.

For the allocation claim, let the common nonempty feasible set $\mathcal W$
lie in $\{\bm w:\|\bm\Omega_A^{1/2}(\bm w-\bm b)\|_2\leq q\}$,
where $\bm\Omega_A$ is positive definite and $q\geq0$. The subscript
distinguishes portfolio covariance from the residual covariance below.
Suppose the maxima of
$U_\mu(\bm w)=\bm\mu^\top\bm w-g(\bm w)$ and
$U_{\widehat\mu}(\bm w)=\widehat{\bm\mu}^\top\bm w-g(\bm w)$
are attained at $\bm w_\star$ and $\widehat{\bm w}$, respectively, with the
same known, finite-valued penalty $g$ on $\mathcal W$. No convexity of $g$
is needed for this argument. With $\bm e=\widehat{\bm\mu}-\bm\mu$,
optimality and dual-norm Cauchy--Schwarz give
\begin{align}
 0\leq U_\mu(\bm w_\star)-U_\mu(\widehat{\bm w})
 &\leq\bm e^\top(\widehat{\bm w}-\bm w_\star)\notag\\
 &\leq\|\bm\Omega_A^{-1/2}\bm e\|_2
       \|\bm\Omega_A^{1/2}(\widehat{\bm w}-\bm w_\star)\|_2\notag\\
 &\leq2q\sqrt{\bm e^\top\bm\Omega_A^{-1}\bm e}.
 \label{eq:supp-objective-regret}
\end{align}
The first inequality on the right follows by subtracting
$U_{\widehat\mu}(\bm w_\star)-U_{\widehat\mu}(\widehat{\bm w})\leq0$;
the final inequality uses the triangle inequality around $\bm b$.
For $g=0$ this is the regret bound of Section~\ref{sec:setup} of the
article. For general $g$ its left side
is $\bm\mu^\top(\bm w_\star-\widehat{\bm w})
-g(\bm w_\star)+g(\widehat{\bm w})$, so it is objective regret, not
unpenalized return regret. Fixed residual expected returns give
$\bm e=\bm\Delta\bm\pi$. No realized-return guarantee follows.

\subsection{Population targets and the joint Gaussian law}\label{app:joint-proof}

In the centered exogenous model, multiplying the cluster-mean equation by
$x_j$, taking expectations and dividing by $\Sigma_{F,jj}>0$ gives
Equation~\eqref{eq:marginal-target}. Write
$B_j=\sum_{k\in\mathcal C}\beta_{kj}$ and
$L_j=\sum_{k\in\mathcal C}\sum_{\ell\ne j}
\beta_{k\ell}\Sigma_{F,j\ell}$. Then
$m\Sigma_{F,jj}b_{j,\mathcal C}=\Sigma_{F,jj}B_j+L_j$ and
$m\gamma_{j,\mathcal C}=B_j$. The triangle inequality yields
\[
 |L_j|\leq\sum_{k\in\mathcal C}\sum_{\ell\ne j}
 |\beta_{k\ell}|\,|\Sigma_{F,j\ell}|.
\]
Thus strict domination of this upper bound by
$\Sigma_{F,jj}|B_j|$ establishes equality of the nonzero single-factor and
multi-factor pooled signs. Replacing $|B_j|$ by
$\sum_k|\beta_{kj}|$ is valid only under within-factor coherence. For
example, two rows $(1,-0.5)$ and $(-0.9,-0.5)$ and unit factor variances
with correlation $0.2$ have $\gamma_{1,\mathcal C}=0.05$ and
$b_{1,\mathcal C}=-0.05$, although the sum-of-absolute-effects inequality
would read $1.9>0.2$. Even a correct pooled sign need not describe each
member or identify its support.

For Proposition~\ref{prop:joint-law}, assume the error array is jointly
Gaussian with mean zero and covariance
$\operatorname{Cov}(\varepsilon_{tk},\varepsilon_{sk'}\mid\bm X)
=\Gamma_{ts}\Omega_{kk'}$. Both covariance matrices are known and
positive semidefinite. Let $\bm W$ be deterministic, diagonal and
nonnegative, with $\bm D^\top\bm W\bm D$ invertible. The complete design
$\bm D=[\bm1,\bm X]$ and analysis units are fixed. In particular, arbitrary
standardization by the fit responses' own sample variances is not a fixed
linear transformation and is outside this exact law. For
$\bm L=\bm S(\bm D^\top\bm W\bm D)^{-1}\bm D^\top\bm W$,
full weighted rank gives $\bm L\bm1=0$ and $\bm L\bm X=\bm I_M$. Hence
\[
 \widehat{\bm\beta}=\bm\beta+\bm\varepsilon^\top\bm L^\top,
 \qquad
 \bm G=\bm A\bm\beta+\bm A\bm\varepsilon^\top\bm L^\top.
\]
For fixed $\bm A$ all these quantities are linear in the same Gaussian
array and are jointly Gaussian. Expanding one covariance gives
\[
 \operatorname{Cov}(\widehat\beta_{kj},\widehat\beta_{k'\ell})
 =\sum_{t,s}L_{jt}L_{\ell s}\Gamma_{ts}\Omega_{kk'}
 =\Omega_{kk'}(\bm L\bm\Gamma\bm L^\top)_{j\ell}.
\]
Multiplying on the asset indices by $\bm A$ gives the other two covariances
in Equation~\eqref{eq:joint-cov}, and expectation gives the stated means.
For externally supplied random groups the same calculation holds conditional
on them only when their independence preserves this Gaussian model.
Estimated HC1 scales and groups selected on these Gaussian observations are
not fixed quantities in this proof.

For equal averaging weights $\bm a$ on $m$ members, equicorrelation gives
\[
 \bm a^\top\bm\Omega\bm a
 =\frac{m\sigma^2+m(m-1)r\sigma^2}{m^2}
 =\sigma^2\frac{1+(m-1)r}{m}.
\]
For $m>1$, feasibility requires $-1/(m-1)\leq r\leq1$. When this
variance is positive, dividing the individual standard deviation by the
pooled standard deviation gives $\sqrt{m/\{1+(m-1)r\}}$. At the lower
endpoint the average residual can be deterministic and the finite precision
ratio is undefined; at $r=1$ it is one. Unequal member variances require the
full quadratic form and need not improve upon the least noisy member.

\subsection{Population illustration of sign reversal}
\begin{figure}[htbp]
\centering
\includegraphics[width=0.6\linewidth]{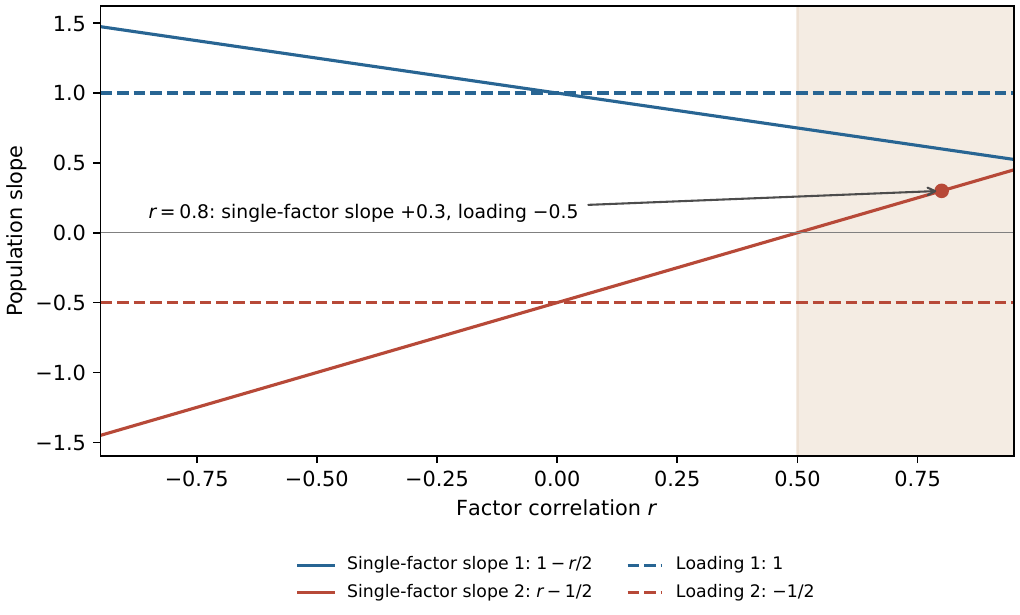}
\caption{Factor correlation above $0.5$ reverses the single-factor sign of a
loading of $-0.5$ without any sampling noise. Solid curves show
population single-factor slopes and dashed lines show the fixed loadings
$(1,-0.5)^\top$ for two factors with unit variances and correlation $r$. In the shaded region $r>0.5$, the single-factor slope on the second factor
is positive despite its negative loading. At $r=0.8$ the
values are $0.3$ and $-0.5$. The covariance calculation is independently
reconstructed by noiseless regressions at all 191 plotted correlations.}
\label{fig:a2-sign-reversal}
\end{figure}

Figure~\ref{fig:a2-sign-reversal} illustrates Equation~\eqref{eq:marginal-target}
for two factors.
\FloatBarrier
\subsection{Half-line moments, clipped risk and exclusion cost}\label{app:risk-proof}

First take $s_z>0$, $s_g>0$, $|\rho|<1$ and finite $\tau\geq0$.
Let $U=(G-\gamma)/s_g$. Gaussian conditioning gives
$Z\mid U=u=m(u)+dV$, where $V\sim N(0,1)$,
$m(u)=\beta+\rho s_zu$, and $d=s_z\sqrt{1-\rho^2}$.
To derive the half-line moments, set $c=-m/d$ and use
\[
 \int_c^\infty\phi(v)\,dv=\Phi(-c),\quad
 \int_c^\infty v\phi(v)\,dv=\phi(c),\quad
 \int_c^\infty v^2\phi(v)\,dv=\Phi(-c)+c\phi(c).
\]
The last two identities follow by integration by parts from
$\phi'(v)=-v\phi(v)$. Expanding $(m+dv)$ and $(m+dv)^2$ over $v>c$
gives
\begin{align*}
 H_1^+(m,d)&=m\Phi(m/d)+d\phi(m/d),\\
 H_2^+(m,d)&=(m^2+d^2)\Phi(m/d)+md\phi(m/d).
\end{align*}
Subtracting these from the full moments $m$ and $m^2+d^2$ gives
$H_1^-(m,d)=m\Phi(-m/d)-d\phi(m/d)$ and
$H_2^-(m,d)=(m^2+d^2)\Phi(-m/d)-md\phi(m/d)$.
These are moments of the clipped variables, including their atom at zero,
and are not moments conditional on being above or below zero.

The negative, weak and positive gate regions are $U<a$, $a<U<b$ and
$U>b$, up to endpoints of probability zero, where
$a=-\tau-\gamma/s_g$ and $b=\tau-\gamma/s_g$. Total expectation over
these regions gives Equation~\eqref{eq:moments}; on the weak region release
adds $m(u)$ to the first-moment integrand and $m(u)^2+d^2$ to the second.
Expanding $(T_A-\beta)^2$ proves
$R_A=M_{2,A}-2\beta M_{1,A}+\beta^2$, and the definitions of expectation
and variance give the bias and variance statements in
Proposition~\ref{prop:risk}.

For Corollary~\ref{cor:crossover} the estimators coincide off the weak
region. On that region their squared errors differ by
$\beta^2-(Z-\beta)^2$. Conditional on $U=u$,
\[
 E[(Z-\beta)^2\mid U=u]
 =s_z^2\{1-\rho^2+\rho^2u^2\}.
\]
Using
$\int_a^b u^2\phi(u)\,du=p_0+a\phi(a)-b\phi(b)$, with
$p_0=\Phi(b)-\Phi(a)$, proves Equation~\eqref{eq:crossover}.
When $\rho=0$ and $p_0>0$, exclusion has strictly smaller risk exactly when
$\beta^2<s_z^2$. Equality holds at $\beta^2=s_z^2$ or $p_0=0$; for
positive $s_g$ and $\tau=0$, $p_0=0$. With $\rho\ne0$ the truncated
second-moment term cannot be dropped. The same passing-gate clipping terms
cancel in this difference; they remain part of each policy's total risk.

On the event $C$ that a passed gate opposes the sign of $Z$, clipping replaces
$Z$ by zero. Its change in squared error is
$\beta^2-(Z-\beta)^2=2\beta Z-Z^2$, so clipping changes the risk by
$E[(2\beta Z-Z^2)\mathbf 1_C]$ relative to the unclipped estimators
$Z\,\mathbf 1\{\text{nonweak}\}$ and $Z$. If the passed direction agrees with nonzero $\beta$, then
$\beta Z\leq0$ on $C$ and the change is nonpositive. That implication
does not hold for a wrong-sign gate.

\paragraph{Degenerate cases.}
When $d=0$, define $H_q^+(m,0)=\max(m,0)^q$ and
$H_q^-(m,0)=\min(m,0)^q$, for $q=1,2$. This includes $|\rho|=1$;
split any numerical integral at $m(u)=0$ as well as at its gate thresholds.
When $s_z=0$, $Z=\beta$ deterministically and the same formulas apply
with $m(u)=\beta$, $d=0$; no correlation parameter is needed.
When $s_g=0$ and finite $\tau$, $G=\gamma$ is deterministic: nonzero
$\gamma$ supplies its sign and $\gamma=0$ supplies a weak gate. Apply the
corresponding single-action moments directly rather than divide by $s_g$.
In particular the deterministic zero gate is weak even at $\tau=0$; it is
not obtained by blindly taking a zero-variance limit of a centered random
gate. These conventions use the strict sign clauses in
Equation~\eqref{eq:clipped-estimators}.

For a row of coefficient errors $\bm e$, expanding the square proves
\begin{equation}\label{eq:supp-functional-risk}
 E[(\bm\pi^\top\bm e)^2]
 =\sum_j\pi_j^2E[e_j^2]
 +2\sum_{j<\ell}\pi_j\pi_\ell E[e_je_\ell].
\end{equation}
Component risk is only the first sum. Cross moments contain both covariance
and products of biases; they need not vanish even if the processed errors
are independent. Thus the scalar theorem alone does not give functional risk.

\begin{figure}[htbp]
\centering
\includegraphics[width=0.8\linewidth]{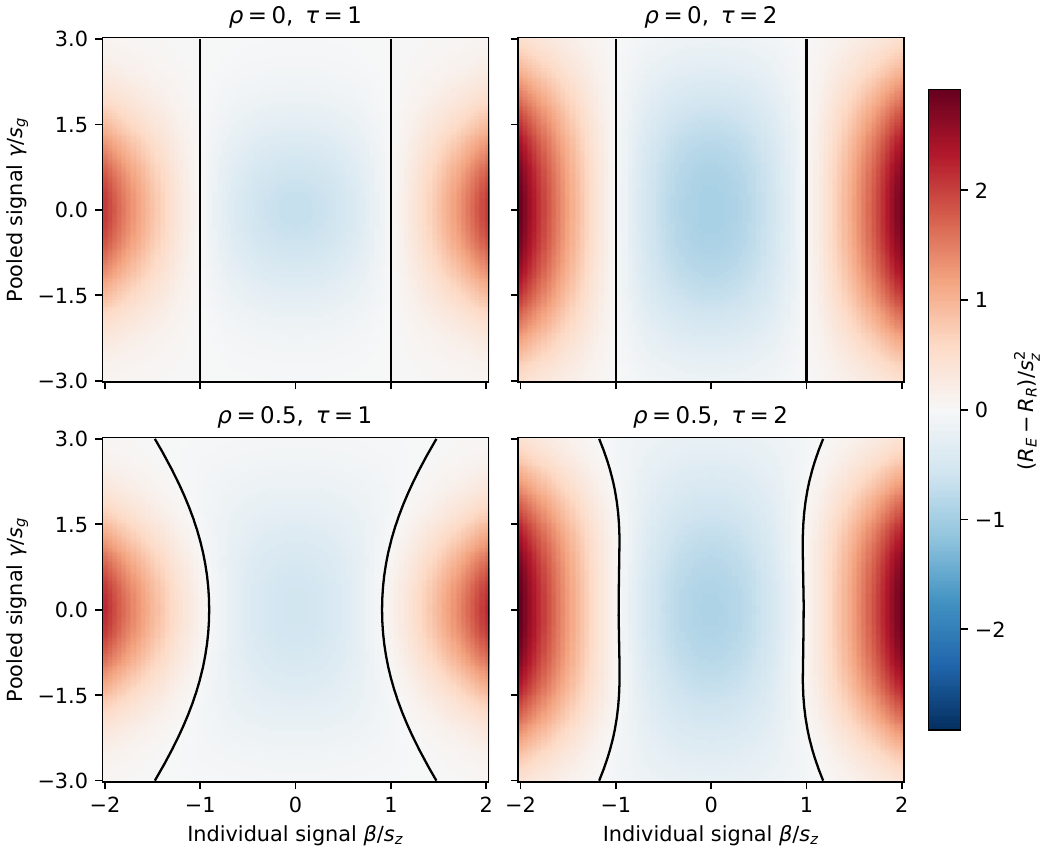}
\caption{Exclusion beats release below the crossover $|\beta|/s_z=1$ for an
independent gate, and same-sample dependence moves the boundary.
Exclusion-minus-release risk $(R_E-R_R)/s_z^2$ of the two reference
estimators in the fixed-group, known-scale joint Gaussian reference, against
the individual and pooled signals. Rows give $\rho=0$ and $\rho=0.5$ and
columns the thresholds $\tau=1$ and $\tau=2$. Blue favors exclusion, red favors release
and black is the zero contour. At $\rho=0$ the crossover is $|\beta|/s_z=1$
wherever the weak probability is positive, and at $\rho=0.5$ the boundary
moves with the pooled signal. All 39,204 plotted values are checked against
independent weak-region quadrature. Independent numerical integration in
the reverse conditioning direction agrees with Equation~\eqref{eq:moments}
of the article to a relative tolerance of $3\times10^{-8}$ over 724 cases
and to $2\times10^{-10}$ over 48 cases.}
\label{fig:a2-risk-crossover}
\end{figure}

Figure~\ref{fig:a2-risk-crossover} plots the exclusion-minus-release risk of
Corollary~\ref{cor:crossover} of the main text over the individual and
pooled signals at $\rho=0$ and $\rho=0.5$.

\subsection{Sign-guided gate consistency with learned groups}\label{app:conditional-proof}
\begin{proposition}[large-sample sign recovery of the sign-guided gate]\label{prop:gate}
Let complete dates be independent and identically distributed under
Equation~\eqref{eq:setup}, with $E[\bm\varepsilon_t\mid\bm x_t]=\bm0$,
finite fourth moments of factors and errors, positive-definite
$\bm\Sigma_F$, fixed $N,M$ and equal date weights. All population quantities
are in fixed limiting analysis units: raw units or population-standardized
units with positive variances. Empirical centering and optional sample
standardization are allowed, and their additional scale factors in these
units are $1+O_p(T^{-1/2})$.

Let $\mathfrak C$ be a finite deterministic family of nonempty asset subsets,
and suppose $\Pr(\widehat{\mathcal P}_T\subseteq\mathfrak C)\to1$.
For each $\mathcal C\in\mathfrak C$ and factor $j$, all nonzero
$\beta_{kj}$ in that cluster have the same sign. Call the pair relevant if
at least one such coefficient is nonzero, and suppose every relevant pair
has $|\gamma_{j,\mathcal C}|\geq\delta>0$. Define
$\bm d_t=(1,\bm x_t^\top)^\top$, $\bm H=E[\bm d_t\bm d_t^\top]$,
$\bar\varepsilon_{t,\mathcal C}=m^{-1}\sum_{k\in\mathcal C}\varepsilon_{tk}$ and
\begin{equation}\label{eq:conditional-influence}
 \omega_{j,\mathcal C}^2=
 \left[\bm S\bm H^{-1}
 E\{\bm d_t\bm d_t^\top\bar\varepsilon_{t,\mathcal C}^{\,2}\}
 \bm H^{-1}\bm S^\top\right]_{jj}.
\end{equation}
Require $0<c\leq\omega_{j,\mathcal C}^2\leq C<\infty$ for every candidate
pair, including null pairs. Then the HC1 statistic satisfies
$T\widehat V_{jj,\mathcal C}\to_p\omega_{j,\mathcal C}^2$.
If $\tau_T\geq0$ is
deterministic with $\tau_T=o(\sqrt T)$, then the probability that the gate of
Equation~\eqref{eq:gate} with multi-factor evidence assigns the correct sign to
every nonzero $\beta_{kj}$ tends to one. If also $\tau_T\to\infty$, the
probability that it retains any cell with $\gamma_{j,\mathcal C}=0$ tends to
zero.
\end{proposition}
The proof establishes root-$T$ consistency of every candidate pooled slope,
the positive limit of $T\widehat V$, and a union bound over the finite
family. The standard error itself tends to zero. With empirical scaling,
the displayed score limit need not be the full asymptotic variance of the
centered slope.
Proposition~\ref{prop:gate} is a gate-consistency result, not calibrated
inference.
Coherence makes a null pooled multi-factor slope equivalent to all members
having a zero loading on that factor. A nonzero pooled slope can still
retain a zero member loading. The result therefore gives neither individual
support recovery nor a risk guarantee for the penalized refit, and its
growing-sample condition excludes a fixed EW span.

Here the design is random and Gaussianity is unnecessary. Work in fixed
population analysis units with an intercept in each
regression. If a column is standardized, these are its population-standardized
units; otherwise they are its stated fixed units. Assume iid dates,
$E[\bm\varepsilon_t\mid\bm x_t]=0$, fixed $N,M$, finite fourth moments
of every factor and residual, complete data, equal date weights, and
$\bm\Sigma_F\succ0$. With $\bm d_t$, $\bm H$ and
$\bar\varepsilon_{t,\mathcal C}$ as in Proposition~\ref{prop:gate}, the
matrix $\bm H$ is positive definite, and $\omega_{j,\mathcal C}^2$ of
Equation~\eqref{eq:conditional-influence} is the limiting HC1 score
variance.

Let $\mathfrak C$ be a fixed finite family of nonempty asset subsets, with
$\Pr(\widehat{\mathcal P}_T\subseteq\mathfrak C)\to1$. For each candidate
cluster and factor, assume all nonzero member coefficients share one sign.
For every pair require $c\leq\omega_{j,\mathcal C}^2\leq C$ for constants
$0<c<C<\infty$, including zero pooled targets. For every relevant pair,
meaning at least one nonzero member coefficient, assume
$|\gamma_{j,\mathcal C}|\geq\delta>0$. Coherence implies that these are
exactly the nonzero pooled targets and that a zero pooled target has every
member coefficient zero. All coefficients and these conditions refer to the
limiting analysis units.

Sample centering and optional sample standardization are allowed. Write their
additional positive scale factors in the limiting units as
$\widehat s_{x,j},\widehat s_{y,k}$: a factor is one for an unstandardized
column, and the sample standard deviation for a standardized column. Positive
population variances and finite fourth moments give, simultaneously over the
fixed number of columns,
$\widehat s_{x,j}=1+O_p(T^{-1/2})$ and
$\widehat s_{y,k}=1+O_p(T^{-1/2})$.

\paragraph{Proof of Proposition~\ref{prop:gate}.}
First use the unscaled OLS fit with an intercept in the limiting units.
The law of large numbers gives
$\widehat{\bm H}=T^{-1}\sum_t\bm d_t\bm d_t^\top\to_p\bm H$.
The moment and exogeneity assumptions give
$T^{-1}\sum_t\bm d_t\varepsilon_{tk}=O_p(T^{-1/2})$, so the exact OLS
normal equations yield
\[
 \widehat{\bm\beta}_{k\cdot}^{\mathrm{OLS}}-\bm\beta_{k\cdot}
 =\bm S\widehat{\bm H}^{-1}
       T^{-1}\sum_t\bm d_t\varepsilon_{tk}
 =O_p(T^{-1/2}).
\]
Rank failure has probability tending to zero because $\bm H\succ0$.
With $\widehat{\bm S}_x=\operatorname{diag}(\widehat s_{x,1},\ldots,
\widehat s_{x,M})$, exact linearity and scale equivariance of OLS give the
empirically standardized cluster slope as the column vector
\[
 \widehat{\bm\gamma}_{\mathcal C}
 =\widehat{\bm S}_x\frac1m\sum_{k\in\mathcal C}
   \frac{\widehat{\bm\beta}_{k\cdot}^{\mathrm{OLS}}}{\widehat s_{y,k}}.
\]
Sample centering is absorbed by the fitted intercept. The scale rates and
fixed dimensions therefore give
$\widehat\gamma_{j,\mathcal C}-\gamma_{j,\mathcal C}
=O_p(T^{-1/2})$ for every candidate pair.

For unscaled columns, Equation~\eqref{eq:hc1} with equal weights gives
\[
 T\widehat{\bm V}_{\mathcal C}
 =\frac{T}{T-M-1}\bm S\widehat{\bm H}^{-1}
 \left(T^{-1}\sum_t\bm d_t\bm d_t^\top
                         \widehat{\bar e}_{t,\mathcal C}^{\,2}\right)
 \widehat{\bm H}^{-1}\bm S^\top.
\]
Replace the fitted cluster residual by $\bar\varepsilon_{t,\mathcal C}$.
Each correction from estimating its intercept or slopes tends to zero and
multiplies an empirical polynomial moment of total degree at most four that
is $O_p(1)$. The remaining moment average converges by the law of large
numbers. With sample standardization the pooled fitted residual is exactly
$m^{-1}\sum_{k\in\mathcal C}\widehat e_{tk}/\widehat s_{y,k}$;
factor rescaling and sample centering give additional corrections of the same
kind. Their coefficients tend to zero, and the same fourth-moment argument
applies. Thus in both cases
\begin{equation}\label{eq:supp-conditional-hc1-limit}
 T\widehat V_{jj,\mathcal C}\longrightarrow_p\omega_{j,\mathcal C}^2.
\end{equation}
The standard error itself is of order $T^{-1/2}$ and tends to zero. With
estimated normalization this limit is a score-scale statement; it need not be
the full centered asymptotic variance of a nonzero sample-normalized slope.

There are finitely many candidate pairs, so all the displayed probability
bounds hold simultaneously by a union bound. For each nonzero pooled target,
\[
 \frac{|t_{j,\mathcal C}|}{\sqrt T}
 \longrightarrow_p\frac{|\gamma_{j,\mathcal C}|}{\omega_{j,\mathcal C}}>0,
 \qquad
 \Pr\{\operatorname{sign}(\widehat\gamma_{j,\mathcal C})
       =\operatorname{sign}(\gamma_{j,\mathcal C})\}\to1.
\]
Consequently any deterministic $\tau_T=o(\sqrt T)$ passes all these gates
with their correct pooled directions with probability tending to one.
On the event that the selected partition belongs to $\mathfrak C$, coherence
identifies each such direction with every nonzero member coefficient.
Adding the probability of the complementary event proves the on-support
claim without conditioning on an estimated group as though it were fixed.

For a zero pooled target, the slope rate and positive HC1 limit instead give
$t_{j,\mathcal C}=O_p(1)$. If $\tau_T\to\infty$, each such candidate
gate is retained with probability tending to zero. The finite union bound
and the same partition event prove the null pooled-target claim. No
Gaussian null calibration or independence between candidate gates is required.
In a mixed-support coherent cluster a nonzero pooled target can still pass
for members whose own coefficient is zero, so the result is not individual
support recovery. It does not cover fixed EW spans, increasing dimensions,
structural breaks or the distribution or support of the penalized refit.
\hfill$\square$

\subsection{The feasible gate along a local sequence}\label{app:limit-proof}

This section proves Theorem~\ref{thm:limit} of the article. Dates are
independent and identically distributed with
$E[\bm\varepsilon_t\mid\bm x_t]=\bm0$ and finite fourth moments,
$\bm\Sigma_F\succ0$, $N$ and $M$ are fixed, date weights are equal, and
quantities are in fixed analysis units, raw or population-standardized, as
in the proof of Proposition~\ref{prop:gate}. The loadings follow
$\bm\beta_T=\bm\beta_0+T^{-1/2}\bm\theta$, and
$\Pr(\widehat{\mathcal P}_T=\mathcal P_0)\to1$. Corollary~S1 of
Section~\ref{app:marginal-theory} gives a sufficient condition for Ward
linkage. Its proof uses only the convergence in probability of the sample
response correlation matrix, which holds along the local sequence because
$\bm\beta_T\to\bm\beta_0$.

With $\bm d_t$, $\bm H$ and $\bar\varepsilon_{t,\mathcal C}$ as in
Section~\ref{app:conditional-proof}, define for scalar series $u_t$ and
$v_t$
\begin{equation}\label{eq:supp-sandwich}
 \begin{aligned}
 \Psi(u,v)&=\Bigl[\bm S\bm H^{-1}E\bigl\{\bm d_t\bm d_t^\top u_tv_t\bigr\}
 \bm H^{-1}\bm S^\top\Bigr]_{jj},\\
 s_z^2&=\Psi(\varepsilon_k,\varepsilon_k),\qquad
 s_g^2=\Psi(\bar\varepsilon_{\mathcal C},\bar\varepsilon_{\mathcal C}),\qquad
 \rho s_zs_g=\Psi(\varepsilon_k,\bar\varepsilon_{\mathcal C}).
 \end{aligned}
\end{equation}
The scale $s_g^2$ is $\omega_{j,\mathcal C}^2$ of
Equation~\eqref{eq:conditional-influence}. Under conditional
homoskedasticity with
$E[\bm\varepsilon_t\bm\varepsilon_t^\top\mid\bm x_t]=\bm\Omega$ and equal
pooling weights $\bm A$, the three limits are $\Omega_{kk}$,
$(\bm A\bm\Omega\bm A^\top)_{gg}$ and $(\bm\Omega\bm A^\top)_{kg}$ times
$(\bm\Sigma_F^{-1})_{jj}$. Write $\beta_0$, $\theta$, $\gamma_0$ and
$\vartheta$ as in the article.

\paragraph{Step 0, the learned partition.}
Let $\mathcal E_T^0=\{\widehat{\mathcal P}_T=\mathcal P_0\}$. On
$\mathcal E_T^0$ the learned cluster of asset $k$ is $\mathcal C$, and every
statistic of the feasible gate equals its counterpart computed with the
fixed partition $\mathcal P_0$. For a bounded function $f$ and the two
versions $\widehat X_T$ and $X_T$ of any statistic,
$|Ef(\widehat X_T)-Ef(X_T)|\leq2\sup|f|\Pr\{(\mathcal E_T^0)^c\}\to0$.
Convergence in distribution and convergence of bounded expectations
therefore transfer from the fixed partition to the learned one, and no
conditioning on $\mathcal E_T^0$ is used. We fix the partition for the rest
of the proof.

\paragraph{Step 1, a representation free of the local parameter.}
With an intercept and equal weights, WLS is OLS, and the normal equations
give, on the event that
$\widehat{\bm H}=T^{-1}\sum_t\bm d_t\bm d_t^\top$ is invertible,
\[
 \widehat{\bm\beta}_{k\cdot}-\bm\beta_{T,k\cdot}
 =\bm S\widehat{\bm H}^{-1}T^{-1}\sum_t\bm d_t\varepsilon_{tk},\qquad
 \widehat{\bm\gamma}_{\mathcal C}-\bm\gamma_{T,\mathcal C}
 =\bm S\widehat{\bm H}^{-1}T^{-1}\sum_t\bm d_t\bar\varepsilon_{t,\mathcal C},
\]
with $\bm\gamma_{T,\mathcal C}=m^{-1}\sum_{k'\in\mathcal C}\bm\beta_{T,k'\cdot}$.
The second equality uses the linearity of OLS in the response. Neither right
side depends on $\bm\beta_T$. The event has probability tending to one
because $\bm H\succ0$.

\paragraph{Step 2, the joint limit.}
The vectors
$\bm\varphi_t=(\bm d_t^\top\varepsilon_{tk},
\bm d_t^\top\bar\varepsilon_{t,\mathcal C})^\top$ are independent and
identically distributed with mean zero, by
$E[\bm\varepsilon_t\mid\bm x_t]=\bm0$, and with finite second moments, by
the Cauchy--Schwarz inequality and the fourth moments. The multivariate
central limit theorem gives
$T^{-1/2}\sum_t\bm\varphi_t\to_dN(\bm0,\bm\Xi)$, and the law of large numbers
gives $\widehat{\bm H}\to_p\bm H$. By Slutsky's lemma,
\begin{equation}\label{eq:supp-joint-clt}
 \sqrt T\begin{pmatrix}\widehat\beta_{kj}-\beta_{T,kj}\\
 \widehat\gamma_{j,\mathcal C}-\gamma_{T,j\mathcal C}\end{pmatrix}
 \to_dN\!\left(\bm0,\begin{pmatrix}s_z^2&\rho s_zs_g\\
 \rho s_zs_g&s_g^2\end{pmatrix}\right),
\end{equation}
with the entries of Equation~\eqref{eq:supp-sandwich}. The same argument
gives the joint limit $\bm\xi$ of the whole row
$\sqrt T(\widehat{\bm\beta}_{k\cdot}-\bm\beta_{T,k\cdot})$.

\paragraph{Step 3, the scale.}
The residual of the cluster-mean regression is
$\bar\varepsilon_{t,\mathcal C}$ minus its fitted value on $\bm d_t$,
because the regression function is linear in $\bm d_t$. The residual
therefore does not depend on $\bm\beta_T$, and
Equation~\eqref{eq:supp-conditional-hc1-limit} applies unchanged:
$T\widehat V_{jj,\mathcal C}\to_ps_g^2$.

\paragraph{Step 4, the weak cell.}
Let $Z_T=\sqrt T\widehat\beta_{kj}$,
$G_T=\sqrt T\widehat\gamma_{j,\mathcal C}$ and
$\widehat s_T=(T\widehat V_{jj,\mathcal C})^{1/2}$. With
$\beta_0=\gamma_0=0$, the local sequence,
Equation~\eqref{eq:supp-joint-clt} and Step~3 give
$(Z_T,G_T,\widehat s_T)\to_d(Z,G,s_g)$. Define
\[
 h_E(z,g,s)=\max(z,0)\mathbf 1\{g\geq\tau s,\,g>0\}
 +\min(z,0)\mathbf 1\{g\leq-\tau s,\,g<0\}
\]
and $h_R(z,g,s)=h_E(z,g,s)+z\,\mathbf 1\{\text{neither gate passes}\}$. Both
maps are positively homogeneous of degree one, so
$\sqrt T\widehat T_A=h_A(Z_T,G_T,\widehat s_T)$. Each $h_A$ is continuous
outside $D=\{(z,g,s):g=\tau s\text{ or }g=-\tau s\}$, and
$\Pr\{(Z,G,s_g)\in D\}=\Pr(G=\tau s_g)+\Pr(G=-\tau s_g)=0$ because
$s_g>0$. The continuous mapping theorem gives
$h_A(Z_T,G_T,\widehat s_T)\to_dh_A(Z,G,s_g)=T_A(Z,G)$, and subtracting
$\sqrt T\beta_{T,kj}=\theta$ gives the first claim. The gate events are sets
whose boundaries lie in $D$, so their probabilities converge to
$\Pr(G\leq-\tau s_g)=p_-$, $\Pr(G\geq\tau s_g)=p_+$ and the remainder $p_0$,
evaluated at $\gamma=\vartheta$. For fixed $\zeta$ the function
$u\mapsto\min\{(u-\theta)^2,\zeta\}$ is bounded and continuous, so the
truncated risk converges to $E\min[\{T_A(Z,G)-\theta\}^2,\zeta]$. Monotone
convergence in $\zeta$ gives $E\{T_A(Z,G)-\theta\}^2$, which is finite
because $|T_A(Z,G)|\leq|Z|$, and Proposition~\ref{prop:risk} of the article
evaluates it as $R_A$.

\paragraph{Step 5, a strong pooled slope.}
If $\gamma_0\neq0$, then $\widehat\gamma_{j,\mathcal C}\to_p\gamma_0$ and
$\widehat V_{jj,\mathcal C}^{1/2}=O_p(T^{-1/2})$, so
$|t_{j,\mathcal C}|\to_p\infty$ and the gate passes with the sign of
$\gamma_0$ with probability tending to one, for any fixed $\tau$. Take
$\gamma_0>0$. On that event
$\widehat T_E=\widehat T_R=\max(\widehat\beta_{kj},0)$. If $\beta_0>0$, then
$\widehat\beta_{kj}>0$ with probability tending to one and
$\sqrt T(\widehat T_A-\beta_{T,kj})
=\sqrt T(\widehat\beta_{kj}-\beta_{T,kj})+o_p(1)\to_dN(0,s_z^2)$. If
$\beta_0=0$, then $\sqrt T\widehat T_A=\max(Z_T,0)+o_p(1)\to_d\max(Z,0)$ by
continuity. The case $\gamma_0<0$ is symmetric.

\paragraph{Step 6, a member that opposes or is absent from the pooled slope.}
Take $\beta_0>0$, so $\widehat\beta_{kj}>0$ with probability tending to one.
A positive gate returns $\max(\widehat\beta_{kj},0)=\widehat\beta_{kj}$, a
negative gate returns $\min(\widehat\beta_{kj},0)=0$, and a weak gate
returns $0$ under exclusion and $\widehat\beta_{kj}$ under release, each
with probability tending to one on its event. Hence
$\widehat T_E-\beta_{T,kj}
=-\beta_{T,kj}\mathbf 1\{\text{gate not positive}\}+o_p(1)$. If
$\gamma_0<0$ the gate is negative with probability tending to one by
Step~5, and $B=1$. If $\gamma_0=0$ the gate is positive with limiting
probability $\Pr(G\geq\tau s_g)=1-\Phi(\tau-\vartheta/s_g)$ by Step~4, which
gives $\Pr(B=1)=\Phi(\tau-\vartheta/s_g)$. Under release only the negative
gate fails, with limiting probability $\Phi(-\tau-\vartheta/s_g)$. The case
$\beta_0<0$ follows by reflection. \hfill$\square$

\paragraph{Sample standardization.}
For a cluster whose members all have $\beta_{0,k'j}=0$, the scale factors
$1+O_p(T^{-1/2})$ of Proposition~\ref{prop:gate} change $Z_T$ and $G_T$ by
$o_p(1)$, and part (i) holds as stated. When some member has
$\beta_{0,k'j}\neq0$, estimated response scales add a term to the limit
variance of $G_T$.

\subsection{Correlated-design projection and penalized bounds}\label{app:projection-proof}

Let $\bm Q\succ0$ and $\mathcal K$ be nonempty, closed and convex. The
metric projection minimizes $\|\bm b-\bm z\|_{\bm Q}^2$ over
$\mathcal K$. Its variational inequalities for two inputs $\bm z,\bm v$
imply
\[
 \|P_{\mathcal K}(\bm z)-P_{\mathcal K}(\bm v)\|_{\bm Q}^2
 \leq\langle P_{\mathcal K}(\bm z)-P_{\mathcal K}(\bm v),
                 \bm z-\bm v\rangle_{\bm Q}.
\]
Cauchy--Schwarz proves nonexpansiveness. Insert
$P_{\mathcal K}(\bm\beta)$ and use the triangle inequality to obtain
\begin{equation}\label{eq:supp-projection-bound}
 \|P_{\mathcal K}(\bm z)-\bm\beta\|_{\bm Q}
 \leq\|\bm z-\bm\beta\|_{\bm Q}
      +d_{\bm Q}(\bm\beta,\mathcal K).
\end{equation}
This is pointwise for a learned set: both projections use the same realized
$\mathcal K$. One must not relearn it at $\bm\beta$.

For a proper closed convex nonnegative penalty $J$, finite on $\mathcal K$,
and $\lambda\geq0$, define
\[
 T_{\mathcal K,\lambda}(\bm z)
 =\arg\min_{\bm b\in\mathcal K}
       \{\|\bm b-\bm z\|_{\bm Q}^2+\lambda J(\bm b)\}.
\]
Positive definiteness and closed convexity give a unique minimizer. Writing
the two optimality conditions with the subdifferential of
$\lambda J+I_{\mathcal K}$ and using its monotonicity gives the same
nonexpansiveness inequality as above. The triangle inequality then yields
\begin{equation}\label{eq:supp-proximal-bound}
 \|T_{\mathcal K,\lambda}(\bm z)-\bm\beta\|_{\bm Q}
 \leq\|\bm z-\bm\beta\|_{\bm Q}
       +\|T_{\mathcal K,\lambda}(\bm\beta)-\bm\beta\|_{\bm Q}.
\end{equation}
Comparing the noiseless objective to its value at
$P_{\mathcal K}(\bm\beta)$ and using $J\geq0$ also gives
\[
 \|T_{\mathcal K,\lambda}(\bm\beta)-\bm\beta\|_{\bm Q}^2
 \leq d_{\bm Q}(\bm\beta,\mathcal K)^2
       +\lambda J(P_{\mathcal K}(\bm\beta)).
\]
The comparison freezes the same realized groups, penalty and tuning choice.
Its second term need not vanish even if the true coefficient is feasible.

For sign/zero restrictions, $0\in\mathcal K$, so
$d_{\bm Q}(\bm\beta,\mathcal K)^2
\leq\|\bm\beta\|_{\bm Q}^2\mathbf1\{\bm\beta\notin\mathcal K\}$.
If $\bm Z$ is unbiased with covariance $\bm\Sigma_Z$, $\bm Q$ is fixed,
and $a>0$, squaring Equation~\eqref{eq:supp-projection-bound}, using
$2uv\leq au^2+a^{-1}v^2$, and taking expectations gives
\[
 E\|P_{\mathcal K}(\bm Z)-\bm\beta\|_{\bm Q}^2
 \leq(1+a)\operatorname{tr}(\bm Q\bm\Sigma_Z)
 +(1+a^{-1})\|\bm\beta\|_{\bm Q}^2
             \Pr(\bm\beta\notin\mathcal K).
\]
For exclusion, a truly nonzero coordinate is infeasible exactly when its
gate is weak or has the wrong sign. A union bound over those coordinates
therefore bounds this probability by the sum of their weak and wrong-sign
probabilities. For release include only wrong-sign probabilities; for
zero-only include only weak probabilities. Zero truth coordinates are
feasible under every action. With fixed groups and known Gaussian gate
scales these probabilities are $p_0$ and the appropriate $p_-$ or $p_+$;
no cross-coordinate or fit--gate independence is needed for the union bound.

Finally, take $\bm Q=\bigl[\begin{smallmatrix}1&0.9\\0.9&1\end{smallmatrix}\bigr]$,
$\bm z=(-1,1)$, $\bm\beta=(0.1,1)$ and $\bm\pi=(0,1)$. The constrained
quadratic minimizer is
$P_{\mathbb R_+^2}(-1,1)=(0,0.1)$: at this point the second coordinate
gradient is zero and the first is nonnegative, satisfying the convex
optimality conditions. Its error from $(0.1,1)$ has squared $\bm Q$ norm
$0.982$, compared with $1.21$ for the raw estimate, while the premium error
with $\bm\pi=(0,1)$ increases from zero to $0.81$. Thus metric contraction
does not imply functional-loss improvement. None of these inequalities is an
exact risk formula for correlated-design HCGL or a dominance guarantee.

\subsection{The penalized refit, the deployed estimator and the forecast identity}\label{app:refit-proof}

\paragraph{Proof of Lemma~\ref{lem:refit} of the article.}
Write $\bm p=P_{\mathcal K}(\bm z)$ and
$\bm t=T_{\mathcal K,\lambda}(\bm z)$. The projection satisfies
$\langle\bm z-\bm p,\bm b-\bm p\rangle_{\bm Q}\leq0$ for every
$\bm b\in\mathcal K$, so
$\|\bm t-\bm z\|_{\bm Q}^2\geq\|\bm p-\bm z\|_{\bm Q}^2
+\|\bm t-\bm p\|_{\bm Q}^2$. Optimality of $\bm t$ against the feasible
point $\bm p$ gives
$\|\bm t-\bm z\|_{\bm Q}^2+\lambda J(\bm t)
\leq\|\bm p-\bm z\|_{\bm Q}^2+\lambda J(\bm p)$. Subtracting,
\[
 \|\bm t-\bm p\|_{\bm Q}^2\leq\lambda\{J(\bm p)-J(\bm t)\}
 \leq\lambda J(\bm p-\bm t)\leq\lambda c_J\|\bm t-\bm p\|_{\bm Q},
\]
where the second inequality is the triangle inequality of the seminorm.
Division by $\|\bm t-\bm p\|_{\bm Q}$, when it is nonzero, gives the claim.
For the stated penalty,
$J(\bm u)\leq\{(1-\nu)q_g+\nu\sqrt M\}\|\bm u\|_2$ and
$\|\bm u\|_2\leq\lambda_{\min}(\bm Q)^{-1/2}\|\bm u\|_{\bm Q}$.
\hfill$\square$

\paragraph{Proof of Proposition~\ref{prop:span} of the article.}
The first-order condition in the free block is
$\bm Q_{\bar{\mathcal R}\bar{\mathcal R}}
(\bm b_{\bar{\mathcal R}}-\bm z_{\bar{\mathcal R}})
+\bm Q_{\bar{\mathcal R}\mathcal R}
(\bm r_{\mathcal R}-\bm z_{\mathcal R})=\bm0$, so
\begin{equation}\label{eq:supp-free-block}
 \bm b^\star_{\bar{\mathcal R}}=\bm z_{\bar{\mathcal R}}
 +\bm Q_{\bar{\mathcal R}\bar{\mathcal R}}^{-1}
 \bm Q_{\bar{\mathcal R}\mathcal R}(\bm z_{\mathcal R}-\bm r_{\mathcal R}).
\end{equation}
Then
$\bm\pi^\top\bm b^\star=\bm\pi_{\mathcal R}^\top\bm r_{\mathcal R}
+\bm\pi_{\bar{\mathcal R}}^\top\bm b^\star_{\bar{\mathcal R}}
=\bm\pi^\top\bm z-(\bm\pi_{\mathcal R}
-\bm Q_{\mathcal R\bar{\mathcal R}}
\bm Q_{\bar{\mathcal R}\bar{\mathcal R}}^{-1}
\bm\pi_{\bar{\mathcal R}})^\top(\bm z_{\mathcal R}-\bm r_{\mathcal R})$.
For sign and zero restrictions the feasible set is a polyhedral cone. By the
Karush--Kuhn--Tucker conditions the minimizer over the cone is the minimizer
over the face on which its active restrictions hold with equality, which is
the equality-constrained problem with $\mathcal R$ the active set and
$\bm r_{\mathcal R}=\bm0$. \hfill$\square$

\paragraph{Proof of Corollary~\ref{cor:deployed} of the article.}
Fix the partition as in Step~0 of Section~\ref{app:limit-proof}. By part
(ii) of Theorem~\ref{thm:limit}, every cell $(k,\ell)$ with $\ell\neq j$
passes its gate with the sign of $\beta_{0,k\ell}$ with probability tending
to one, so its restriction is
$\operatorname{sign}(\beta_{0,k\ell})b_\ell\geq0$. Consider the relaxed
problem that keeps only the restriction on coordinate $j$: $b_j=0$ after a
weak gate, $b_j\geq0$ after a positive gate and $b_j\leq0$ after a negative
gate. Its solution has $b_j$ equal to $0$, $\max(\widehat\beta_{kj},0)$ or
$\min(\widehat\beta_{kj},0)$ respectively, which is $\widehat T_E$, and
$\bm b_{-j}=\widehat{\bm\beta}_{k,-j}
+\widehat{\bm Q}_{-j,-j}^{-1}\widehat{\bm Q}_{-j,j}(\widehat\beta_{kj}-b_j)$
by Equation~\eqref{eq:supp-free-block}. Because
$\widehat\beta_{kj}-b_j=O_p(T^{-1/2})$ and $\beta_{0,k\ell}\neq0$, the
coordinates $b_\ell$ have the signs of $\beta_{0,k\ell}$ with probability
tending to one. The relaxed solution is then feasible for the full problem
and hence solves it, so
$\{P_{\mathcal K_k}(\widehat{\bm\beta}_{k\cdot})\}_j=\widehat T_E$ with
probability tending to one. Lemma~\ref{lem:refit} gives
$\|\widetilde{\bm\beta}_{k\cdot}
-P_{\mathcal K_k}(\widehat{\bm\beta}_{k\cdot})\|_2
\leq\lambda_Tc_J\lambda_{\min}(\widehat{\bm Q})^{-1/2}$, and
$\lambda_{\min}(\widehat{\bm Q})\to_p\lambda_{\min}(\bm\Sigma_F)>0$, so the
left side is $o_p(T^{-1/2})$ when $\sqrt T\lambda_T\to_p0$. The expression
for $\bm b_{-j}$, $\widehat{\bm Q}\to_p\bm\Sigma_F$, the joint limit
$\bm\xi$ of Step~2 and the continuous mapping argument of Step~4 give,
jointly with the limit of the restricted coordinate,
\[
 \sqrt T\bigl(\widetilde{\bm\beta}_{k,-j}-\bm\beta_{T,k,-j}\bigr)\to_d
 \bm\xi_{-j}+\bm\Sigma_{F,-j,-j}^{-1}\bm\Sigma_{F,-j,j}\{Z-T_E(Z,G)\},
 \qquad Z=\theta+\xi_j .
\]
The unrestricted coordinates absorb the part of the weak loading that the
gate removes, in proportion to the regression of factor $j$ on the other
factors. Applying Equation~\eqref{eq:span} to the relaxed solution gives the
limit of the forecast error stated after Proposition~\ref{prop:span}.
\hfill$\square$

\subsection{Conditioning on a learned gate and averaging swapped fits}\label{app:split-proof}

\paragraph{Proposition S2 (split-sample gating).}
Under the fixed-design Gaussian model, partition the dates into a gate set
and a fit set with $\Gamma_{ts}=0$ across sets, and use fixed analysis
units and a deterministic full-rank fit-set WLS operator. Let the groups,
the gate scales and the positive, negative or weak action be any
measurable functions of the sigma-field $\mathcal F_g$ of the gate-set
observations. Then the fit-set slope $Z\sim N(\beta,s_z^2)$ is
independent of $\mathcal F_g$, the conditional clipped risk of the selected
action is Equation~\eqref{eq:supp-split-risk}, and the unconditional risk is
$\Pr(+)r_++\Pr(-)r_-+\Pr(0)r_{0,A}$ for action $A\in\{E,R\}$, with
$r_{0,E}=\beta^2$, $r_{0,R}=s_z^2$ and the action probabilities of the
actual gate procedure. The mixture reduces to
Proposition~\ref{prop:risk} of the article at $\rho=0$ only with fixed
groups, known gate scales and an independent Gaussian gate, and the
statement concerns clipped WLS in fixed units, not sample-standardized
responses or a penalized HCGL fit.

\paragraph{Proof.}
Partition dates into a gate set and a fit set.
Condition on the fixed full design, and assume the jointly Gaussian error
model above has $\Gamma_{ts}=0$ for dates in different sets. Zero cross
covariance of these Gaussian error blocks implies independence of the
entire blocks, not merely independence of two prespecified slopes. Let
$\mathcal F_g$ be the sigma-field of all gate-set observations and any
independent randomization used to learn groups, scales, thresholds or gate
actions. The fit operator and its units are fixed, and its raw scalar slope
obeys $Z\sim N(\beta,s_z^2)$ independently of $\mathcal F_g$.

Let $\eta\in\{+,-,0\}$ be the realized action chosen measurably from
$\mathcal F_g$, where $0$ denotes a weak gate. Conditional on
$\mathcal F_g$, $\eta$ is fixed. Define
\[
 r_\pm(\beta,s_z)
 =H_2^\pm(\beta,s_z)-2\beta H_1^\pm(\beta,s_z)+\beta^2.
\]
The conditional squared-error risks are therefore
\begin{equation}\label{eq:supp-split-risk}
 E[(T_A-\beta)^2\mid\mathcal F_g]
 =\begin{cases}
 r_+(\beta,s_z),&\eta=+,\\
 r_-(\beta,s_z),&\eta=-,\\
 \beta^2,&\eta=0,\ A=E,\\
 s_z^2,&\eta=0,\ A=R.
 \end{cases}
\end{equation}
This follows directly by integrating the fixed action against the independent
normal fit law. The formula also permits estimated gate scales, because they
are fixed after conditioning; it does not establish a Gaussian distribution
for a pooled gate selected from the gate observations. Total expectation gives
the unconditional risk as
$\Pr(\eta=+)r_++\Pr(\eta=-)r_-+\Pr(\eta=0)r_{0,A}$.
Those are the actual selected-action probabilities; the fixed-group Gaussian
probabilities $p_+,p_-,p_0$ may be used only when separately justified.
Learning normalization on the fit responses, re-estimating a gate there, or
performing a correlated or penalized refit is not the scalar estimator just
proved. A gate-only choice of fit units would require restating its multi-factor
target and covariance in those units, not treating them as the fixed quantities
above.

For two swapped fits, the first gates on one half and fits on the other,
whereas the second swaps these roles. Both final estimators depend on both
halves. For any scalar errors $e_1,e_2$ in common units with finite second
moments, pointwise expansion gives
\begin{equation}\label{eq:supp-crossfit-scalar}
 E\left[\left(\frac{e_1+e_2}{2}\right)^2\right]
 =\frac{E[e_1^2]+E[e_2^2]+2E[e_1e_2]}{4}.
\end{equation}
There is no independence implication from using disjoint raw fit halves.
In particular $E[e_1e_2]$ is a cross-error moment, not only a covariance.
For loading error matrices $\bm\Delta_1,\bm\Delta_2$ in the same factor
and asset units, set $\bm P=\operatorname{diag}(\bm\pi)$ and define
\[
 C_{\mathrm{attr}}=\frac1N
 E\langle\bm\Delta_1\bm P,\bm\Delta_2\bm P\rangle_F,
 \qquad
 C_\mu=\frac1N E[(\bm\Delta_1\bm\pi)^\top
                         (\bm\Delta_2\bm\pi)].
\]
Set $C_{L_{\mathrm{attr}}}=C_{\mathrm{attr}}$ and $C_{L_\mu}=C_\mu$.
For $L\in\{L_{\mathrm{attr}},L_\mu\}$ the corresponding identity is
\begin{equation}\label{eq:supp-crossfit-loss}
 E\,L\!\left(\frac{\bm\Delta_1+\bm\Delta_2}{2}\right)
 =\frac{E\,L(\bm\Delta_1)+E\,L(\bm\Delta_2)+2C_L}{4}.
\end{equation}
The identity follows by expanding the Frobenius or Euclidean square and also
holds exactly for empirical averages over paired replications. Reporting
$C_L/2$ as the contribution to averaged risk makes any variance reduction or
bias reinforcement explicit. It supplies an accounting identity for the
HCGL controls, not an exact HCGL distributional theorem.

\section{Single-factor sign-guided gate consistency argument}\label{app:marginal-theory}
\subsection{Single-factor evidence statistic}\label{app:marginal-statistic}
The single-factor evidence replaces the multi-factor regression by $M$
single-factor regressions. The following displays use centered observations and equal date
weights. The weighted reference uses intercepted single-factor WLS with the same
date-score correction.
For factor $j$ the centered, equal-weight pooled single-factor slope is
\begin{equation}\label{eq:slope-cluster}
 \widehat b_{j,\mathcal C}
 =\frac{\bm x_j^\top\sum_{k\in\mathcal C}\bm y_k}
 {m\,\bm x_j^\top\bm x_j},
\end{equation}
with date-score variance
\begin{equation}
 D_j=m\sum_{t=1}^T x_{tj}^2,\qquad
 u_{tj}=x_{tj}\sum_{k\in\mathcal C}(y_{tk}-\widehat b_{j,\mathcal C}x_{tj}),\qquad
 \widehat V_{j}=\frac{T}{T-1}\frac{\sum_tu_{tj}^2}{D_j^2}.
 \label{eq:date-score}
\end{equation}
It extends the single-response construction of
\citet{Chatterjee+Hastie+Tibshirani:2025} to a cluster. Section~\ref{sec:theory}
shows that its population target differs from the multi-factor target by a
factor-correlation term that can reverse the sign without sampling noise.

\subsection{Consistency argument}

This section gives the result for single-factor evidence. Proposition~S3 and
Corollary~S1 concern single-factor sign-guided gating and the Ward partition,
respectively.

The result below concerns the sign matrix produced by the date-score gate, not
the support or distribution of the fitted coefficient matrix. It allows
contemporaneous response dependence and random response clusters, with a
structural assumption on which clusters can be selected asymptotically. The
number of predictors and responses is fixed.

Let $(\bm x_t,\bm y_t)$ denote population-centered observations and let
$\bm\beta_{\mathrm{true}}$ be the coefficient matrix in
$\bm y_t=\bm\beta_{\mathrm{true}}\bm x_t+\bm\varepsilon_t$.
For any nonempty response subset $\mathcal C$, write
$m=|\mathcal C|$, $\bar y_{t,\mathcal C}=m^{-1}\sum_{k\in\mathcal C}y_{tk}$,
and define
\begin{equation}\label{eq:population-pooled-slope}
 q_j=E[x_{tj}^2],\qquad
 b_{j,\mathcal C}=\frac{E[x_{tj}\bar y_{t,\mathcal C}]}{q_j},\qquad
 \bar r_{t,j,\mathcal C}=\bar y_{t,\mathcal C}-b_{j,\mathcal C}x_{tj}.
\end{equation}
Here $b_{j,\mathcal C}$ is a population single-factor slope, not an individual
loading. Define the population score scale
\begin{equation}\label{eq:gate-influence-variance}
 \omega_{j,\mathcal C}^2
 =q_j^{-2}E[x_{tj}^2\bar r_{t,j,\mathcal C}^{\,2}].
\end{equation}
With fixed analysis scales this is the single-factor slope's influence variance.
When column scales are estimated from the same observations, additional
scale-estimation terms can enter the slope's centered limiting distribution.
The result below uses only the displayed positive score scale and makes no
calibrated-inference claim for that sample-normalized slope.
Let $\mathfrak C$ be a deterministic finite family of nonempty response
subsets. A pair $(j,\mathcal C)$ is called relevant if
$\beta_{\mathrm{true},kj}\ne0$ for at least one $k\in\mathcal C$.

\paragraph{Conditions.}
\begin{description}
 \item[(A1) Sampling and exogeneity.] The dates
 $(\bm x_t,\bm\varepsilon_t)$ are independent and identically distributed,
 $E[\bm x_t]=\bm0$, and
 $E[\bm\varepsilon_t\mid\bm x_t]=\bm0$. The matrix
 $\bm\beta_{\mathrm{true}}$ and dimensions $N,M$ do not vary with $T$.
 Response errors within a date may be dependent.
 \item[(A2) Moments, centering and analysis units.] Every component of
 $\bm x_t$ and $\bm\varepsilon_t$ has a finite fourth moment, and
 $\bm\Sigma_F=E[\bm x_t\bm x_t^\top]$ is positive definite.
 Only complete observations are used. If a column is standardized, its
 population variance is positive, and $\bm x_t,\bm y_t$ and
 $\bm\beta_{\mathrm{true}}$ denote the variables and coefficients in
 the corresponding population-standardized units. If a column is not
 standardized, it retains its specified fixed measurement units.
 Thus (A3), (A4) and (A6) refer to pooled single-factor slopes in these limiting
 analysis units. Positive column rescaling preserves the signs of individual
 loadings, but need not preserve a pooled single-factor sign.
 The empirical columns are centered by their sample means. Write
 $\widehat s_{x,j},\widehat s_{y,k}$ for their further empirical scale
 factors in the limiting units: each is one for an unstandardized column
 and its sample standard deviation for a standardized column. Hence
 $\widehat s_{x,j}=1+O_p(T^{-1/2})$ and
 $\widehat s_{y,k}=1+O_p(T^{-1/2})$, as follows from the fourth moments
 and positive population variances.
 \item[(A3) Admissible clusters and coherence.] Let
 $\widehat{\mathcal P}_T$ be the supplied or estimated partition. The event
 $\mathcal E_T=\{\widehat{\mathcal P}_T\subseteq\mathfrak C\}$ has probability
 tending to one. Within every $\mathcal C\in\mathfrak C$ and for every
 predictor $j$, all nonzero $\beta_{\mathrm{true},kj}$ have the same sign.
 For a fixed supplied partition, $\mathcal E_T$ can hold identically.
 \item[(A4) Nondegenerate single-factor signals.] For constants
 $\delta>0$ and $0<c<C<\infty$, every relevant pair with
 $\mathcal C\in\mathfrak C$ satisfies
 $|b_{j,\mathcal C}|\geq\delta$ and
 $c\leq\omega_{j,\mathcal C}^2\leq C$.
 This is a population signal condition; it does not assume that an estimated
 gate statistic has already passed its threshold.
 \item[(A5) Gate and threshold.] Use the complete-data, equal-weight statistic
 in Equation~\eqref{eq:date-score}. The deterministic threshold
 satisfies $\tau_T\geq0$ and $\tau_T=o(\sqrt T)$; any fixed finite threshold is
 included. No penalty-rate assumption is imposed.
 \item[(A6) Single-factor sign agreement.] For every relevant
 $(j,\mathcal C)$ with $\mathcal C\in\mathfrak C$ and every nonzero
 $\beta_{\mathrm{true},kj}$ in that cluster,
 $\operatorname{sign}(b_{j,\mathcal C})
 =\operatorname{sign}(\beta_{\mathrm{true},kj})$.
\end{description}

Under exogeneity the single-factor slope is
\begin{equation}\label{eq:marginal-leakage}
 b_{j,\mathcal C}
 =\frac{1}{m\,\Sigma_{F,jj}}
 \sum_{k\in\mathcal C}\sum_{\ell=1}^M
 \beta_{\mathrm{true},k\ell}\Sigma_{F,j\ell}.
\end{equation}
With uncorrelated predictors it is the average loading, so (A3)
implies (A6). With correlated predictors, the other terms can reverse its sign.
Condition (A3) is an assumption about the clustering procedure under the
data-generating law, not a consequence of positive response correlations.
Conditions (A3)--(A6) permit partially shared supports, but exclude cancellation
or sign reversals in the relevant population pooled slopes.

\paragraph{Lemma S1 (a sufficient condition for single-factor sign agreement).}
\label{lem:leakage-supp}
Assume (A1), (A2) and the coherence part of (A3) for a relevant pair
$(j,\mathcal C)$, with common sign $s\in\{-1,+1\}$ on its nonzero
$\beta_{\mathrm{true},kj}$. If
\begin{equation}\label{eq:leakage-condition-supp}
 \Sigma_{F,jj}\sum_{k\in\mathcal C}|\beta_{\mathrm{true},kj}|
 \;>\;
 \sum_{k\in\mathcal C}\sum_{\ell\ne j}
 |\beta_{\mathrm{true},k\ell}|\,|\Sigma_{F,j\ell}| ,
\end{equation}
then $\operatorname{sign}(b_{j,\mathcal C})=s$ and $|b_{j,\mathcal C}|$ is at
least the difference of the two sides of
Equation~\eqref{eq:leakage-condition-supp} divided by $m\,\Sigma_{F,jj}$.

\paragraph{Proof.}
Equation~\eqref{eq:marginal-leakage} separates into own-effect and leakage
terms,
\[
 m\,\Sigma_{F,jj}\,b_{j,\mathcal C}
 =\Sigma_{F,jj}\sum_{k\in\mathcal C}\beta_{\mathrm{true},kj}
 +\sum_{k\in\mathcal C}\sum_{\ell\ne j}\beta_{\mathrm{true},k\ell}\Sigma_{F,j\ell}.
\]
By coherence every nonzero $\beta_{\mathrm{true},kj}$ in the cluster has sign
$s$. The first term therefore equals
\[
 s\,\Sigma_{F,jj}\sum_{k\in\mathcal C}|\beta_{\mathrm{true},kj}| .
\]
The triangle inequality bounds the absolute value of the second term by the
right-hand side of Equation~\eqref{eq:leakage-condition-supp}. Multiplying by
$s$ gives $s\,m\,\Sigma_{F,jj}\,b_{j,\mathcal C}$ at least the difference of the
two sides, which is positive.
\hfill$\square$

With uncorrelated predictors the right-hand side is zero and the condition
holds for every relevant coherent pair. With $\bm\Sigma_F$ scaled to unit
diagonal it reads $\sum_k|\beta_{\mathrm{true},kj}|
>\sum_k\sum_{\ell\ne j}|\beta_{\mathrm{true},k\ell}|\,|\rho_{j\ell}|$, where
$\rho_{j\ell}$ is the predictor correlation. The condition is sufficient and
not necessary, because leakage terms of opposite sign can cancel. It is a
cluster-summed, coefficient-weighted bound on the cross-covariances of one
predictor, and so differs from the irrepresentable condition of
\citet{Zhao+Yu:2006}, which bounds a regression of the inactive design on the
active design.

\paragraph{Proposition S3 (single-factor sign-guided gate: correct signs on the support).}
Let $\widehat{\bm S}_T$ be the date-score sign matrix with no practitioner
overrides or unrestricted cells, and let
\begin{equation}\label{eq:thm-sign}
 \mathcal H_T=
 \{\widehat S_{T,kj}=\operatorname{sign}(\beta_{\mathrm{true},kj})
       \text{ for all }(k,j)\text{ with }\beta_{\mathrm{true},kj}\ne0\}.
\end{equation}
Under (A1)--(A6), $\Pr(\mathcal H_T)\to1$.
This statement does not assert
$\operatorname{supp}(\widehat{\bm\beta}_T)
 =\operatorname{supp}(\bm\beta_{\mathrm{true}})$.

\paragraph{Proof.}
For a fixed pair $(j,\mathcal C)$, define the empirical analysis columns
\[
 \widetilde x_{tj}=\frac{x_{tj}-\bar x_j}{\widehat s_{x,j}},\qquad
 \widetilde y_{t,\mathcal C}=
 \frac{1}{m}\sum_{k\in\mathcal C}
       \frac{y_{tk}-\bar y_k}{\widehat s_{y,k}}.
\]
The pooled slope is
\[
 \widehat b_{j,\mathcal C}
 =\frac{T^{-1}\sum_t\widetilde x_{tj}\widetilde y_{t,\mathcal C}}
        {T^{-1}\sum_t\widetilde x_{tj}^{\,2}}.
\]
Finite fourth moments give finite variances for the products entering
sample cross moments and sample variances. Their averages have
$O_p(T^{-1/2})$ deviations from their expectations. Sample-mean corrections
are $O_p(T^{-1})$. For a standardized column the population variance is one
in the limiting units; taking the square root of its sample variance and
then its reciprocal preserves the $O_p(T^{-1/2})$ rate. There are only
finitely many columns. The numerator and denominator above therefore differ
from $E[x_{tj}\bar y_{t,\mathcal C}]$ and $q_j>0$ by
$O_p(T^{-1/2})$, yielding
$\widehat b_{j,\mathcal C}-b_{j,\mathcal C}=O_p(T^{-1/2})$.

Write
$\widehat r_{t,j,\mathcal C}
 =\widetilde y_{t,\mathcal C}
 -\widehat b_{j,\mathcal C}\widetilde x_{tj}$ and
$\widehat q_j=T^{-1}\sum_t\widetilde x_{tj}^{\,2}$.
With complete observations, the score and denominator in
Equation~\eqref{eq:date-score} are
$m\widetilde x_{tj}\widehat r_{t,j,\mathcal C}$ and
$mT\widehat q_j$. Therefore its screening variance statistic satisfies
\begin{equation}\label{eq:sandwich-lln}
 T\widehat V_{j,\mathcal C}
 =\frac{T}{T-1}\,
 \frac{T^{-1}\sum_t\widetilde x_{tj}^{\,2}
                 \widehat r_{t,j,\mathcal C}^{\,2}}
      {\widehat q_j^{\,2}}
 \ \longrightarrow_p\ \omega_{j,\mathcal C}^2 .
\end{equation}
For completeness, expand the squared fitted residual around
$\bar r_{t,j,\mathcal C}$. Every correction contains a sample mean,
$\widehat b-b$, or $\widehat s^{-1}-1$ tending to zero, multiplied by
an empirical polynomial moment of total degree at most four that is
$O_p(1)$ under (A2). The remaining average converges to
$E[x_{tj}^2\bar r_{t,j,\mathcal C}^{\,2}]$ by the law of large numbers.
This establishes the positive finite limit of $T\widehat V$ needed for
gate consistency. When column normalization is estimated, it does not
identify $\widehat V$ as the full variance of the sample-normalized slope.

There are at most $M(2^N-1)$ candidate pairs. Since this number is fixed,
the slope and score-scale convergences hold simultaneously over
$\mathfrak C$. For every relevant pair, (A4) then gives
\[
 \frac{|t_{j,\mathcal C}|}{\sqrt T}
 =\frac{|\widehat b_{j,\mathcal C}|}
        {\sqrt{T\widehat V_{j,\mathcal C}}}
 \longrightarrow_p \frac{|b_{j,\mathcal C}|}{\omega_{j,\mathcal C}}>0,
 \qquad
 \operatorname{sign}(\widehat b_{j,\mathcal C})
 =\operatorname{sign}(b_{j,\mathcal C})
 \quad\text{with probability tending to one}.
\]
Because $\tau_T/\sqrt T\to0$, all relevant pairs pass the gate simultaneously
with probability tending to one. On $\mathcal E_T$, every selected cluster is
one of the pairs already controlled; (A6) identifies its direction with every
nonzero loading it contains. A union bound and
$\Pr(\mathcal E_T^c)\to0$ establish $\Pr(\mathcal H_T)\to1$.
No conditioning argument that treats an estimated cluster as fixed is used.
\hfill$\square$

\paragraph{Corollary S1 (a population Ward condition).}
\label{cor:ward-partition}
Suppose (A1)--(A2) hold and every response has positive population variance.
Let $\bm R$ be the population response correlation matrix and
$\widehat{\bm R}_T$ its complete-data sample counterpart. For disjoint,
nonempty response sets $A,B$, define $\bm e_A=|A|^{-1}\bm1_A$ and the
squared Ward merge height
\begin{equation}\label{eq:ward-population-cost}
 H^2(A,B;\bm R)=
 \frac{2|A||B|}{|A|+|B|}
 (\bm e_A-\bm e_B)^\top\bm R(\bm e_A-\bm e_B).
\end{equation}
Here $\bm1_A$ is the $N$-vector indicating membership in $A$.
This is twice the increase in within-cluster sum of squares for unit-length
response vectors with Gram matrix $\bm R$; for two singletons it equals
$2(1-R_{kk'})$. Thus it uses the chord-distance Ward convention of
Section~\ref{sec:refit}.

Fix $\kappa\in(0,1)$. Consider every population Ward merge sequence that
starts at singletons and, at each step, chooses any pair attaining the
smallest current value of $H^2$. Denote this finite set of sequences by
$\mathcal L(\bm R)$ and their merge heights by $h_{\ell,s}$,
$s=1,\ldots,N-1$. Assume that:
\begin{enumerate}
 \item every sequence has $h_{\ell,N-1}>0$ and cutting at
 $\kappa h_{\ell,N-1}$ gives the same partition $\mathcal P_\star$;
 \item the cut has a positive margin from all merge heights,
 \[
  \min_{\ell\in\mathcal L(\bm R)}\min_{1\leq s<N}
  |h_{\ell,s}-\kappa h_{\ell,N-1}|>0.
 \]
\end{enumerate}
Then the sample chord-distance Ward partition cut at $\kappa$ times its
own final merge height satisfies
\begin{equation}\label{eq:ward-partition-consistency}
 \Pr(\widehat{\mathcal P}_T=\mathcal P_\star)\longrightarrow1.
\end{equation}
If each block of $\mathcal P_\star$ has coherent nonzero loading signs,
condition (A3) follows with $\mathfrak C=\mathcal P_\star$.
If (A4)--(A6) also hold for those blocks, Proposition~S3 therefore applies
to this sample-estimated Ward partition.

\paragraph{Proof.}
The law of large numbers, positive response variances and fixed $N$ give
$\widehat{\bm R}_T\to_p\bm R$ entrywise. For each pair $A,B$,
$H^2(A,B;\bm R)$ is a continuous function of $\bm R$.
Only finitely many partitions and cluster pairs can occur. At any state
reachable by a population minimum-cost sequence, the gap between a
minimum-cost pair and any strictly more costly pair is positive. Taking
the minimum of the finitely many positive gaps shows that, for matrices
sufficiently close to $\bm R$, a sample minimizer at any such state must
be one of its population minimizers. States without a strictly more
costly pair require no gap. Induction over the merges shows that every
sample sequence then belongs to $\mathcal L(\bm R)$, although its choices
among population ties may vary with the sample.

Along any fixed sequence, each height converges to its population value.
This convergence is uniform over the finite set $\mathcal L(\bm R)$.
The positive cut margin preserves, for every merge, whether its height
is below or above the fraction of the final height. Each possible sequence
therefore gives the same sample cut partition $\mathcal P_\star$ once
$\widehat{\bm R}_T$ is sufficiently close to $\bm R$. This proves
Equation~\eqref{eq:ward-partition-consistency}. Coherence of the blocks
gives the remaining part of (A3), and Proposition~S3 gives the last claim.
\hfill$\square$

The condition permits ties only when their alternative trees agree at the
chosen cut. A unique minimum at every population merge gives a unique
population tree; a positive final height and the cut margin are still
needed. Neither condition is inferred from observed positive correlations.
The result concerns fixed dimensions and a fixed cut fraction, and does
not apply to squared-distance Ward conventions or to arbitrary
pairwise-missing correlations.

\paragraph{Example (coherent Gaussian blocks).}
\label{ex:ward-coherent-blocks}
Let $G\geq2$ blocks each have size $m\geq2$, set $N=Gm$ and $M=G$, and
take independent dates with
\[
 \bm x_t\sim N(\bm0,\bm I_G),\qquad
 \bm\varepsilon_t\sim N(\bm0,\sigma^2\bm I_N),\qquad
 \bm x_t\ \perp\ \bm\varepsilon_t,
\]
where $a,\sigma>0$. For $k\in\mathcal C_g$, let
\begin{equation}\label{eq:ward-block-model}
 y_{tk}=a\,s_gx_{tg}+\varepsilon_{tk},\qquad s_g\in\{-1,+1\}.
\end{equation}
The signs may differ between blocks. Within a block the population
response correlation is $\rho=a^2/(a^2+\sigma^2)\in(0,1)$; between
blocks it is zero.

For two disjoint subsets of sizes $u,v$ from the same block,
Equation~\eqref{eq:ward-population-cost} gives
$H^2=2(1-\rho)$. For subsets from different blocks it gives
\[
 H^2=2(1-\rho)+\frac{4\rho uv}{u+v}>2(1-\rho).
\]
Consequently all within-block merges occur before any between-block merge,
regardless of ties. Once the blocks have formed, their centroids are
mutually orthogonal in the Gram representation and have squared norm
$\rho+(1-\rho)/m$. For unions of respectively $r$ and $s$ whole blocks,
Equation~\eqref{eq:ward-population-cost} then gives
$H^2=2\{1+(m-1)\rho\}$, independently of $r,s$.
Thus every population sequence has within-block heights
$h_W=\sqrt{2(1-\rho)}$ and between-block heights
$h_B=\sqrt{2\{1+(m-1)\rho\}}$, including its final height. Every fixed cut
fraction satisfying
\begin{equation}\label{eq:ward-block-cut}
 \sqrt{\frac{1-\rho}{1+(m-1)\rho}}<\kappa<1
\end{equation}
has a positive margin and yields the true block partition under every tie
choice. Corollary~S1 therefore establishes (A3) for this data-generating model.

For each relevant pair $(g,\mathcal C_g)$, the population pooled slope is
$b_{g,\mathcal C_g}=a s_g$, $E[x_{tg}^2]=1$, and its influence variance is
$\omega_{g,\mathcal C_g}^2=\sigma^2/m$. Conditions (A4) and (A6) follow,
and all Gaussian moment and exogeneity conditions hold. With any threshold
sequence satisfying (A5), the learned Ward gate has correct signs on the
nonzero coefficients with probability tending to one. This example establishes
a nonempty model class; it is not a claim that the financial calibration or the backtest
data satisfy these separation and sign conditions, nor a support or prediction
guarantee for the fitted estimator.

All responses in this example have the same variance $a^2+\sigma^2$.
Population standardization therefore leaves the response correlation geometry
and loading signs unchanged, dividing the relevant pooled slopes by
$\sqrt{a^2+\sigma^2}$ and their influence variances by $a^2+\sigma^2$.
Training-sample standard deviations converge to these positive population
scales. Continuity of the finitely many sample moments therefore preserves
the pooled-slope limits and the positive limits of $T\widehat V_j$ needed
for the on-support gate argument. This statement concerns eventual gate
signs; it does not identify a centered limiting distribution after estimated
scale normalization. In particular, standardization does not create a
population single-factor sign reversal in this example.

\paragraph{Scope and limitations.}
The proof allows clusters estimated from the same observations when the event
in (A3) has probability tending to one. Corollary~S1 establishes that event
under population partition and cut-margin conditions, with an explicit model
in which the required sign agreement also holds. It does not establish those
conditions for arbitrary response models, for the backtest, or
for dimensions increasing with sample size. Observed coherence of single-factor signs
cannot verify coherence of the loading signs or (A6), since the true loadings
are unobserved.

For a prespecified pair computed in fixed measurement units or with fixed
external scaling, a zero single-factor slope and a nondegenerate score variance
give an asymptotically standard normal date-score statistic by a separate
central-limit argument. A fixed threshold then retains a nonvanishing
fraction of such pairs. This fixed-scale statement is not asserted after
jointly estimating heterogeneous response standard deviations.
This observation is not a multiplicity result and
does not transfer to adaptively selected clusters without further analysis.
A zero loading can also have a nonzero pooled single-factor slope,
so a growing threshold alone need not identify the coefficient support.

A pooled single-factor slope is not a cellwise consistent pilot for the
loadings. With independent predictors and two response vectors $(1,0)$ and
$(0,1)$ in one cluster, both pooled pilots converge to $1/2$. Thus single-factor sign-guided
pooling alone does not identify each member's zero coefficients. No
support-recovery or oracle-distribution result for a penalized refit is
claimed here.

Finally, fixed-span recency weighting has bounded effective temporal sample
size, missing observations change the pooled estimating equation, and serial
dependence changes its long-run score variance. None is covered by the iid,
complete-data proposition. These limitations also apply when interpreting the backtest.

\FloatBarrier

\section{Monte Carlo check of the pooling precision formula}\label{app:precision-check}

This diagnostic checks an elementary fixed-design special case, not the
performance of an estimated financial forecast.
For equal averaging weights $\bm a$ over $m$ responses with residual
covariance $\bm\Omega$, the variance factor in
Equation~\eqref{eq:joint-cov} is
\begin{equation}\label{eq:supp-precision-factor}
 \bm a^\top\bm\Omega\bm a
 =\frac{\sigma^2}{m}\{1+(m-1)\rho_e\}.
\end{equation}
This gives the conditional variance factor of a
pooled slope under equal member slopes, equal single-factor residual variances and a
common single-factor residual correlation $\rho_e$. The check holds one predictor
fixed and verifies three quantities by simulation: the ratio of the member-slope
standard error to the pooled-slope standard error against
$\sqrt{m/\{1+(m-1)\rho_e\}}$, the mean of the date-score variance of
Equation~\eqref{eq:date-score} relative to the true conditional variance, and
the mean of the independent-cell variance relative to the same truth.

\begin{figure}[htbp]
\centering
\includegraphics[width=\linewidth]{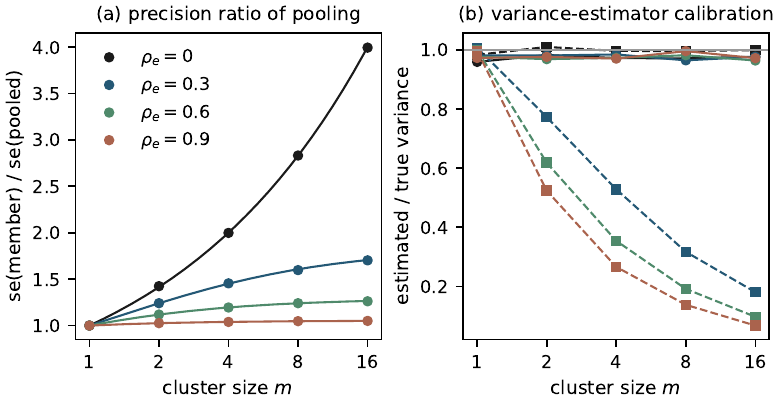}
\caption{Pooling precision follows $\sqrt{m/\{1+(m-1)\rho_e\}}$, and the
independent-cell variance overstates precision by $1+(m-1)\rho_e$. Monte
Carlo with one fixed predictor, $T=80$, common member slope $0.2$,
equicorrelated unit-variance single-factor residuals and 20,000 replications per
cell. (a) Ratio of the member-slope standard error to the pooled-slope
standard error, Monte Carlo (points) against the formula (lines). (b) Mean of
the date-score variance (circles) and of the independent-cell variance
(squares), each divided by the Monte Carlo variance of the pooled slope.
Produced by \texttt{pooling\_precision\_check.py}.}
\label{fig:precision}
\end{figure}

\paragraph{Protocol.}
One predictor $x_t\sim N(0,1)$, $t=1,\ldots,80$, is drawn once (seed 20261025),
centered and held fixed. For each cell $(m,\rho_e)$ with $m\in\{1,2,4,8,16\}$
and $\rho_e\in\{0,0.3,0.6,0.9\}$, the $m$ responses are
$y_{tk}=0.2\,x_t+e_{tk}$ with $\bm e_t\sim N(\bm0,\,(1-\rho_e)\bm I_m+\rho_e\bm1\bm1^\top)$
independent over dates, in 20,000 replications. Each replication
computes the pooled slope of Equation~\eqref{eq:slope-cluster}, the date-score
variance, the independent-cell variance $\mathrm{SSR}/\{(Tm-1)D_j\}$, the $m$
member slopes, and the date-score statistics of the pooled slope and of the
first member slope. The precision ratio is the mean across members of the
Monte Carlo standard deviation of a member slope divided by the Monte Carlo
standard deviation of the pooled slope. The variance ratios divide the mean of
each estimator by the Monte Carlo variance of the pooled slope. The retention
columns are the proportions of replications in which the pooled and the
singleton statistic exceed the threshold $2$ in absolute value. The producer
is \nolinkurl{pooling_precision_check.py} and the saved table is
\nolinkurl{pooling_precision_check.csv}.
Figure~\ref{fig:precision} plots the two checked ratios against $m$ for each
$\rho_e$, and Table~\ref{tab:precision-check} gives the cell values.

\begin{table}[htbp]\centering\small\setlength{\tabcolsep}{4.5pt}
\caption{Monte Carlo check of the pooling precision formula. Ratio is the
empirical member-to-pooled standard-error ratio and Formula is
$\sqrt{m/\{1+(m-1)\rho_e\}}$. Date and Indep.\ are the mean date-score and
independent-cell variances divided by the Monte Carlo variance of the pooled
slope. Pooled and Single are retention proportions at threshold $2$ for the
pooled and singleton gates with member slope $0.2$, $T=80$ and
20,000 replications per cell.}
\label{tab:precision-check}
\begin{tabular}{rrrrrrrr}\toprule
$m$ & $\rho_e$ & Ratio & Formula & Date & Indep. & Pooled & Single\\\midrule
1 & 0.0 & 1.000 & 1.000 & 0.959 & 0.983 & 0.440 & 0.440 \\
2 & 0.0 & 1.424 & 1.414 & 0.982 & 1.009 & 0.720 & 0.445 \\
4 & 0.0 & 1.998 & 2.000 & 0.972 & 0.996 & 0.946 & 0.443 \\
8 & 0.0 & 2.831 & 2.828 & 0.971 & 0.996 & 0.999 & 0.439 \\
16 & 0.0 & 3.993 & 4.000 & 0.976 & 0.999 & 1.000 & 0.439 \\
1 & 0.3 & 1.000 & 1.000 & 0.980 & 1.006 & 0.444 & 0.444 \\
2 & 0.3 & 1.241 & 1.240 & 0.980 & 0.772 & 0.607 & 0.440 \\
4 & 0.3 & 1.455 & 1.451 & 0.984 & 0.528 & 0.737 & 0.442 \\
8 & 0.3 & 1.597 & 1.606 & 0.964 & 0.317 & 0.815 & 0.438 \\
16 & 0.3 & 1.702 & 1.706 & 0.976 & 0.181 & 0.860 & 0.440 \\
1 & 0.6 & 1.000 & 1.000 & 0.976 & 1.000 & 0.448 & 0.448 \\
2 & 0.6 & 1.119 & 1.118 & 0.968 & 0.618 & 0.520 & 0.435 \\
4 & 0.6 & 1.195 & 1.195 & 0.972 & 0.354 & 0.580 & 0.449 \\
8 & 0.6 & 1.241 & 1.240 & 0.981 & 0.192 & 0.609 & 0.446 \\
16 & 0.6 & 1.262 & 1.265 & 0.964 & 0.098 & 0.617 & 0.441 \\
1 & 0.9 & 1.000 & 1.000 & 0.972 & 0.996 & 0.445 & 0.445 \\
2 & 0.9 & 1.026 & 1.026 & 0.976 & 0.524 & 0.466 & 0.449 \\
4 & 0.9 & 1.039 & 1.040 & 0.970 & 0.266 & 0.477 & 0.446 \\
8 & 0.9 & 1.048 & 1.047 & 0.995 & 0.138 & 0.471 & 0.440 \\
16 & 0.9 & 1.050 & 1.050 & 0.972 & 0.068 & 0.480 & 0.444 \\
\bottomrule\end{tabular}
\end{table}

\paragraph{Reading.}
The empirical ratio follows the formula at every cell, with a largest absolute
deviation of $0.010$ at $m=2$, $\rho_e=0$. The date-score variance averages
between $0.959$ and $0.995$ of the true conditional variance. The shortfall is
the usual finite-sample downward bias of a sandwich estimator at $T=80$, which
the $T/(T-1)$ multiplier does not remove, and it does not affect the positive
score-scale limit used by Proposition~S3 in
Section~\ref{app:marginal-theory}. The independent-cell variance averages
$1/\{1+(m-1)\rho_e\}$ of the truth, as Equation~\eqref{eq:supp-precision-factor}
predicts, so its gate statistic is inflated by $\sqrt{1+(m-1)\rho_e}$ whenever
single-factor residuals are correlated. The retention columns show the practical
consequence for a weak signal: at $\rho_e=0$ the pooled gate at threshold $2$
retains the active slope in $0.95$ of replications for $m=4$ against $0.44$
for the singleton gate, and the gain shrinks to $0.58$ at $\rho_e=0.6$ and to
$0.48$ at $\rho_e=0.9$. The check uses a prespecified cluster with equal member
slopes and makes no statement about learned clusters or unequal effects.

\FloatBarrier

\section{Monte Carlo check of the limit experiment}\label{app:limit-check}

Table~\ref{tab:s-limit-check} compares part (i) of Theorem~\ref{thm:limit}
of the article with a Monte Carlo experiment that violates the assumptions
of the exact law. The design has $N=8$ assets in two clusters of four and
$M=3$ factors with correlations $0.5$, $0.3$ and $0.5$. Factors and errors
are Student-$t$ with eight degrees of freedom, the error scale is
proportional to $(0.5+0.5x_{t1}^2)^{1/2}$, and the within-cluster residual
correlation is $0.4$. HC1 scales and Ward groups at cut $0.6$ are recomputed
in every replication. The weak cell has $\theta=1.5$ and $\vartheta=1.375$,
and the population limits of Equation~\eqref{eq:supp-sandwich} are
$s_z=1.2782$, $s_g=0.9743$ and $\rho=0.7350$. The learned partition equalled
the population partition in every replication.
\begin{table}[htbp]
\centering\small
\caption{The risk of the feasible gate approaches the exact Gaussian risk at the local parameters: $T$ times the Monte Carlo mean squared error of the exclusion and release estimators in the weak cell, and the weak-gate frequency, against the values of Proposition~\ref{prop:risk} of the article. Replications are 40,000 at $T=60$ and $T=120$, 30,000 at $T=480$ and 12,000 at $T=1{,}920$, with seed 20261110. Monte Carlo standard errors of the risks are 0.008 to 0.022.}
\label{tab:s-limit-check}
\begin{tabular}{llrrrrr}
\toprule
$\tau$ & Quantity & Proposition~\ref{prop:risk} & $T=60$ & $T=120$ & $T=480$ & $T=1{,}920$ \\
\midrule
2 & $T\times$ risk, exclusion & 2.2557 & 2.2192 & 2.2196 & 2.2246 & 2.2705 \\
2 & $T\times$ risk, release & 1.6331 & 1.7640 & 1.7045 & 1.6297 & 1.6676 \\
2 & Weak-gate probability & 0.7217 & 0.6740 & 0.6875 & 0.7105 & 0.7197 \\
1 & $T\times$ risk, exclusion & 1.7313 & 1.7876 & 1.7596 & 1.7089 & 1.7320 \\
1 & $T\times$ risk, release & 1.6130 & 1.7492 & 1.6667 & 1.6077 & 1.6056 \\
1 & Weak-gate probability & 0.3325 & 0.3123 & 0.3196 & 0.3264 & 0.3250 \\
\bottomrule
\end{tabular}
\end{table}
The exclusion risk is within 3.3\% of its limit at $T=60$ and within 0.7\%
at $T=1{,}920$. At $T=60$, release risk exceeds its limit by 8.0\% and
8.4\% at thresholds two and one, respectively. Parts (ii) and (iii) of the theorem have no numerical check.

We repeated the experiment with the eleven calibrated factor correlations and two
groups of 25 assets (Table~\ref{tab:r2-limit}). For high-yield credit the
member and pooled local slopes are 1.17 and 1.41 times their sandwich
standard deviations. At 1,920 months the four risk estimates are within 2\%
of their limits. At 60 months the release risk exceeds its limit by 26\% at
both thresholds, and the exclusion risk exceeds its limit by 15\% and 3\% at
thresholds one and two. The difference between the exclusion and release
risks, the quantity of Corollary~\ref{cor:crossover} of the article, is
further from its limit than either risk at every history. At threshold two
it is 1.84, 3.26, 4.32 and 4.80 at the four histories against a limit of
4.64. At threshold one it is $-0.17$ at 60 months, with a paired 95\%
interval of $[-0.32,-0.01]$, against a limit of 1.08, and it is 0.61, 0.97
and 0.98 at the longer histories. Exact partition recovery exceeds 99.98\%
at 60 months.

\begin{table}[!htbp]
\centering\small
\caption{Calibrated high-yield credit cell. Risks are $T$ times MSE. The last row of each panel counts passing gates for the other group's zero pooled slope. Draw counts match Table~\ref{tab:s-limit-check} at each threshold.}\label{tab:r2-limit}
\setlength{\tabcolsep}{4pt}
\fitwidth{\begin{tabular}{rlrrrrr}\toprule
$\tau$ & Quantity & Limit & 60 & 120 & 480 & 1,920 \\
\midrule
1 & Scaled exclusion risk & 13.9720 & 16.1350 & 15.0057 & 14.1428 & 14.1286 \\
1 & Scaled release risk & 12.8958 & 16.3009 & 14.3998 & 13.1768 & 13.1464 \\
1 & Weak-gate frequency & 0.3329 & 0.3504 & 0.3366 & 0.3352 & 0.3379 \\
1 & Exact partition & 1 & 0.99990 & 0.99997 & 1.00000 & 1.00000 \\
1 & Null retention & 0.3173 & 0.3421 & 0.3326 & 0.3263 & 0.3234 \\
\midrule
2 & Scaled exclusion risk & 17.8096 & 18.4107 & 18.0342 & 17.8109 & 17.7955 \\
2 & Scaled release risk & 13.1713 & 16.5691 & 14.7717 & 13.4897 & 12.9970 \\
2 & Weak-gate frequency & 0.7221 & 0.7120 & 0.7080 & 0.7144 & 0.7212 \\
2 & Exact partition & 1 & 0.99982 & 0.99997 & 1.00000 & 1.00000 \\
2 & Null retention & 0.0455 & 0.0600 & 0.0551 & 0.0481 & 0.0474 \\
\bottomrule\end{tabular}}
\end{table}
\FloatBarrier

For Lemma~\ref{lem:refit} of the article, the ratio
$\|\bm t-\bm p\|_{\bm Q}/(\lambda c_J)$ had maximum $0.48$ over the 365 of
400 random problems with three to six coordinates that the solver completed.
In a seeded replay, SLSQP completed 366 problems and stopped on 34 with a
positive directional derivative in its line search. Conic solves completed
all 34. The maximum ratio over all 400 replayed problems was $0.4878$.
The original run kept no failed case identifiers, and subsequent random draws
depend on solver success, so its 35 individual exits cannot be identified.
The single-coordinate case of Equation~\eqref{eq:span} held to
$3.6\times10^{-15}$ on the original solver's 365 successful cases.
\FloatBarrier

\section{Forecast-loss geometry, units and pooled-slope shrinkage}
\label{app:forecast-loss-proofs}

The results in this section are algebraic statements about the declared
forecast target. They add no sampling law for learned groups or penalized
fits. Expectations below may be taken conditional on a fixed information set;
the target and loss metric must then be fixed under that conditioning, and
the stated second moments must exist. A claim about a random estimated
metric requires its joint distribution and is not supplied by these formulas.

\subsection{Joint forecast risk and cross moments}
\label{app:forecast-risk-proof}

Write $\bm e=\widehat{\bm\mu}-\bm\mu$, and define four vectors
$\bm u_1=\bm\Delta\bm\pi$, $\bm u_2=\bm\beta\bm d_\pi$,
$\bm u_3=\bm\Delta\bm d_\pi$ and $\bm u_4=\bm d_a$.
Expanding $(\bm\beta+\bm\Delta)(\bm\pi+\bm d_\pi)
+\bm a+\bm d_a-(\bm\beta\bm\pi+\bm a)$ proves the decomposition of Section~\ref{sec:setup} of the article:
$\bm e=\sum_{r=1}^4\bm u_r$.
The product-error term is retained even if the separate loading and premium
estimators are unbiased. Its mean need not be zero when their errors depend
on common observations.

Let $\bm H$ be a fixed symmetric positive-semidefinite $N\times N$ matrix,
and set $L_H=\bm e^\top\bm H\bm e$. With
$\bm b_e=E\bm e$ and finite $E\|\bm e\|_2^2$,
\begin{equation}\label{eq:supp-joint-risk}
 \begin{aligned}
 E[L_H]&=\operatorname{tr}\{\bm H\operatorname{Cov}(\bm e)\}
                 +\bm b_e^\top\bm H\bm b_e,\\
 E[L_H]&=\sum_{r=1}^4 E[\bm u_r^\top\bm H\bm u_r]
          +2\sum_{r<s}E[\bm u_r^\top\bm H\bm u_s].
 \end{aligned}
\end{equation}
The second line additionally assumes finite second moments for the four
components. The first identity follows by writing
$\bm e=(\bm e-\bm b_e)+\bm b_e$ and taking expectations; the centered
linear cross term has expectation zero. The second follows by multiplying
out the sum. Cross terms are signed, and are not separate nonnegative risk
contributions. Independence of two components removes their covariance but
leaves the product of their means. Thus dropping a cross moment requires
its own justification. Choosing $\bm H=\bm I_N/N$ gives full mean loss;
choosing a fixed $\bm H=\bm\Omega_A^{-1}$ gives the covariance-weighted
loss when the positive-definite asset covariance $\bm\Omega_A$ is known.

For fixed premiums, let $\bm\delta_k\in\mathbb R^M$ be the transpose of row
$k$ of $\bm\Delta$, and define
$\bm Q_k=E[\bm\delta_k\bm\delta_k^\top]$. This is a second-moment
matrix, including bias, rather than a covariance matrix alone. Then
\begin{equation}\label{eq:supp-component-risk}
 \begin{aligned}
 E[L_\mu]&=\frac1N\sum_{k=1}^N\bm\pi^\top\bm Q_k\bm\pi,\\
 E[L_{\mathrm{attr}}]&=\frac1N\sum_{k=1}^N\sum_{j=1}^M
                           \pi_j^2(\bm Q_k)_{jj},\\
 E[L_{\mu,\mathrm{full}}]&=E[L_\mu]+\frac1N\sum_{k=1}^N E[d_{a,k}^2]
       +\frac2N\sum_{k=1}^N\bm\pi^\top E[\bm\delta_k d_{a,k}].
 \end{aligned}
\end{equation}
These follow by expanding each asset's squared error and summing. The
off-diagonal entries of $\bm Q_k$ can change the ranking between component
and total mean loss. With one asset, $\bm\pi=(1,1)^\top$ and
$\bm\Sigma_F=\bm I_2$, deterministic errors $(1,-1)^\top$ have
$L_{\mathrm{pred}}=L_{\mathrm{attr}}=2$ but $L_\mu=0$; errors
$(0.2,0.2)^\top$ instead have $L_{\mathrm{pred}}=L_{\mathrm{attr}}=0.08$
and $L_\mu=0.16$. Likewise, a loading-induced mean error of $1$ and an
admitted-alpha error of $-1$ yield zero full mean error, despite their two
positive squared contributions. These are deterministic counterexamples to
an ordering claim, not reasons to select an estimator by accidental
cancellation in one sample.

Writing $\|\bm v\|_H=\|\bm H^{1/2}\bm v\|_2$, the triangle inequality
gives the always-valid pointwise bound
\begin{equation}\label{eq:supp-forecast-triangle}
 \sqrt{L_H}\leq
 \|\bm\Delta\bm\pi\|_H+\|\bm\beta\bm d_\pi\|_H+
 \|\bm\Delta\bm d_\pi\|_H+\|\bm d_a\|_H.
\end{equation}
For example, the third term is at most
$\|\bm H^{1/2}\bm\Delta\|_{\mathrm{op}}\|\bm d_\pi\|_2$.
For singular $\bm H$ this is a seminorm argument through
$\bm H^{1/2}$ and remains valid. Squaring the right side retains its
nonnegative cross products; replacing it by the sum of four squared terms
without a multiplier is not justified. Neither this bound nor
Equation~\eqref{eq:supp-loss-bounds} orders two estimation procedures.

For an additional decision interpretation, consider only the unconstrained
quadratic problem
$U_\mu(\bm w)=\bm\mu^\top\bm w-
\eta\bm w^\top\bm\Omega_A\bm w/2$ on $\mathbb R^N$, where
$\eta>0$ and the same positive-definite $\bm\Omega_A$ is used for the
oracle and forecast portfolios. Completing the square yields
$\bm w_\star=\bm\Omega_A^{-1}\bm\mu/\eta$ and
$\widehat{\bm w}=\bm\Omega_A^{-1}\widehat{\bm\mu}/\eta$, hence
\begin{equation}\label{eq:supp-quadratic-regret}
 U_\mu(\bm w_\star)-U_\mu(\widehat{\bm w})
 =\frac{1}{2\eta}\bm e^\top\bm\Omega_A^{-1}\bm e.
\end{equation}
This equality does not describe the constrained, transaction-cost-bearing
backtest. There the applicable common-feasible-set result is
Equation~\eqref{eq:supp-objective-regret}. Covariance estimation error,
changing feasible sets or different penalties are not covered by either
fixed-problem comparison. If $\bm\Omega_A$ has eigenvalues $\omega_i>0$
and orthonormal eigenvectors $\bm v_i$, its loss is
$\sum_i(\bm v_i^\top\bm e)^2/\omega_i$: errors along low-variance
directions can matter disproportionately without being large in Euclidean
norm. This is a geometric statement, not a calibrated investment claim.

\subsection{Coordinate recovery and horizon conventions}
\label{app:forecast-units-proof}

For one observation, suppose the frozen training transformation is
$\bm x^*=\bm D_x^{-1}(\bm x-\bm c_x)$ and
$\bm y^*=\bm D_y^{-1}(\bm y-\bm c_y)$, where both diagonal scale
matrices are strictly positive. Substitution into the fitted relation
$\widehat{\bm y}^*=\widehat{\bm\alpha}^*
+\widehat{\bm\beta}^*\bm x^*$ gives
\begin{equation}\label{eq:supp-units}
 \widehat{\bm\beta}=\bm D_y\widehat{\bm\beta}^*\bm D_x^{-1},
 \qquad
 \widehat{\bm\alpha}=\bm c_y+\bm D_y\widehat{\bm\alpha}^*
                          -\widehat{\bm\beta}\bm c_x.
\end{equation}
Consequently, a one-period forecast admitting the full fitted intercept
obeys
\[
 \widehat{\bm\alpha}+\widehat{\bm\beta}\widehat{\bm\pi}
 =\bm c_y+\bm D_y\bigl\{
 \widehat{\bm\alpha}^*+\widehat{\bm\beta}^*\bm D_x^{-1}
              (\widehat{\bm\pi}-\bm c_x)\bigr\}.
\]
Using a raw-unit premium directly with standardized slopes generally violates
this identity. When a mandate omits or otherwise transforms residual alpha,
apply its policy explicitly after recovering the coefficients; it is not
equivalent to deleting a centered intercept in arbitrary analysis units.
If full forecast errors satisfy $\bm e=\bm D_y\bm e^*$, the corresponding
metric is $\bm H^*=\bm D_y\bm H\bm D_y$. Reusing an unadjusted identity
metric after response scaling changes the loss being optimized or reported.

Linear horizon conversion requires an additive return target. If the same
loading matrix applies to each of $h$ future subperiods and the residual
conditional means under the decision-date information set are
$\bm a_{t,r}$, linearity of conditional expectation gives
\[
 E_t\!\left[\sum_{r=1}^h\bm y_{t+r}\right]
 =\bm\beta\sum_{r=1}^h E_t[\bm x_{t+r}]
      +\sum_{r=1}^h\bm a_{t,r}.
\]
Multiplication of a one-period premium and residual mean by $h$ is justified
under the additional assumption that those conditional means are constant over the horizon. No
independence assumption is needed for the additive identity; it does not
justify a formula for compounded simple returns. Time-varying future
loadings or a compounded target require a separate model. Covariances
aggregate with all cross-period covariance terms. With common marginal
covariances, the sum has covariance $h$ times the one-period covariance
when the aggregate cross-period contribution is zero, in particular when
all cross-period covariances vanish.
Cash, factor premiums and admitted alpha must share the chosen horizon and
excess/total-return convention before forecast assembly.

\subsection{The pooled-slope shrinkage path}
\label{app:pooled-shrinkage-proof}

Fix a complete full-rank training design, its strictly positive weights and
target labels. Let $\bar{\bm x}_w,\bar y_{k,w}$ be weighted means,
$\bm X_c,\bm y_{k,c}$ their centered arrays,
$s_w=\sum_t w_t$, and $\bm K=\bm X_c^\top\bm W\bm X_c/s_w$.
Let $\bm b_{k,0}$ be the individual joint-WLS slope and $\bm g_k$ the
arithmetic mean of those slopes within asset $k$'s target group, all in the
same analysis coordinates. Treat the target as fixed when optimizing this
realized training objective. Minimizing
\[
 s_w^{-1}\sum_t w_t(y_{tk}-\alpha_k-\bm x_t^\top\bm b_k)^2
       +\lambda\|\bm b_k-\bm g_k\|_2^2
\]
first over the unpenalized intercept gives
$\alpha_k=\bar y_{k,w}-\bar{\bm x}_w^\top\bm b_k$.
The slope normal equation is
$(\bm K+\lambda\bm I_M)\bm b_k=
\bm K\bm b_{k,0}+\lambda\bm g_k$. Thus, for finite $\lambda\geq0$,
\begin{equation}\label{eq:supp-pooled-solution}
 \bm b_{k,\lambda}
 =\bm g_k+(\bm K+\lambda\bm I_M)^{-1}
                 \bm K(\bm b_{k,0}-\bm g_k).
\end{equation}
In an eigenbasis of $\bm K$, the multiplier on each target-relative
coordinate is $d_j/(d_j+\lambda)$, with $d_j>0$. Therefore zero penalty
returns the multi-factor WLS fit, and the limit as $\lambda\to\infty$ is the pooled
slope target, with its asset-specific fitted intercept. The paper reference
implements that infinite endpoint exactly rather than with an arbitrary
large finite penalty. Its mean-one weight normalization makes $s_w=T$;
the equivalent unnormalized Gram solve contains $s_w\lambda$.

Full design rank remains necessary for this comparator even for
$\lambda>0$, because the target itself uses identified individual WLS
slopes. The target is data-dependent across repeated samples: conditioning
on its observed numerical value is an optimization device, not a proof that
the target is statistically independent of those slopes. The path supplies
no universal improvement in coefficient, expected-return or allocation
risk. Changing scales changes the squared-distance penalty and requires a
corresponding declared estimator; it is not a mere display conversion.

\section{From factor-model estimation to an expected-return forecast}
\label{app:forecast-algorithm}

The forecast construction uses the main article's information set and units.
The fitted regression intercept $\widehat{\bm\alpha}$ and the residual
component $\widehat{\bm a}$ admitted to a forecast are distinct objects.
After recovering coefficients in the original return units, the forecast
combines $\widehat{\bm\beta}$ with a factor-premium vector available at the
decision cutoff and adds the explicitly admitted residual component.
Prediction using subsequently observed factor returns is a separate
reconstruction task. Portfolio performance is a downstream consequence,
with its own covariance, constraints, turnover and costs.

\subsection{Estimation and validation protocol}

The following steps describe the financial workflow. Each study retains its
own declared observation weights, transformations and penalty normalization.

\begin{enumerate}
 \item Fix the decision date, forecast horizon, asset/factor order and complete
 estimation sample. Record factor-premium source dates and availability dates.
 Use no later return to construct an earlier forecast. Missing, nonfinite or
 rank-deficient inputs must be handled by the declared implementation rule,
 not by silent factor deletion or replacement histories.
 \item Within each training prefix, estimate its centering/scales and supplied
 or learned grouping. The Monte Carlo study uses equal date
 weights and training-standardized coordinates. The backtest
 retains raw return units, recursive EW demeaning and its parent EW
 conventions. Neither transformation may be copied from validation or
 evaluation observations.
 \item Estimate multi-factor evidence for each group and factor using
 Equations~\eqref{eq:conditional-slope}--\eqref{eq:hc1}. Pool member score
 contributions before squaring so contemporaneous residual dependence is
 retained. The threshold is a regularization choice, not a significance level.
 Single-factor evidence is an explicitly different comparator.
 \item Map a passing gate to its sign restriction. Under release, leave weak
 cells unrestricted; under exclusion, force them to zero. Keep penalty groups
 fixed in the matched sign-guided singleton intervention, changing only the
 averaging of the gate evidence. A zero numerical penalty does not remove
 imposed signs or zeros.
 \item Fit asset-specific coefficients with the declared HCGL objective, or fit
 the separately tuned pooled-slope shrinkage comparator. Compute the
 ungated zero-solution penalty scale from the appropriate training design and
 penalty grouping. Matched-penalty interventions retain the same numerical
 penalty; separately tuned procedures answer a different comparison.
 \item Evaluate candidates on the next chronological validation block. Relearn
 preprocessing, partitions, evidence and any pooled target inside every
 prefix. Select using the frozen validation criterion, grids, endpoint,
 tie-breaking and failure rules. The existing protocols tune reconstruction
 loss, not unobservable true expected-return error. True loadings, evaluation
 outcomes and future premium estimates never select a candidate.
 \item Refit the selected procedure on its full admissible training sample and
 transform both slopes and intercepts back to the original asset/factor
 units. The premium vector and admitted residual component must use the
 forecast horizon's return convention. Add cash once if a total-return
 forecast is required.
 \item Retain the gate snapshot, groups, transformations, selected penalty,
 fitted arrays, premium inputs and availability cutoffs. Verify prediction,
 forecast and loss identities from these saved objects. Numerical failure
 is recorded and cannot be silently excluded from a reported inventory.
\end{enumerate}

\subsection{Input, gate and penalty conventions}
\label{app:algorithm-inputs}

The following conventions specify the paper's monthly reference
implementations. They are not package defaults and do not change the
backtest protocol. The gate
and shrinkage functions accept complete finite real arrays with matching
date counts and nonempty columns. Date and asset/factor identity alignment
belongs to the caller; neither helper discards, imputes or standardizes
observations. Supplied labels cover every response in the given order.
Date weights are finite and strictly positive, then normalized to mean one.
Multi-factor evidence requires full rank of $[\bm1,\bm X]$ and
$T>M+1$ for positive HC1 degrees of freedom. The single-factor sign-guided comparator allows
cross-factor collinearity but requires $T>2$, a positive weighted-centered
sum of squares for each factor and Kish effective size greater than
$1+10^{-12}$. Invalid inputs raise an error rather than trigger a single-factor
or reduced-factor fallback. HC1 uses contemporaneous date scores and does
not supply a serial-dependence correction.

A nonzero slope passes when its absolute statistic is at least the declared
finite threshold $\tau\geq0$. At zero standard error, a nonzero slope has
signed infinite statistic; the exact $0/0$ convention is statistic zero.
An exact zero slope remains weak even at $\tau=0$. Exclusion imposes passing
signs and forces weak cells to zero. Release imposes passing signs and leaves
weak cells unrestricted. The zero-only diagnostic leaves passing cells
unrestricted and forces weak cells to zero. A zero HCGL penalty preserves
the imposed signs and zeros; it is not an ungated WLS endpoint.

Monthly transformations use weighted means and population standard deviations
(divisor equal to the weight sum). A factor or response scale at most
$10^{-12}$ is rejected. The Ward construction uses the
$\sqrt{w_t}$-weighted standardized response vectors: Euclidean distance
divided by $\sqrt T$ equals $\sqrt{2(1-C_{kk',w})}$ for mean-one weights.
The cut is $0.6$ times the final merge height. All quantities are recomputed
within the current prefix. The gate groups determine which evidence is
averaged; the penalty groups determine the multipliers attached to HCGL's
asset-row norms.
They are separately recorded. The monthly HCGL mixture is $\nu=0.5$ with
$q_g=\sqrt{|\mathcal C_g|/G}$ under Equation~\eqref{eq:sgl-sign}.

Sparse penalties are fractions of the ungated zero-solution scale from the
current fit design and penalty groups. Sign-guided singleton evidence retains
the learned penalty groups and their scale. Its separately tuned arm selects
its own fraction; the matched diagnostic copies the pooled procedure's
numerical penalty without retuning. Pooled-slope shrinkage instead
uses an absolute penalty in the normalization of
Section~\ref{app:pooled-shrinkage-proof} and imposes no hard sign cone.

\paragraph{Multi-response comparators.}
Every comparator uses the training-standardized inputs, the mean squared
residual loss and the chronological folds of the sign-guided Lasso, with
one penalty shared by all assets. The Lasso penalizes the sum of absolute
loadings over all asset--factor cells. Cooperative Lasso
\citep{Chiquet+Grandvalet+Charbonnier:2012} uses the learned response
clusters. For each cluster and factor it penalizes the Euclidean norm of
the positive parts of the member loadings plus the Euclidean norm of their
negative parts, with the multiplier $q_g$. UniLasso
\citep{Chatterjee+Hastie+Tibshirani:2025} is fitted asset by asset. Its
first stage forms the leave-one-out fitted values of each single-factor
regression with an intercept. Its second stage is a nonnegative Lasso on
those centered features, so each loading keeps the sign of its
single-factor slope. We run UniLasso with equal date weights only. Ridge
is the package estimator.

\subsection{Chronological selection, ties and failures}
\label{app:algorithm-selection}

For a monthly training sample of length $T$, write $d=\lfloor T/6\rfloor$.
The three prefixes end after
$\lfloor T/2\rfloor+jd$ observations, $j=0,1,2$, and each is validated on
the next $d$ observations. Thus $T=60$ uses prefix lengths $30,40,50$ and
ten-date validation blocks; $T=120$ uses $60,80,100$ and twenty-date blocks.
For every candidate, compute the mean squared prediction error over its
validation dates and assets, after dividing each asset's residual by its
full-prefix training response standard deviation. Average the three fold
scores equally. There is no validation-date weighting. The full-prefix
scale is also used to score split/cross-fit procedures; neither validation
observations nor a constituent fit's distinct scale defines that score.

The sparse fraction grid is
\[
 \{0,10^{-6},10^{-5},10^{-4},0.001,0.003,0.01,0.03,0.1,0.3,1\}.
\]
The initial absolute grid for ridge and pooled-slope shrinkage is
\[
 \begin{split}
 \{&0,10^{-4},0.001,0.003,0.01,0.03,0.1,0.3,1,3,10,30,\\
   &100,1000,10000,\infty\}.
 \end{split}
\]
If its selected candidate is the largest finite grid value, successively
admit $10^5,10^6,10^7,10^8$ and repeat selection; report an exhausted upper
boundary if selection remains at the final finite edge. For exactly three
finite fold scores per candidate, scores within $10^{-12}$ of the minimum
are tied and the largest penalty wins, with infinity ordered last.
The infinite endpoint is exact pooled targeting for the pooled comparator
and must not be interpreted as a finite-penalty stationarity condition.
All preprocessing, groups, evidence, targets and fit checks are repeated in
each prefix and on the final training refit. Cross-fitting selects a common
fraction by the score of its averaged raw-unit predictions, not by averaging
the constituent scores.

Invalid folds or fits propagate failure; no candidate or validation fold is
silently omitted from the comparison. The monthly sparse reference permits
at most 20,000 FISTA iterations, checks every five iterations and stops at
normalized proximal-gradient residual at most $2\times10^{-8}$. Final
acceptance requires residual at most $10^{-7}$ and sign/zero violation at
most $10^{-9}$. The execution wrapper retains partial output and a failure
record if a unit fails, and retries are explicit.
In the reported run each unit was accepted on these solver certificates and
on a recomputation of its selection from the saved fold scores, and the
per-unit reductions, regime tables and paired summaries were recomputed by
an independent scalar implementation. Candidate fits were not retained, so
no independent refit of the per-fold candidates was performed for the
reported run. These numerical criteria certify the solved objective under
its specification, not a forecast risk ordering.

\subsection{Pooled slopes and sample splitting}

The pooled-slope comparator uses the within-group average of joint
OLS/WLS slopes in the current analysis coordinates as its target. It
penalizes squared deviation from that target, leaving the intercept
unpenalized. Zero penalty recovers individual OLS/WLS; infinite penalty
returns the pooled target. The target is rebuilt in every training prefix.
This is distinct from a one-factor automatic prior or a sign-only constraint.
The objective normalization and numerical grid remain those of the
implemented paper reference.

For the split control, the first gate sample contains one-based odd dates of
each training prefix and the first fit sample contains its even dates.
The gate half owns its transformations, learned partition and restrictions;
the fit half owns its centering/scaling and ungated penalty scale, using
the corresponding gate partition. Cross-fitting swaps the two halves and
averages the resulting coefficients and intercepts after recovering common
original-return units. It selects one common penalty fraction using the
averaged validation predictions. Each constituent fit is checked for
optimality and feasibility; their average is checked through its coefficient,
intercept and prediction identities. Each half has at least five observations,
with full design rank and the gate half's positive HC1 degrees of freedom.
The gate half's partition supplies that constituent's penalty groups. A
common selected fraction generally yields different numerical penalties in
the two fit halves. The average is a separate estimator and is not asserted
to satisfy either constituent's restrictions or stationarity equations.

For EW variants, recency weights are evaluated on the original date grid,
then subset and normalized within each half. For span $s>1$ they are
proportional to $(1-2/(s+1))^{T-1-i}$ at original zero-based index $i$;
subsetting does not restart that clock. Odd/even dates are an
experimental separation of observations; they do not establish independence
under serial dependence. The cross-error term of
Equation~\eqref{eq:supp-crossfit-loss} is retained. No clipped-WLS risk
theorem is asserted for these penalized HCGL controls.

\subsection{Separate backtest conventions}
\label{app:algorithm-application}

The backtest threshold control retains raw-unit EW estimation, its
weight-sum loss normalization, fixed penalty $10^{-5}$ and mixture
$\nu=0$. It changes the sign-guided threshold to two without penalty
selection or a group change. The monthly grids and mixture above do not
replace these frozen choices.

The seven original tuned backtest procedures use the fractions
\[\{0,10^{-4},0.001,0.003,0.01,0.03,0.1,0.3,1\}\]
of their family's
ungated zero-solution scale plus the literal $10^{-5}$ candidate. For $n$
training months and $h=\lfloor n/6\rfloor$, the three prefixes contain
$n-3h$, $n-2h$ and $n-h$ observations, each followed by $h$ validation
months. Transformations, groups and gates use only the prefix. The score
averages squared reconstruction residuals divided by the prefix response
standard deviations (divisor $n$), equally across assets, dates and folds.
Candidates within $10^{-12}$ of the minimum score are tied; the largest
mean fold-relative penalty wins, with its string representation breaking
any remaining tie. Every candidate must have three finite fold scores.
Selected procedures are refitted on the complete available history; no
true loading or future premium selects the penalty.
The eighth procedure uses the same three folds and reconstruction score
with the absolute pooled-slope penalty grid above. Each prefix estimates
its own cluster WLS target. Tied scores select the largest penalty,
including the exact pooled target at infinity.

The historical-premium control uses twelve times a recursive EW mean of
monthly factor log returns. This is an annualized log-premium proxy, not an
identity for an annual arithmetic expected return. It preserves the frozen
forecast convention and does not alter realized-return accounting. With
span $120$, a selected history of $n\leq120$ rows and
$d=1-2/121$, the first observation has weight $d^{n-1}$ and observation
$i\geq1$ has weight $(1-d)d^{n-1-i}$. These weights sum to one and
encode recursive initialization; they differ from normalizing a truncated
geometric regression-weight sequence. The last permitted source is the
previous month-end and availability is lagged by one month.

The five metals admit full signed residual alpha in the Balanced and Growth
mandates and are outside the Conservative investable universe; equity and
bond alpha is zero.
The matched-cutoff cancellation requires the same effective histories,
masks and weights for the factor and residual means. Equal EW spans alone
are insufficient. The main lagged-premium rule retains its actual premium
gap; the cancellation diagnostic does not redefine that experiment.

\subsection{Reference implementations and package support}

The paper's sign-guided and single-factor sign-guided gates, pooled-slope shrinkage and
split/cross-fit references have independent synthetic numerical checks. The
public interface in version 1.1.0 provides functions for the multi-factor gate
and pooled-slope shrinkage. Its estimator defaults to single-factor screening
and allows multi-factor screening. The replication inventory records the
software versions used for each experiment. The stand-alone single-factor sign-guided gate and the split/cross-fit
orchestration are in the paper's replication code.

Implementation checks address loss normalization, sign/zero mappings,
coordinate conversion, independently formulated objectives and future-data
isolation. They do not establish empirical rankings.

\section{Monte Carlo study: gate errors}\label{app:monthly-results}
Table~\ref{tab:s-gates} gives the sign and exclusion errors of the gates
by regime, and Section~\ref{app:comparators-gate} gives the losses. The
numerical review companion holds the losses of all 23 procedures by
condition, regime and sleeve, with their paired contrasts and the cross-fit
diagnostics.
\begin{table}[htbp]
\centering\small
\caption{Gate decisions in percent. Retention uses all asset-factor coordinates; wrong directions and false exclusions use truly active coordinates. These distinct denominators must not be read as a partition.}
\label{tab:s-gates}
\fitwidth{\begin{tabular}{llrrr}
\toprule
Regime & Gate & Retained & Wrong direction & False exclusion \\
\midrule
aligned, stable & HCGL single-factor sign-guided exclusion & 89.79 & 0.02 & 1.94 \\
aligned, stable & Sign-guided exclusion & 29.61 & 0.01 & 8.14 \\
aligned, stable & Sign-guided singleton & 19.87 & 0.14 & 42.67 \\
conflict, stable & HCGL single-factor sign-guided exclusion & 84.51 & 57.72 & 7.10 \\
conflict, stable & Sign-guided exclusion & 27.73 & 0.06 & 14.72 \\
conflict, stable & Sign-guided singleton & 21.63 & 0.22 & 36.24 \\
aligned, reversal & HCGL single-factor sign-guided exclusion & 79.98 & 95.40 & 4.52 \\
aligned, reversal & Sign-guided exclusion & 15.18 & 40.47 & 59.41 \\
aligned, reversal & Sign-guided singleton & 10.78 & 24.02 & 75.57 \\
conflict, reversal & HCGL single-factor sign-guided exclusion & 76.78 & 34.52 & 11.26 \\
conflict, reversal & Sign-guided exclusion & 19.81 & 55.95 & 43.89 \\
conflict, reversal & Sign-guided singleton & 15.25 & 39.39 & 60.19 \\
\bottomrule
\end{tabular}}
\end{table}
\FloatBarrier
\section{Backtest forecast controls: results}\label{app:application-results}
The original 58 scenarios include both fixed-penalty families, seven
tuned procedures, a fixed cooperative comparator, threshold two and
lagged historical premiums. The pooled-slope extension adds one tuned
procedure at the same 116 origins. All procedures share the portfolio
constraints, trading costs and twelve execution calendars.
Tables~\ref{tab:cma-performance} and~\ref{tab:s-fcgl-performance} report
fixed-penalty HCGL and FCGL with supplied premiums, both in the baseline
and with each ETF's PE loading fixed at zero. Table~\ref{tab:pe-zero-cagr}
gives paired differences, intervals and the ten-factor screen sensitivity.
The gate-component and separately tuned comparisons use the baseline factor set.
For common histories and effective EW weights, the gate changes the
forecast of ETF $k$ by
\[
\widehat\mu_{k,\mathrm{on}}-\widehat\mu_{k,\mathrm{off}}
=(\widehat{\bm\beta}_{k,\mathrm{on}}-\widehat{\bm\beta}_{k,\mathrm{off}})^\top
(\bm\pi-12\omega_k\bar{\bm f}_{\mathrm{EW}}),
\]
where $\omega_k$ is the admitted share of residual alpha, one for the five
metals ETFs and zero otherwise, and $\bar{\bm f}_{\mathrm{EW}}$ is the EW mean
of the monthly factor returns. Table~\ref{tab:s-alpha-channels} crosses the
beta and alpha switches.
\begin{table}[htbp]
\centering\small
\caption{HCGL with supplied premiums, the eleven-factor sign screen, a fixed penalty and each fit's own admitted alpha. Entries average twelve annual calendars net of trading costs. CAGR, volatility, benchmark alpha, realized TRE and two-way turnover are annual percentages. Sharpe uses cash-excess returns.}
\label{tab:cma-performance}
\fitwidth{\begin{tabular}{llrrrrrrr}
\toprule
Mandate & Gate & CAGR & Vol. & Sharpe & Alpha & Beta & TRE & Turnover \\
\midrule
\multicolumn{9}{l}{\textit{Baseline: PE loading admitted}} \\
Conservative & Off & 4.32 & 8.99 & 0.218 & 0.83 & 1.306 & 3.74 & 96.34 \\
Conservative & On & 5.12 & 9.15 & 0.300 & 1.59 & 1.323 & 3.95 & 101.04 \\
Balanced & Off & 10.18 & 12.59 & 0.624 & 1.22 & 1.148 & 3.61 & 96.88 \\
Balanced & On & 10.97 & 13.15 & 0.658 & 1.75 & 1.193 & 4.19 & 111.84 \\
Growth & Off & 13.11 & 14.60 & 0.739 & 1.41 & 1.036 & 3.24 & 92.70 \\
Growth & On & 14.01 & 15.12 & 0.771 & 2.00 & 1.069 & 3.76 & 105.50 \\
\addlinespace
\multicolumn{9}{l}{\textit{PE loading fixed at zero for every ETF}} \\
Conservative & Off & 3.74 & 9.20 & 0.154 & 0.23 & 1.359 & 3.68 & 97.65 \\
Conservative & On & 4.24 & 9.54 & 0.203 & 0.73 & 1.383 & 4.24 & 114.81 \\
Balanced & Off & 9.99 & 12.95 & 0.597 & 0.88 & 1.185 & 3.74 & 99.87 \\
Balanced & On & 10.27 & 13.51 & 0.596 & 0.99 & 1.224 & 4.53 & 121.48 \\
Growth & Off & 12.76 & 14.84 & 0.708 & 0.99 & 1.052 & 3.45 & 103.19 \\
Growth & On & 13.35 & 15.50 & 0.718 & 1.27 & 1.090 & 4.21 & 117.40 \\
\bottomrule
\end{tabular}}
\end{table}
\begin{table}[htbp]
\centering\small
\caption{FCGL with supplied premiums, the eleven-factor sign screen, a fixed penalty and each fit's own admitted alpha. Entries average twelve annual calendars net of trading costs. CAGR, volatility, benchmark alpha, realized TRE and two-way turnover are annual percentages. Sharpe uses cash-excess returns.}
\label{tab:s-fcgl-performance}
\fitwidth{\begin{tabular}{llrrrrrrr}
\toprule
Mandate & Gate & CAGR & Vol. & Sharpe & Alpha & Beta & TRE & Turnover \\
\midrule
\multicolumn{9}{l}{\textit{Baseline: PE loading admitted}} \\
Conservative & Off & 4.32 & 8.98 & 0.218 & 0.83 & 1.303 & 3.77 & 97.29 \\
Conservative & On & 5.11 & 9.18 & 0.298 & 1.58 & 1.326 & 4.00 & 102.86 \\
Balanced & Off & 10.29 & 12.60 & 0.632 & 1.32 & 1.149 & 3.62 & 99.19 \\
Balanced & On & 11.01 & 13.16 & 0.660 & 1.78 & 1.194 & 4.20 & 112.80 \\
Growth & Off & 13.18 & 14.61 & 0.742 & 1.46 & 1.038 & 3.23 & 93.01 \\
Growth & On & 14.05 & 15.15 & 0.772 & 2.01 & 1.071 & 3.76 & 106.68 \\
\addlinespace
\multicolumn{9}{l}{\textit{PE loading fixed at zero for every ETF}} \\
Conservative & Off & 3.71 & 9.18 & 0.151 & 0.21 & 1.357 & 3.66 & 98.81 \\
Conservative & On & 4.27 & 9.54 & 0.207 & 0.76 & 1.383 & 4.24 & 115.28 \\
Balanced & Off & 10.00 & 12.99 & 0.596 & 0.88 & 1.188 & 3.78 & 104.14 \\
Balanced & On & 10.32 & 13.50 & 0.600 & 1.04 & 1.222 & 4.53 & 122.18 \\
Growth & Off & 12.79 & 14.88 & 0.708 & 1.00 & 1.055 & 3.48 & 104.12 \\
Growth & On & 13.37 & 15.51 & 0.719 & 1.29 & 1.091 & 4.23 & 118.80 \\
\bottomrule
\end{tabular}}
\end{table}
\begin{table}[htbp]
\centering\small
\caption{FCGL fixed-penalty gate controls. Mean paired net-CAGR differences in percentage points; admitted alpha is held at the same-family ungated value. Pooling changes gate evidence while retaining penalty groups.}
\label{tab:s-fcgl-gates}
\fitwidth{\begin{tabular}{llrrrr}
\toprule
Evidence & Mandate & Signs only & Zeros only & Combined & Pooled--singleton \\
\midrule
Single-factor sign-guided & Conservative & -0.100 & +0.168 & +0.105 & +0.173 \\
Single-factor sign-guided & Balanced & +0.121 & +0.174 & +0.356 & +0.076 \\
Single-factor sign-guided & Growth & +0.240 & -0.039 & +0.372 & +0.045 \\
Sign-guided & Conservative & +0.098 & +0.455 & +0.785 & +0.872 \\
Sign-guided & Balanced & +0.201 & +0.700 & +0.927 & +0.801 \\
Sign-guided & Growth & +0.145 & +0.831 & +1.040 & +0.832 \\
\bottomrule
\end{tabular}}
\end{table}
\begin{table}[htbp]
\centering\scriptsize
\caption{Crossed beta/alpha attribution of net-CAGR changes in annual percentage points. Beta and alpha switches are evaluated through separately optimized portfolios; the interaction is retained. Conservative has no investable alpha channel.}
\label{tab:s-alpha-channels}
\fitwidth{\begin{tabular}{lllrrrrr}
\toprule
Family & Evidence & Mandate & $B\mid a_0$ & $a\mid B_0$ & $a\mid B_1$ & Interaction & Own total \\
\midrule
HCGL & Single-factor sign-guided & Balanced & +0.383 & -0.163 & -0.111 & +0.052 & +0.272 \\
HCGL & Single-factor sign-guided & Growth & +0.373 & -0.073 & -0.081 & -0.008 & +0.293 \\
HCGL & sign-guided & Balanced & +0.999 & -0.163 & -0.210 & -0.046 & +0.789 \\
HCGL & sign-guided & Growth & +1.081 & -0.110 & -0.183 & -0.073 & +0.898 \\
FCGL & Single-factor sign-guided & Balanced & +0.356 & -0.173 & -0.118 & +0.054 & +0.238 \\
FCGL & Single-factor sign-guided & Growth & +0.372 & -0.055 & -0.070 & -0.015 & +0.302 \\
FCGL & sign-guided & Balanced & +0.927 & -0.192 & -0.209 & -0.017 & +0.718 \\
FCGL & sign-guided & Growth & +1.040 & -0.136 & -0.177 & -0.041 & +0.863 \\
\bottomrule
\end{tabular}}
\end{table}
Table~\ref{tab:cma-tuned} gives the separately tuned procedures of
Section~\ref{sec:cma-tuned} of the article.
\begin{table}[htbp]
\centering\small
\caption{Annual portfolio performance at 3\% forecast TRE and 20 basis points per traded notional. Each cell gives mean net CAGR (percent), cash-excess Sharpe and annual two-way turnover (percent) across twelve annual calendars.}
\label{tab:cma-tuned}
\setlength{\tabcolsep}{3pt}
\fitwidth{\begin{tabular}{lccc}
\toprule
Procedure & Conservative & Balanced & Growth \\
\midrule
HCGL ungated & 4.24 / 0.209 / 96.87 & 10.05 / 0.615 / 95.31 & 13.01 / 0.732 / 91.49 \\
HCGL single-factor sign-guided exclusion & 4.35 / 0.219 / 94.46 & 10.44 / 0.635 / 91.94 & 13.43 / 0.748 / 96.87 \\
FCGL ungated & 4.43 / 0.229 / 92.86 & 10.35 / 0.627 / 93.11 & 13.51 / 0.752 / 87.54 \\
FCGL single-factor sign-guided exclusion & 4.43 / 0.228 / 92.16 & 10.40 / 0.628 / 93.30 & 13.47 / 0.744 / 94.86 \\
Cooperative Lasso & 4.47 / 0.232 / 92.92 & 10.43 / 0.631 / 95.53 & 13.45 / 0.746 / 88.13 \\
Pooled-slope shrinkage & 4.43 / 0.232 / 98.49 & 9.77 / 0.576 / 109.05 & 13.04 / 0.703 / 103.51 \\
Sign-guided release & 4.43 / 0.229 / 99.38 & 10.40 / 0.636 / 99.00 & 13.22 / 0.741 / 92.92 \\
Sign-guided exclusion & 5.08 / 0.296 / 100.29 & 10.95 / 0.657 / 111.55 & 14.00 / 0.771 / 104.67 \\
Benchmark & 3.39 / 0.135 / 4.05 & 8.18 / 0.546 / 5.86 & 11.31 / 0.658 / 3.13 \\
\bottomrule
\end{tabular}}
\end{table}
\FloatBarrier
\section{Economic and forecast diagnostics}\label{app:economic-results}
\begin{figure}[htbp]
\centering\includegraphics[width=\linewidth]{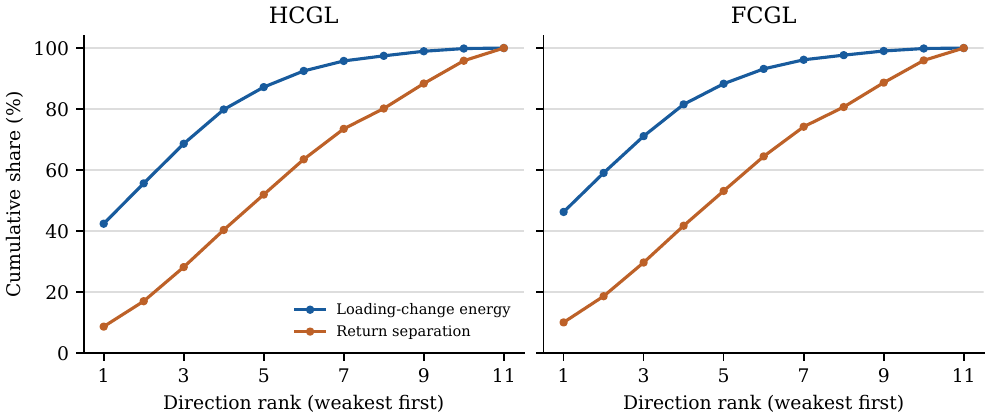}
\caption{The gate moves loadings disproportionately along the weakest factor direction, which carries little return separation: gate-on minus gate-off loading differences across the eleven eigenvectors of the factor correlation matrix, ranked from the smallest eigenvalue, HCGL at the fixed penalty. Loading-change energy is the squared projection of the loading differences on a direction, and return separation is that energy times the eigenvalue. The weakest direction holds 42.46\% of the loading-change energy and 8.74\% of the return separation for HCGL (46.32\% and 10.13\% for the second family). Shares are ratios of aggregate mean quantities, directions are ranked separately at each origin, and no cutoff is selected. Source: the spectral-diagnostics table of the replication outputs.}
\label{fig:loading-geometry}\end{figure}

Certainty equivalents use 105 monthly net cash-excess returns and sample
variance. Premium and alpha contrasts are paired within the same annual
calendar. The backtest is retrospective, and changes in realized
performance do not reveal true loading or expected-return error. Complete
signed beta/alpha forecast differences, four sleeve views and all eleven
factor ranks are in the replication outputs. The main text reports
adverse premium-rule and reconstruction outcomes alongside return gains.
Table~\ref{tab:cma-stability} and Figure~\ref{fig:loading-geometry} give the
baseline HCGL fixed-penalty stability diagnostics and the loading-change
spectrum discussed in Section~\ref{sec:cma-geometry} of the main text.
\begin{table}[htbp]
\centering\small
\caption{The sign-guided gate smooths loadings less than the single-factor sign-guided gate and reconstructs slightly worse: loading-step and standardized next-month reconstruction changes in percent relative to same-family ungated fits (positive values mean more variation or loss) and absolute premium-forecast changes in annual basis points, HCGL at the fixed penalty. The second penalty family is Table~\ref{tab:s-fcgl-ce-stability}.}
\label{tab:cma-stability}
\fitwidth{\begin{tabular}{lrrr}
\toprule
Gate & Loading steps & Reconstruction loss & Forecast change \\
\midrule
Single-factor sign-guided pooled release & -36.89 & -2.97 & 41.08 \\
Single-factor sign-guided pooled exclusion & -40.47 & +0.00 & 46.10 \\
Sign-guided pooled exclusion & +14.24 & +2.91 & 43.31 \\
\bottomrule
\end{tabular}}
\end{table}
\begin{table}[htbp]
\centering\small
\caption{Second penalty family (FCGL): certainty-equivalent differences, sign-guided pooling minus ungated with own alpha, in annual percentage points with supplied premiums, and fixed-penalty stability diagnostics in percent relative to the ungated FCGL fit (positive values mean more variation or loss) with absolute premium-forecast changes in annual basis points. The HCGL rows are Tables~\ref{tab:s-fresh-ce} and \ref{tab:cma-stability}.}
\label{tab:s-fcgl-ce-stability}
\fitwidth{\begin{tabular}{lrrr}
\toprule
Mandate & $\gamma=2$ & $\gamma=5$ & $\gamma=10$ \\
\midrule
Conservative & +0.733 & +0.678 & +0.586 \\
Balanced & +0.580 & +0.360 & -0.007 \\
Growth & +0.684 & +0.441 & +0.034 \\
\midrule
Gate & Loading steps & Reconstruction loss & Forecast change \\
\midrule
Single-factor sign-guided pooled release & -38.94 & -4.54 & 45.10 \\
Single-factor sign-guided pooled exclusion & -42.16 & -1.71 & 49.74 \\
Sign-guided pooled exclusion & +15.62 & +1.41 & 44.41 \\
\bottomrule
\end{tabular}}
\end{table}
\begin{table}[htbp]
\centering\small
\caption{The gate's certainty-equivalent gain shrinks with risk aversion in both penalty families: annual certainty-equivalent differences, sign-guided pooling minus ungated with own alpha, in percentage points with supplied premiums. CE is $12\bar r^e-6\gamma s^2(r^e)$ on 105 net monthly cash-excess returns. Section~\ref{sec:cma-controls} of the main text summarizes the HCGL rows.}
\label{tab:s-fresh-ce}
\fitwidth{\begin{tabular}{llrrr}
\toprule
Family & Mandate & $\gamma=2$ & $\gamma=5$ & $\gamma=10$ \\
\midrule
HCGL & Conservative & +0.746 & +0.700 & +0.624 \\
HCGL & Balanced & +0.646 & +0.427 & +0.063 \\
HCGL & Growth & +0.717 & +0.478 & +0.078 \\
FCGL & Conservative & +0.733 & +0.678 & +0.586 \\
FCGL & Balanced & +0.580 & +0.360 & -0.007 \\
FCGL & Growth & +0.684 & +0.441 & +0.034 \\
\bottomrule
\end{tabular}}
\end{table}
\begin{table}[htbp]
\centering\scriptsize
\caption{HCGL threshold and premium controls. Mean net return and CE differences are annual percentage points; turnover is percentage points per year. Calendar ranges measure scheduling sensitivity, not independent confidence intervals. In the lower panel, Positive/12 counts the calendars with a positive difference, and the last column gives the pointwise 95\% stationary-bootstrap interval with the Newey--West $t$-statistic in parentheses.}
\label{tab:s-fresh-controls}\label{tab:cma-controls}
\fitwidth{\begin{tabular}{llrlrr}
\toprule
Mandate & Contrast & Return & Calendar range & CE, 5 & Turnover \\
\midrule
Conservative & Threshold 2--1, fixed alpha & -0.118 & [-1.092, 0.715] & -0.176 & +12.19 \\
Conservative & Threshold 2--1, own alpha & -0.118 & [-1.092, 0.715] & -0.176 & +12.19 \\
Conservative & Historical premium, on--off & -0.263 & [-1.073, 0.550] & -0.336 & +7.01 \\
Balanced & Threshold 2--1, fixed alpha & +0.385 & [-0.710, 1.293] & +0.353 & +6.14 \\
Balanced & Threshold 2--1, own alpha & -0.424 & [-1.317, 0.140] & -0.529 & +7.08 \\
Balanced & Historical premium, on--off & -0.095 & [-1.387, 0.805] & -0.184 & +21.63 \\
Growth & Threshold 2--1, fixed alpha & +0.393 & [-0.689, 1.209] & +0.249 & +6.03 \\
Growth & Threshold 2--1, own alpha & -0.427 & [-1.723, 0.656] & -0.719 & +4.12 \\
Growth & Historical premium, on--off & -0.128 & [-1.530, 0.748] & -0.223 & +23.42 \\
\midrule
\multicolumn{6}{l}{\textit{Fixed-penalty sign-guided minus cooperative Lasso, own alpha}} \\
Mandate & Premium & Return & Calendar range & Positive/12 & 95\% interval ($t_{\rm NW}$) \\
\midrule
Conservative & Supplied & $+0.751$ & $[+0.345,+1.330]$ & 12/12 & $[+0.119,+1.415]$ $(+2.27)$ \\
Conservative & Trailing mean & $-0.183$ & $[-0.960,+0.582]$ & 5/12 & $[-0.597,+0.257]$ $(-0.69)$ \\
Balanced & Supplied & $+0.700$ & $[-0.124,+1.134]$ & 11/12 & $[-0.192,+1.618]$ $(+1.73)$ \\
Balanced & Trailing mean & $-0.046$ & $[-1.145,+0.716]$ & 6/12 & $[-0.674,+0.651]$ $(-0.08)$ \\
Growth & Supplied & $+0.831$ & $[-0.251,+1.611]$ & 11/12 & $[-0.151,+1.796]$ $(+1.91)$ \\
Growth & Trailing mean & $-0.094$ & $[-1.433,+0.751]$ & 6/12 & $[-0.695,+0.525]$ $(-0.22)$ \\
\bottomrule
\end{tabular}}
\end{table}
\FloatBarrier

\paragraph{Sampling inference for the backtest contrasts.}
At the fixed penalty, the net-CAGR difference between the gate and
cooperative Lasso is $+0.75$, $+0.70$ and $+0.83$ points with supplied
premiums and $-0.18$, $-0.05$ and $-0.09$ points with trailing-mean
premiums for Conservative, Balanced and Growth
(Table~\ref{tab:s-fresh-controls}). The Conservative interval with supplied
premiums excludes zero, and the other five intervals contain zero.
Table~\ref{tab:s-paired-inference} reports eight baseline contrasts for each
mandate. The point estimate is the mean of twelve calendar-specific
net-CAGR differences. We resample the same 105 months jointly across
calendars and procedures in each of 10,000 stationary-bootstrap draws
(mean block length six months, seed 20261110). The interval takes the
2.5th and 97.5th percentiles. It is pointwise and conditions on the
realized strategy paths. The reported CAGR uses elapsed calendar time;
annualizing by $12/105$ in the bootstrap changes every contrast by
less than 0.0004 percentage points. The Newey--West statistic tests the
mean calendar-averaged monthly arithmetic return difference (six lags).
Tracking error is its sample standard deviation times $\sqrt{12}$.

\begin{table}[htbp]
\centering\small
\caption{Paired net-CAGR contrasts for the twelve annual calendars. Differences, interval limits and on-minus-off tracking errors are annual percentage points. Own-alpha rows use the fixed penalty. The trailing-mean row changes the premium rule. Other rows compare separately tuned procedures with supplied premiums.}
\label{tab:s-paired-inference}
\setlength{\tabcolsep}{3pt}
\fitwidth{\begin{tabular}{@{}lrrrr@{}}
\toprule
Contrast & CAGR diff. & 95\% interval & HAC $t$ & Tracking error \\
\midrule
\multicolumn{5}{l}{\textit{Conservative}} \\
Own alpha, sign-guided minus ungated HCGL & $+0.795$ & $[0.126,\,1.508]$ & $2.29$ & 0.998 \\
Own alpha, single-factor sign-guided minus ungated HCGL & $+0.015$ & $[-0.660,\,0.662]$ & $0.09$ & 1.018 \\
Sign-guided minus ungated HCGL & $+0.848$ & $[0.215,\,1.528]$ & $2.54$ & 0.954 \\
Sign-guided minus ungated FCGL & $+0.652$ & $[0.080,\,1.271]$ & $2.16$ & 0.852 \\
Sign-guided minus cooperative & $+0.611$ & $[0.064,\,1.201]$ & $2.08$ & 0.856 \\
Sign-guided minus pooled-slope shrinkage & $+0.651$ & $[-0.332,\,1.616]$ & $1.39$ & 1.523 \\
Pooled-slope shrinkage minus ungated HCGL & $+0.197$ & $[-0.357,\,0.848]$ & $0.63$ & 1.129 \\
Trailing mean, gate on minus off & $-0.263$ & $[-0.665,\,0.152]$ & $-1.05$ & 0.812 \\
\midrule
\multicolumn{5}{l}{\textit{Balanced}} \\
Own alpha, sign-guided minus ungated HCGL & $+0.789$ & $[-0.154,\,1.781]$ & $1.81$ & 1.407 \\
Own alpha, single-factor sign-guided minus ungated HCGL & $+0.272$ & $[-0.638,\,1.154]$ & $0.67$ & 1.037 \\
Sign-guided minus ungated HCGL & $+0.902$ & $[-0.022,\,1.875]$ & $2.11$ & 1.392 \\
Sign-guided minus ungated FCGL & $+0.594$ & $[-0.058,\,1.255]$ & $1.94$ & 0.979 \\
Sign-guided minus cooperative & $+0.517$ & $[-0.100,\,1.144]$ & $1.76$ & 0.934 \\
Sign-guided minus pooled-slope shrinkage & $+1.177$ & $[-0.025,\,2.393]$ & $1.87$ & 1.643 \\
Pooled-slope shrinkage minus ungated HCGL & $-0.275$ & $[-1.208,\,0.828]$ & $-0.37$ & 1.803 \\
Trailing mean, gate on minus off & $-0.095$ & $[-0.745,\,0.620]$ & $-0.21$ & 1.055 \\
\midrule
\multicolumn{5}{l}{\textit{Growth}} \\
Own alpha, sign-guided minus ungated HCGL & $+0.898$ & $[-0.135,\,1.934]$ & $1.95$ & 1.546 \\
Own alpha, single-factor sign-guided minus ungated HCGL & $+0.293$ & $[-0.626,\,1.222]$ & $0.73$ & 1.216 \\
Sign-guided minus ungated HCGL & $+0.989$ & $[-0.020,\,2.001]$ & $2.15$ & 1.512 \\
Sign-guided minus ungated FCGL & $+0.489$ & $[-0.175,\,1.168]$ & $1.51$ & 0.947 \\
Sign-guided minus cooperative & $+0.551$ & $[-0.057,\,1.182]$ & $1.76$ & 0.902 \\
Sign-guided minus pooled-slope shrinkage & $+0.966$ & $[-0.273,\,2.157]$ & $1.33$ & 1.885 \\
Pooled-slope shrinkage minus ungated HCGL & $+0.023$ & $[-1.367,\,1.540]$ & $0.20$ & 2.347 \\
Trailing mean, gate on minus off & $-0.128$ & $[-0.738,\,0.499]$ & $-0.31$ & 1.005 \\
\bottomrule
\end{tabular}}
\end{table}

\paragraph{Pooled-slope shrinkage and rebalance timing.}
At 115 of 116 decisions (99.14\%), validation selected zero shrinkage.
On 31 March 2024 it selected $10^{-4}$, the smallest positive penalty.
No origin selected the exact pooled target or exhausted the upper grid.
Each decision supplies the same loadings to all three mandates.
Sign guidance raised both mean return and mean cash-excess Sharpe in
every mandate, with 1.16 to 2.50 points more annual turnover.
Table~\ref{tab:s-shrink-calendars} gives the paired calendar ranges and
counts. Shrinkage's mean return was below cooperative Lasso's in all
three mandates. Its mean return relative to ungated HCGL changed sign
across mandates, and all three bootstrap intervals included zero.

\begin{table}[htbp]
\centering\small
\caption{Tuned pooled-slope shrinkage minus each comparator. Cells give the mean annual percentage-point difference, its range across twelve annual calendars and the count of strictly positive differences. Positive turnover means more trading. CE is the cash-excess certainty equivalent at risk aversion five.}
\label{tab:s-shrink-calendars}
\setlength{\tabcolsep}{3pt}
\begin{tabular}{@{}lccc@{}}
\toprule
Comparator & Conservative & Balanced & Growth \\
\midrule
\multicolumn{4}{l}{\textit{Net CAGR}} \\
Ungated HCGL & $+0.20\;[-0.54,\,0.62]$, 11/12 & $-0.27\;[-1.24,\,0.25]$, 5/12 & $+0.02\;[-1.01,\,0.69]$, 8/12 \\
Sign-guided Lasso & $-0.65\;[-1.46,\,0.16]$, 1/12 & $-1.18\;[-2.25,\,-0.43]$, 0/12 & $-0.97\;[-2.03,\,-0.01]$, 0/12 \\
Cooperative Lasso & $-0.04\;[-0.89,\,0.66]$, 5/12 & $-0.66\;[-1.80,\,0.16]$, 1/12 & $-0.41\;[-1.25,\,0.28]$, 2/12 \\
\midrule
\multicolumn{4}{l}{\textit{Annual two-way turnover}} \\
Ungated HCGL & $+1.62\;[-12.42,\,15.10]$, 7/12 & $+13.74\;[5.21,\,25.00]$, 12/12 & $+12.02\;[1.83,\,27.09]$, 12/12 \\
Sign-guided Lasso & $-1.81\;[-9.91,\,10.20]$, 5/12 & $-2.50\;[-13.99,\,6.38]$, 4/12 & $-1.16\;[-9.80,\,4.62]$, 5/12 \\
Cooperative Lasso & $+5.57\;[-0.67,\,15.26]$, 11/12 & $+13.52\;[4.97,\,23.87]$, 12/12 & $+15.38\;[5.99,\,26.38]$, 12/12 \\
\midrule
\multicolumn{4}{l}{\textit{CE at $\gamma=5$}} \\
Ungated HCGL & $+0.23\;[-0.40,\,0.73]$, 11/12 & $-0.53\;[-1.39,\,-0.06]$, 0/12 & $-0.47\;[-1.42,\,0.27]$, 1/12 \\
Sign-guided Lasso & $-0.52\;[-1.27,\,0.25]$, 1/12 & $-1.05\;[-2.06,\,-0.30]$, 0/12 & $-1.04\;[-2.11,\,-0.16]$, 0/12 \\
Cooperative Lasso & $+0.07\;[-0.61,\,0.76]$, 6/12 & $-0.73\;[-1.77,\,0.04]$, 1/12 & $-0.67\;[-1.43,\,0.04]$, 1/12 \\
\bottomrule
\end{tabular}
\end{table}
\FloatBarrier
\section{Clustering conventions}\label{app:clustering-conventions}

The partition is either supplied as part of the study or estimated from
training responses. For the chord-distance Ward construction,
$D_{kk'}=\sqrt{2(1-C_{kk'})}$ with
$\bm C=\operatorname{corr}(\bm Y)$ is Euclidean on a common observation grid.
The Monte Carlo study applies Ward linkage to these distances and cuts
the tree at 0.6 of the final merge height. The backtest applies Ward
linkage to $1-C_{kk'}$, with $\bm C$ the EW correlation with span 120 of
recursively demeaned returns, and cuts at 0.6 of the largest pairwise
distance. This second rule is the default distance and the cut convention
of the \texttt{factorlasso} package. On the 60 calibration months the first
rule gives two groups and the second eight
(Section~\ref{app:heterogeneous}). Corollary~S1 of
Section~\ref{app:marginal-theory} states sufficient population separation and
cut-margin conditions for the chord-distance construction. It does not infer coherent
loading signs from observed correlations.

Arbitrary pairwise-missing correlations need not define a Euclidean
configuration. Squared-distance and chord-distance Ward conventions, different
cut normalizations, and software defaults are not interchangeable.
Reproduction requires the clustering convention specified for each study.
All-singleton and full-pooling controls must be constructed explicitly;
they cannot be inferred by changing a cut normalization.

\section{Supplementary design and comparator summaries}
\subsection{Estimation settings}
\begin{table}[htbp]
\centering\small
\caption{The backtest gates more leniently than the Monte Carlo study, in raw units with a pure group penalty. Estimation settings of the two studies. All transformations and gate estimates use training observations only.}
\label{tab:study-settings}
\begin{tabular}{lp{0.31\linewidth}p{0.37\linewidth}}
\toprule
Setting & Monte Carlo study & Rolling backtest \\
\midrule
Coordinates & Training-standardized & Raw return units \\
Preprocessing & Weighted centering and scaling & Recursive EW demeaning \\
Date weights & Equal in primary arms & EW span 120 \\
Group/L1 mixing & $\nu=0.5$ & $\nu=0$ \\
Gate threshold & $\tau=2$ & $\tau=1$ \\
Ward distance & Chord, $\sqrt{2(1-C_{kk'})}$ & $1-C_{kk'}$, EW correlation \\
Cut at 0.6 of & Final merge height & Largest pairwise distance \\
Penalty choice & Chronological validation & Chronological validation, with separate fixed-penalty controls \\
\bottomrule
\end{tabular}
\end{table}
\FloatBarrier
\subsection{Comparators against ungated HCGL}
\begin{table}[htbp]
\centering\small
\caption{The sign-guided gate improves both stable regimes and the single-factor sign-guided gate fails where the two targets conflict: percentage reduction in mean loss relative to separately tuned ungated HCGL, all 247 assets. Positive values improve the loss. Each regime averages its four conditions within each of 200 paired seeds. Table~\ref{tab:comparators} of the article reports the same losses as ratios to the sign-guided Lasso, and Section~\ref{app:comparators-gate} quotes the full-mean column.}
\label{tab:s-comparators-hcgl}
\fitwidth{\begin{tabular}{llrrr}
\toprule
Regime & Procedure & Component & Expected return & Full mean \\
\midrule
aligned, stable & HCGL single-factor sign-guided exclusion & +16.82 & +29.94 & +2.04 \\
aligned, stable & Sign-guided exclusion & +53.88 & +28.81 & +4.34 \\
aligned, stable & Ridge & -2.97 & +18.59 & -0.57 \\
aligned, stable & Cooperative Lasso & +64.88 & +22.76 & +4.57 \\
aligned, stable & Reduced rank (added) & +40.85 & +46.28 & +4.73 \\
conflict, stable & HCGL single-factor sign-guided exclusion & -161.86 & -161.05 & -3.99 \\
conflict, stable & Sign-guided exclusion & +77.25 & +67.36 & +10.92 \\
conflict, stable & Ridge & +3.17 & +2.14 & -0.64 \\
conflict, stable & Cooperative Lasso & +44.49 & +41.99 & +7.97 \\
conflict, stable & Reduced rank (added) & +52.24 & +45.75 & +11.86 \\
aligned, reversal & HCGL single-factor sign-guided exclusion & +0.07 & -0.08 & +0.01 \\
aligned, reversal & Sign-guided exclusion & +8.46 & +25.59 & -2.69 \\
aligned, reversal & Ridge & +3.37 & +2.99 & +0.70 \\
aligned, reversal & Cooperative Lasso & -13.00 & +5.40 & -0.19 \\
aligned, reversal & Reduced rank (added) & +23.66 & +37.94 & -2.01 \\
conflict, reversal & HCGL single-factor sign-guided exclusion & +0.07 & +0.92 & -0.37 \\
conflict, reversal & Sign-guided exclusion & -12.01 & +29.43 & -1.93 \\
conflict, reversal & Ridge & +2.13 & +8.84 & +1.06 \\
conflict, reversal & Cooperative Lasso & -20.79 & +11.37 & -1.02 \\
conflict, reversal & Reduced rank (added) & +0.50 & +55.28 & -5.13 \\
\bottomrule
\end{tabular}}
\end{table}
Reduced-rank regression \citep{Izenman:1975} was added after the
23-procedure study. Three chronological folds select a rank from zero to
eleven separately in each dataset. The selected rank is zero in 1,562 of
the 1,600 reversal datasets and one to three in every stable dataset.
Relative to sign-guided exclusion it lowers both losses under reversal and
the expected-return loss in the aligned stable regime. In the conflicting
stable regime its two losses are 2.10 and 1.66 times the gate's
(Table~\ref{tab:s-comparators-gate}).

The full mean loss adds the estimated intercept and its signed cross term.
The intercept-error contribution is 8 to 13 times the beta-premium error
for ungated HCGL and 17 to 21 times for the gate in this calibration.
Forecasts for the five metals ETFs of the backtest also depend on residual
alpha and its cross term.
\FloatBarrier
\subsection{Comparators against sign-guided exclusion}
\begin{table}[htbp]
\centering\small
\caption{Extension procedures relative to sign-guided exclusion at threshold two. Percentage reduction in component and expected-return MSE; each procedure is tuned separately. These are comparisons with the sign-guided gate, not with ungated HCGL.}
\label{tab:sim-controls}
\fitwidth{\begin{tabular}{llrr}
\toprule
Regime & Procedure & Component & Expected return \\
\midrule
aligned, stable & Pooled-slope shrinkage & +22.10 & -6.28 \\
aligned, stable & Sign-guided split & -105.90 & -112.04 \\
aligned, stable & Sign-guided cross-fit & -39.44 & -18.88 \\
aligned, stable & Sign-guided singleton & -387.38 & -776.69 \\
conflict, stable & Pooled-slope shrinkage & -21.60 & +31.14 \\
conflict, stable & Sign-guided split & -82.15 & -70.05 \\
conflict, stable & Sign-guided cross-fit & +0.64 & +5.24 \\
conflict, stable & Sign-guided singleton & -218.04 & -175.21 \\
aligned, reversal & Pooled-slope shrinkage & -464.57 & -332.36 \\
aligned, reversal & Sign-guided split & +6.16 & +7.57 \\
aligned, reversal & Sign-guided cross-fit & +4.61 & +4.76 \\
aligned, reversal & Sign-guided singleton & +7.84 & +7.54 \\
conflict, reversal & Pooled-slope shrinkage & -391.42 & -241.51 \\
conflict, reversal & Sign-guided split & +2.11 & +4.48 \\
conflict, reversal & Sign-guided cross-fit & +3.26 & +7.20 \\
conflict, reversal & Sign-guided singleton & +4.12 & +9.48 \\
\bottomrule
\end{tabular}}
\end{table}
\FloatBarrier
\subsection{Losses relative to the sign-guided Lasso in the four regimes}\label{app:comparators-gate}
Table~\ref{tab:s-comparators-gate} extends Table~\ref{tab:comparators} of
the article to the reversal regimes, reduced-rank regression and zero
loadings. The 23 procedures are OLS, ridge, Lasso, cooperative Lasso,
UniLasso, HCGL/FCGL with no gate or single-factor sign-guided release,
exclusion and soft signs, HCGL sign-guided release/exclusion, pooled-slope
shrinkage, split/cross-fit, thresholds 1, 1.5 and 2.5, singleton exclusion
and a penalty-matched singleton gate.

In the aligned conditions the direction is the leading eigenvector of the
three active factors' correlation, so single-factor and multi-factor signs
agree. In the conflicting conditions the loadings on the most correlated
active pair are $1$ and $-2/r$, with $r$ their correlation, so the
single-factor slope on the first factor has the opposite sign to its
loading by Equation~\eqref{eq:marginal-target} of the article. The pair
correlations are 0.88 and 0.95, so this configuration is extreme by
construction. In the reversal stress the common scale moves from one to
minus one half over the second half of training, so every loading in the
universe changes sign together, and the terminal loading generates 512
held-out observations. The terminal loadings have the opposite sign to
their initial values. The multi-factor gate assigns the correct sign to
only 0.12\% and 0.16\% of true active coefficients in the aligned and
conflicting regimes (Table~\ref{tab:s-gates}). Setting all loadings to zero
lowers component loss by 26\% and 17\%, and expected-return loss by 24\%
and 43\%, relative to the sign-guided Lasso.

Across the eight stable conditions the sign-guided Lasso lowers the
component loss of ungated HCGL by 5.2\% to 80.4\%. The expected-return loss
falls by 6.8\% to 69.3\%. Both ranges use unrounded means. The smallest
component gain is in the 60-month, weak-signal aligned condition, and its
paired interval includes zero.
Tables~\ref{tab:s-stage1-component} and \ref{tab:s-stage1-expected} give
all 16 conditions, and Section~\ref{app:cell-losses} the fitted slopes.
Under a rule that admits every estimated intercept, the stable-regime gains
of the sign-guided Lasso over ungated HCGL fall to 4.34\% and 10.92\%
(Table~\ref{tab:s-comparators-hcgl}). The backtest admits residual alpha
for the five metals ETFs only, so the beta-premium loss is the relevant one
for the other 242 assets.

In the fixed-income sleeve, 57 of the 247 assets, the gate's component and
expected-return losses are 17.65\% and 106.52\% above ungated HCGL in the
aligned stable regime (numerical review companion). Exclusion sets the small true rates loading of bond
ETFs to zero where shrinkage keeps it. With common signs inside each
sleeve, screening each asset separately raises component loss by 387\% and
218\% over the pooled gate in the aligned and conflicting stable regimes
(Table~\ref{tab:sim-controls}). Matching the singleton to the pooled
penalty preserves this ordering. Shrinking magnitudes toward the group
slope lowers component loss by 22\% in the aligned regime. In the
conflicting regime it raises component loss by 22\% but lowers
expected-return loss by 31\%.
\begin{table}[htbp]
\centering\small
\caption{Mean loss relative to the sign-guided Lasso over 247 assets. AS and CS denote aligned and conflicting stable loadings, AR and CR their synchronized reversals. Each regime averages four conditions within each of 200 paired seeds. The zero forecast sets all loadings to zero. Bold marks a negative comparator-minus-gate difference whose pointwise 95\% interval excludes zero. A dagger marks an interval spanning zero. Reduced-rank regression \citep{Izenman:1975} was added after the study and selects rank zero in 1,562 of the 1,600 reversal datasets. The last row gives the gate's absolute loss in units of $10^{-4}$. The numerical review companion holds the paired limits of the 23 procedures.}
\label{tab:s-comparators-gate}
\fitwidth{\begin{tabular}{lrrrrrrrr}
\toprule
 & \multicolumn{4}{c}{Component loss} & \multicolumn{4}{c}{Expected-return loss} \\
\cmidrule(lr){2-5}\cmidrule(lr){6-9}
Procedure & AS & CS & AR & CR & AS & CS & AR & CR \\
\midrule
OLS & 7.32 & 3.91 & 7.25 & 4.85 & 2.14 & 2.71 & 4.02 & 3.34 \\
Ridge & 2.23 & 4.26 & 1.06 & \textbf{0.87} & 1.14 & 3.00 & 1.30 & 1.29 \\
Lasso & 2.30 & 3.88 & 1.25 & 1.07 & 1.69 & 2.73 & 1.27 & 1.30 \\
UniLasso & 2.33 & 10.89 & 1.17 & 1.06 & 1.37 & 5.98 & 1.17 & 1.19 \\
Cooperative Lasso & \textbf{0.76} & 2.44 & 1.23 & 1.08 & 1.08 & 1.78 & 1.27 & 1.26 \\
HCGL ungated & 2.17 & 4.39 & 1.09 & \textbf{0.89} & 1.40 & 3.06 & 1.34 & 1.42 \\
FCGL ungated & 1.05 & 3.11 & 1.22 & 1.07 & 1.38 & 2.21 & 1.26 & 1.23 \\
Single-factor sign-guided Lasso & 1.80 & 11.51 & 1.09 & \textbf{0.89} & 0.98$^{\dagger}$ & 8.00 & 1.35 & 1.40 \\
Pooled-slope shrinkage & \textbf{0.78} & 1.22 & 5.65 & 4.91 & 1.06$^{\dagger}$ & \textbf{0.69} & 4.32 & 3.42 \\
Reduced-rank regression & 1.28 & 2.10 & \textbf{0.83} & \textbf{0.89} & \textbf{0.75} & 1.66 & \textbf{0.83} & \textbf{0.63} \\
Zero loadings & 9.00 & 23.33 & \textbf{0.74} & \textbf{0.83} & 66.53 & 22.70 & \textbf{0.76} & \textbf{0.57} \\
\midrule
Sign-guided Lasso, loss $\times10^{4}$ & 1.287 & 2.410 & 3.898 & 16.904 & 0.504 & 0.398 & 11.069 & 3.984 \\
\bottomrule
\end{tabular}}
\end{table}
\FloatBarrier
\subsection{Cell-level losses against ungated HCGL and zero loadings}\label{app:cell-losses}
Let $\beta_{kj}^{*}$ be the terminal loading on factor $j$ for asset $k$
and $\pi_j$ its annual premium. The zero-loading forecast has component
loss $N^{-1}\sum_{k,j}(\beta_{kj}^{*}\pi_j)^2$ and loading-implied
expected-return loss $N^{-1}\sum_k(\sum_j\beta_{kj}^{*}\pi_j)^2$.
These values are fixed within a simulation cell. We pair them with each
seed's fitted losses, so that the uncertainty in a zero-minus-gate
contrast comes entirely from the fitted gate. The best fitted mean is a
descriptive minimum across all 23 records. This reference was added after
inspection of the original simulations.

In the 60-month weak aligned stable cell, cooperative Lasso and ungated FCGL
have 45.6\% and 22.3\% lower component loss than the gate.
Across the eight stable cells, projecting the mean fitted loading vector
onto the true vector over active coordinates gives a slope of 0.81--0.99
for the gate and 0.34--0.92 for ungated HCGL. The projection describes
attenuation of fitted magnitudes over the active coordinates.
Separately tuned sign-guided release lowers the component loss of ungated
HCGL by 2.08\% in the aligned stable regime and by 4.76\% in the
conflicting stable regime. The paired 95\% limits of the two differences are
$[-0.081,-0.035]$ and $[-0.635,-0.372]$ in units of $10^{-4}$.
\begin{table}[htbp]
\centering\small
\caption{Factor-premium component MSE by simulation cell. Entries are in units of $10^{-4}$. G is sign-guided HCGL, U is ungated HCGL, Z sets all loadings to zero, and Best is the lowest mean among the 23 fitted records. Brackets give pointwise paired 95\% Monte Carlo limits over 200 seeds. AS and CS denote aligned and conflicting stable loadings, AR and CR their synchronized reversals.}
\label{tab:s-stage1-component}
\fitwidth{\begin{tabular}{lrlrrrrrr}
\toprule
Regime & Months & Signal & G & U & Z & Best & G$-$U [95\% limits] & Z$-$G [95\% limits] \\
\midrule
AS & 60 & Weak & 1.67 & 1.76 & 4.63 & 0.91 & -0.09 [-0.23, 0.04] & 2.96 [2.83, 3.10] \\
AS & 60 & Strong & 1.68 & 4.57 & 18.53 & 1.16 & -2.89 [-3.04, -2.75] & 16.86 [16.74, 16.97] \\
AS & 120 & Weak & 0.79 & 1.44 & 4.63 & 0.55 & -0.65 [-0.73, -0.57] & 3.84 [3.76, 3.92] \\
AS & 120 & Strong & 1.01 & 3.38 & 18.53 & 0.66 & -2.38 [-2.48, -2.28] & 17.53 [17.45, 17.61] \\
\addlinespace
CS & 60 & Weak & 2.88 & 14.71 & 22.49 & 2.67 & -11.83 [-12.42, -11.24] & 19.61 [19.40, 19.81] \\
CS & 60 & Strong & 3.51 & 15.49 & 89.95 & 2.91 & -11.99 [-12.93, -11.04] & 86.44 [86.17, 86.71] \\
CS & 120 & Weak & 1.56 & 6.08 & 22.49 & 1.35 & -4.52 [-4.84, -4.20] & 20.93 [20.81, 21.05] \\
CS & 120 & Strong & 1.69 & 6.08 & 89.95 & 1.57 & -4.39 [-4.70, -4.07] & 88.26 [88.13, 88.38] \\
\addlinespace
AR & 60 & Weak & 1.60 & 1.60 & 1.16 & 1.35 & -0.00034 [-0.13, 0.13] & -0.44 [-0.58, -0.30] \\
AR & 60 & Strong & 5.87 & 6.83 & 4.63 & 5.41 & -0.96 [-1.28, -0.65] & -1.24 [-1.44, -1.03] \\
AR & 120 & Weak & 1.44 & 1.60 & 1.16 & 1.32 & -0.16 [-0.24, -0.09] & -0.28 [-0.36, -0.21] \\
AR & 120 & Strong & 6.69 & 7.00 & 4.63 & 5.56 & -0.31 [-0.57, -0.05] & -2.05 [-2.26, -1.84] \\
\addlinespace
CR & 60 & Weak & 6.85 & 5.97 & 5.62 & 5.92 & 0.89 [0.62, 1.15] & -1.23 [-1.53, -0.94] \\
CR & 60 & Strong & 27.57 & 24.20 & 22.49 & 23.64 & 3.36 [2.42, 4.31] & -5.08 [-6.15, -4.01] \\
CR & 120 & Weak & 6.63 & 5.95 & 5.62 & 5.90 & 0.67 [0.46, 0.88] & -1.00 [-1.23, -0.78] \\
CR & 120 & Strong & 26.57 & 24.24 & 22.49 & 23.62 & 2.33 [1.80, 2.85] & -4.08 [-4.64, -3.52] \\
\bottomrule
\end{tabular}}
\end{table}
\begin{table}[htbp]
\centering\small
\caption{Loading-implied expected-return MSE by simulation cell. Entries are in units of $10^{-4}$. G is sign-guided HCGL, U is ungated HCGL, Z sets all loadings to zero, and Best is the lowest mean among the 23 fitted records. Brackets give pointwise paired 95\% Monte Carlo limits over 200 seeds. AS and CS denote aligned and conflicting stable loadings, AR and CR their synchronized reversals.}
\label{tab:s-stage1-expected}
\fitwidth{\begin{tabular}{lrlrrrrrr}
\toprule
Regime & Months & Signal & G & U & Z & Best & G$-$U [95\% limits] & Z$-$G [95\% limits] \\
\midrule
AS & 60 & Weak & 0.70 & 1.05 & 13.43 & 0.54 & -0.35 [-0.42, -0.29] & 12.72 [12.66, 12.79] \\
AS & 60 & Strong & 0.65 & 0.93 & 53.70 & 0.63 & -0.28 [-0.37, -0.19] & 53.06 [53.02, 53.10] \\
AS & 120 & Weak & 0.32 & 0.48 & 13.43 & 0.32 & -0.16 [-0.20, -0.11] & 13.10 [13.07, 13.13] \\
AS & 120 & Strong & 0.35 & 0.37 & 53.70 & 0.33 & -0.03 [-0.05, -0.004] & 53.36 [53.33, 53.38] \\
\addlinespace
CS & 60 & Weak & 0.43 & 1.41 & 3.62 & 0.39 & -0.98 [-1.06, -0.89] & 3.18 [3.14, 3.22] \\
CS & 60 & Strong & 0.60 & 1.93 & 14.47 & 0.31 & -1.33 [-1.50, -1.17] & 13.87 [13.82, 13.92] \\
CS & 120 & Weak & 0.26 & 0.79 & 3.62 & 0.21 & -0.53 [-0.59, -0.48] & 3.36 [3.34, 3.38] \\
CS & 120 & Strong & 0.30 & 0.75 & 14.47 & 0.18 & -0.44 [-0.49, -0.39] & 14.16 [14.14, 14.19] \\
\addlinespace
AR & 60 & Weak & 4.34 & 5.45 & 3.36 & 3.81 & -1.11 [-1.41, -0.80] & -0.98 [-1.27, -0.70] \\
AR & 60 & Strong & 16.77 & 23.80 & 13.43 & 15.37 & -7.04 [-8.43, -5.65] & -3.34 [-3.93, -2.75] \\
AR & 120 & Weak & 4.10 & 5.51 & 3.36 & 3.78 & -1.41 [-1.65, -1.17] & -0.74 [-0.93, -0.55] \\
AR & 120 & Strong & 19.07 & 24.75 & 13.43 & 16.00 & -5.67 [-6.87, -4.47] & -5.65 [-6.28, -5.01] \\
\addlinespace
CR & 60 & Weak & 1.65 & 2.05 & 0.90 & 1.28 & -0.40 [-0.55, -0.25] & -0.74 [-0.90, -0.59] \\
CR & 60 & Strong & 6.66 & 9.20 & 3.62 & 5.86 & -2.54 [-3.26, -1.83] & -3.04 [-3.62, -2.46] \\
CR & 120 & Weak & 1.52 & 2.02 & 0.90 & 1.34 & -0.51 [-0.64, -0.37] & -0.61 [-0.75, -0.48] \\
CR & 120 & Strong & 6.11 & 9.31 & 3.62 & 5.86 & -3.20 [-3.85, -2.55] & -2.49 [-2.85, -2.14] \\
\bottomrule
\end{tabular}}
\end{table}
\FloatBarrier
\clearpage
\section{Stable loadings with within-group disagreement}\label{app:heterogeneous}
The common-sign population of Section~\ref{app:comparators-gate} gives
each member of a sleeve the same active factors and directions. Here we
allow an individual exposure to oppose its group and ask separately what
a sign restriction contributes and what an exclusion costs. The initial
calibration preceded the 40-seed exploratory analysis. The follow-up
fixed the same generator, 200 seeds per condition, three additional separately tuned
procedures (sign-guided exclusion, cooperative Lasso and pooled-slope
shrinkage), and the zero-penalty comparison before its run.
The first 40 seeds are included in the 200.

\paragraph{Population and sampling.}
We use only the January 2012--December 2016 window for the same 247 ETFs
and eleven factors. Ward clustering of standardized ETF returns at cut
0.6 gives reference groups of 192 and 55 assets. For each factor, we
shrink each standardized multiple-regression slope toward its group
mean. The fraction of the member deviation retained is
$\max(0,1-V_j/D_j)$, where $D_j$ sums squared deviations from group
means and $V_j$ sums their estimated sampling variances. We compute
$V_j$ using HC1 residuals centered within each group at each date, so
correlated residuals enter the variance of each member-minus-group slope.
The retained fractions range from zero for emerging-market credit to
0.831 for private equity. We return slopes to their original units and
rescale each asset's loading vector to its calibrated signal variance.
The resulting matrix has rank eleven and no exact zeros. On the
population-standardized scale, 42.5\% of weak-signal and 37.4\% of
strong-signal loadings have absolute value at most 0.05.

Each seed shares Gaussian factor and residual innovations across four
cells: 60 or 120 training months and signal-variance multipliers 0.25 or
1. The shorter history uses the last 60 of the same 120 months.
Annual premiums and residual covariance are those of the original
calibration. Residual alpha is zero. Each dataset has 512 held-out months.

\paragraph{Tuning and matched restrictions.}
Each training prefix supplies its own scales, Ward groups and multi-factor HC1
evidence at $|t|\geq2$. We tune exclusion, ungated HCGL, cooperative Lasso
and pooled-slope shrinkage separately on the same three chronological folds.
The sparse procedures use fractions of their respective ungated penalty scales.
Shrinkage uses the absolute ridge grid, its infinite endpoint and the same upper
extensions as in the common-sign study. Ridge and reduced-rank regression \citep{Izenman:1975}
use the same standardized validation errors, with ranks zero through eleven.
Relative to ungated HCGL, their equal-cell component contrasts are
$-2.6\;[-3.8,-1.4]\%$ and $+19.1\;[+14.7,+23.6]\%$, respectively.

For the decomposition, release imposes the passing signs, zero-only imposes
the weak-cell zeros, and exclusion imposes both. All three share the
numerical penalty selected by ungated HCGL and its full-window partition.
Table~\ref{tab:hetero-arms} reports $100(\bar L_A/\bar L_B-1)$. Each
interval uses the paired delta-method standard error and a $t_{199}$
critical value. For the equal-cell estimates we first average the four
losses within each seed. The intervals describe simulation uncertainty
conditional on the calibration.
\begin{table}[htbp]
\centering\small
\caption{Percentage changes in component MSE. Negative values favor the first procedure. Brackets give pointwise paired 95\% Monte Carlo intervals, with 200 seeds per condition.}\label{tab:hetero-arms}
\setlength{\tabcolsep}{3pt}
\fitwidth{\begin{tabular}{@{}lrrr@{}}
\toprule
\multicolumn{4}{@{}l}{\textit{Matched penalty, relative to ungated HCGL}}\\
History, signal & Release & Zero-only & Exclusion \\
\midrule
60, weak & $-0.6\;[-1.0,-0.2]$ & $-21.5\;[-23.7,-19.3]$ & $-22.4\;[-24.5,-20.3]$ \\
60, strong & $+1.2\;[+0.2,+2.2]$ & $+12.2\;[+8.3,+16.1]$ & $+11.6\;[+7.7,+15.4]$ \\
120, weak & $-0.3\;[-1.0,+0.4]$ & $-5.7\;[-8.4,-2.9]$ & $-6.7\;[-9.4,-4.0]$ \\
120, strong & $+11.4\;[+8.8,+14.0]$ & $+44.7\;[+39.1,+50.3]$ & $+47.5\;[+41.9,+53.1]$ \\
Equal-cell mean & $+3.3\;[+2.4,+4.1]$ & $+11.4\;[+8.8,+14.0]$ & $+11.5\;[+8.9,+14.1]$ \\
\midrule
\multicolumn{4}{@{}l}{\textit{Incremental restriction at the matched penalty}}\\
History, signal & Exclusion vs. zero-only & Exclusion vs. release &  \\
\midrule
60, weak & $-1.1\;[-1.8,-0.5]$ & $-21.9\;[-24.1,-19.8]$ &  \\
60, strong & $-0.5\;[-1.3,+0.3]$ & $+10.2\;[+6.5,+13.9]$ &  \\
120, weak & $-1.1\;[-1.8,-0.4]$ & $-6.4\;[-9.1,-3.7]$ &  \\
120, strong & $+1.9\;[+1.0,+2.8]$ & $+32.3\;[+27.7,+37.0]$ &  \\
Equal-cell mean & $+0.1\;[-0.4,+0.6]$ & $+8.0\;[+5.6,+10.4]$ &  \\
\midrule
\multicolumn{4}{@{}l}{\textit{Separately tuned procedures}}\\
History, signal & Exclusion vs. ungated & Cooperative vs. exclusion & Shrinkage vs. exclusion \\
\midrule
60, weak & $-14.9\;[-19.2,-10.6]$ & $-18.5\;[-22.8,-14.1]$ & $+30.8\;[+21.3,+40.4]$ \\
60, strong & $+12.3\;[+8.0,+16.5]$ & $-23.8\;[-25.6,-22.1]$ & $-7.4\;[-10.4,-4.4]$ \\
120, weak & $-5.3\;[-8.8,-1.8]$ & $-21.7\;[-23.7,-19.8]$ & $+14.4\;[+9.3,+19.5]$ \\
120, strong & $+45.6\;[+39.7,+51.5]$ & $-28.9\;[-31.0,-26.9]$ & $-17.7\;[-20.7,-14.7]$ \\
Equal-cell mean & $+13.0\;[+9.9,+16.0]$ & $-24.5\;[-25.9,-23.1]$ & $-2.6\;[-5.7,+0.4]$ \\
\bottomrule
\end{tabular}}
\end{table}

\paragraph{Which exposures bear the loss?}
A dissenting position is an ETF--factor pair whose true loading has the
opposite sign to its reference group's mean loading in population
standardized units. There are 584 such positions among 2,717 in the
weak-signal population (223 ETFs) and 600 in the strong-signal population
(239 ETFs). Changing signal strength also changes each ETF's population
volatility and hence the weight of its raw slope in the standardized group
mean. We score each procedure on the same positions within a cell.
Table~\ref{tab:hetero-dissent} separates mean squared contribution error
on those positions from the sum of component errors over \emph{all}
positions of an ETF with any dissent. Whole-ETF loss sums over every
factor, including those whose loading agrees with the group.
\begin{table}[htbp]
\centering\small
\caption{Percentage changes in squared error under exclusion, relative to ungated HCGL, with paired 95\% Monte Carlo intervals. The dissent columns score factor-premium contributions. Forecast and reconstruction use all 247 ETFs.}\label{tab:hetero-dissent}
\setlength{\tabcolsep}{3pt}
\fitwidth{\begin{tabular}{@{}lrrr@{}}
\toprule
\multicolumn{4}{@{}l}{\textit{Matched exclusion versus ungated HCGL}}\\
History, signal & Dissenting positions & Whole ETFs with dissent & Total forecast \\
\midrule
60, weak & $+5.7\;[+1.3,+10.1]$ & $-19.6\;[-21.8,-17.5]$ & $+48.4\;[+38.0,+58.9]$ \\
60, strong & $+45.6\;[+35.5,+55.7]$ & $+12.6\;[+8.7,+16.5]$ & $+66.7\;[+53.8,+79.7]$ \\
120, weak & $+16.1\;[+10.6,+21.6]$ & $-4.5\;[-7.3,-1.8]$ & $+48.5\;[+38.2,+58.8]$ \\
120, strong & $+96.7\;[+84.9,+108.5]$ & $+48.6\;[+42.9,+54.3]$ & $+97.9\;[+84.3,+111.5]$ \\
Equal-cell mean & $+51.1\;[+44.0,+58.2]$ & $+12.8\;[+10.2,+15.5]$ & $+64.5\;[+55.9,+73.1]$ \\
\midrule
\multicolumn{4}{@{}l}{\textit{Separately tuned exclusion versus ungated HCGL}}\\
History, signal & Dissenting positions & Total forecast & Reconstruction \\
\midrule
60, weak & $+19.8\;[+9.3,+30.4]$ & $+8.0\;[-1.9,+17.8]$ & $+1.5\;[+1.0,+2.0]$ \\
60, strong & $+48.9\;[+38.5,+59.2]$ & $+61.1\;[+47.6,+74.6]$ & $+9.4\;[+8.7,+10.1]$ \\
120, weak & $+20.8\;[+14.1,+27.4]$ & $+24.4\;[+14.4,+34.5]$ & $+2.4\;[+2.1,+2.7]$ \\
120, strong & $+97.6\;[+85.9,+109.3]$ & $+92.3\;[+78.4,+106.2]$ & $+7.7\;[+7.2,+8.1]$ \\
Equal-cell mean & $+55.4\;[+47.9,+62.8]$ & $+45.9\;[+37.4,+54.4]$ & $+4.0\;[+3.8,+4.3]$ \\
\bottomrule
\end{tabular}}
\end{table}

At the matched penalty, the equal-cell change is $-7.1\;[-9.4,-4.9]\%$
on positions that agree with the reference group. On positions that oppose the
freshly learned group it is $+49.6\;[+43.0,+56.3]\%$.
Exclusion estimates 80.3--90.4\% of reference-group dissenting positions as zero,
compared with 7.3--19.1\% for ungated HCGL. The screen itself excludes
52.8--83.0\%. Passing positions can receive a fitted zero through clipping or shrinkage.

The total expected-return loss holds premiums and residual alpha at their true values.
At 60 months with weak signals, the tuned exclusion-minus-ungated component difference is
$-0.517\;[-0.665,-0.369]$ and the total forecast difference is
$+0.077\;[-0.017,+0.171]$, both in units of $10^{-4}$.
The difference between these changes is the contribution of cross-factor error products.
Reconstruction uses realized monthly returns, fitted intercepts and training-window
ETF volatilities.

\FloatBarrier
\paragraph{Calibration and diagnostic power.}
At 60 months with strong signals and threshold two, 36 of 44 factor-specific
event rates lie within five percentage points of their empirical targets.
For individual and pooled signals passing in opposite directions, 22 of
22 rates meet the tolerance. For passing individual signals with weak pools,
14 of 22 meet it (Table~\ref{tab:hetero-calibration}). The same window supplied
the targets and the parameters of the generator.
\begin{table}[htbp]
\centering\small
\caption{A passing individual signal with a weak pool, as a percentage of eligible ETF positions. The target is the empirical rate. The study column averages 200 seeds at 60 months with strong signals. The tolerance is five percentage points.}\label{tab:hetero-calibration}
\begin{tabular}{@{}lrrrrl@{}}
\toprule
& \multicolumn{2}{c}{Full pool} & \multicolumn{2}{c}{Leave one member out} & Both rules\\
\cmidrule(lr){2-3}\cmidrule(lr){4-5}
Factor & Target & Study & Target & Study & Within tolerance?\\
\midrule
Equity & 2.0 & 2.1 & 2.0 & 2.2 & Within \\
Rates & 26.7 & 21.8 & 26.7 & 21.8 & Within \\
Credit IG & 15.0 & 7.3 & 15.0 & 7.4 & Miss \\
Credit HY & 6.1 & 7.4 & 6.1 & 7.4 & Within \\
Credit EM & 3.6 & 5.8 & 3.6 & 5.9 & Within \\
Carry FX & 0.0 & 2.5 & 0.0 & 2.5 & Within \\
Inflation & 30.4 & 12.8 & 27.1 & 13.0 & Miss \\
Commodities & 6.5 & 6.9 & 6.5 & 7.0 & Within \\
Private Equity & 7.7 & 3.6 & 7.7 & 3.7 & Within \\
Rates Vol & 20.2 & 9.8 & 20.2 & 9.9 & Miss \\
Fx & 21.1 & 8.9 & 21.1 & 9.2 & Miss \\
\bottomrule
\end{tabular}
\end{table}

Against the learned group's population direction, the full-pool screen detects
0.7--7.9\% of opposing positions across conditions, and the leave-one-out screen detects
0.7--8.0\%. For individual standardized loadings of magnitude at least 0.10 facing a
pool of magnitude at most 0.05, the respective detection rates are
15.4--36.9\% and 15.7--37.5\%.
The two reference groups, dense truth and underrepresented weak-pool events
limit generalization to other ETF populations.

\begin{figure}[htbp]
\centering\small
\includegraphics{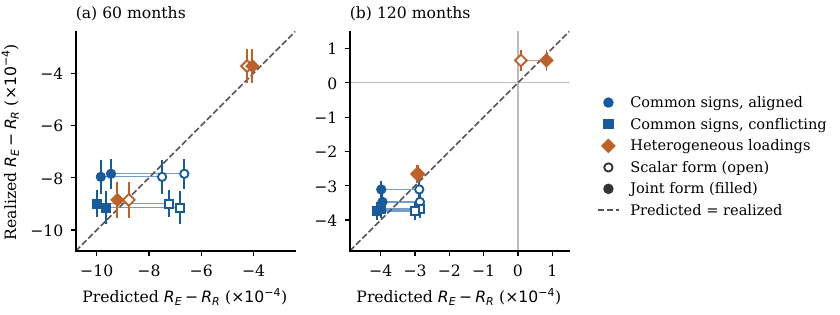}
\caption{With common signs the scalar form of Corollary~\ref{cor:crossover} understates the gain from exclusion and the joint form overstates it. Predicted and realized difference in component loss, exclusion minus release at zero penalty, in the twelve stable conditions. Bars are paired 95\% intervals of the realized mean over 200 seeds.}
\label{fig:crossover}
\end{figure}

\FloatBarrier
\paragraph{Zero-penalty comparison with Corollary~\ref{cor:crossover}.}
For each dataset we fix its learned gate. Both least-squares fits impose the
passing half-lines. On weak cells, exclusion fixes the slope at zero and release
allows either sign. Each fit estimates its own intercept. For the excluded set
$\mathcal E$, the independent-gate prediction for the component-loss difference is
$N^{-1}\sum_{(k,j)\in\mathcal E}\pi_j^2
(\beta_{kj}^2-\Omega_{kk}V_{jj})$, where $V=(X_c^\top X_c)^{-1}$ uses
the centered training factors, and $\Omega_{kk}$ is the true residual variance.
Table~\ref{tab:hetero-crossover} averages the share of all cells excluded and,
among exclusions, the share with $|\beta_{kj}|>\sqrt{\Omega_{kk}V_{jj}}$.
Only stable conditions have a fixed loading throughout training. For excluded
coordinates $E$ and retained coordinates $R$, the joint form adds the
squared bias of the retained coordinates less their saved variance:
$\sum_{j\in R}\pi_j^2(b_{kj}^2-\Omega_{kk}C_{jj})$, with
$b_k=V_{RE}V_{EE}^{-1}\beta_{k,E}$ and $C=V_{RE}V_{EE}^{-1}V_{ER}$.
The last prediction column also conditions the variance of the excluded
coordinates on a weak gate, using the truncated Gaussian second moment and
the true member--pool error correlation of
Corollary~\ref{cor:crossover}. This column is the joint form of Figure~\ref{fig:crossover}. All three predictions omit the sign
clip on retained cells. All three have the sign of the realized mean
difference in the twelve conditions. Four, one and four of them fall inside
the realized intervals. Seed-paired 95\% intervals for prediction minus
realized exclude zero in 9, 11 and 8 conditions, and the mean absolute
errors are 0.80, 0.79 and 0.68 in the units of the table. In the eight
common-sign conditions the first column understates the realized gain from
exclusion by 6\% to 26\% and the last overstates it by 6\% to 28\%.
Exclusion is better in eleven conditions, and release is better at 120
months with strong signals in the population with within-group differences.
In the four conditions of that population the first and last columns lie
within 0.57 and 0.36 of the realized difference in the units of the table.
At the penalty of ungated HCGL the ordering reverses at 60 months with
strong signals, where exclusion has 10.2\% higher loss than release
(Table~\ref{tab:hetero-arms}). Figure~\ref{fig:crossover} plots the first
and last columns against the realized difference.

A plug-in version, $N^{-1}\sum_{(k,j)\in\mathcal E}\pi_j^2
(\widehat\beta_{kj}^2-2\widehat s_{kj}^2)$ with unrestricted slopes and HC1
variances, is not a diagnostic for a single dataset. Its mean has the wrong
sign in the one condition with a positive difference. Across seeds it
correlates negatively with the realized difference in all twelve
conditions, between $-0.21$ and $-0.56$.
\begin{table}[!htbp]
\centering\small
\caption{Zero-penalty component loss, exclusion minus release, in units of $10^{-4}$. Above denotes excluded positions with a true loading larger in magnitude than its standard error. Bold predictions fall within the paired 95\% interval for the realized difference (200 seeds per condition).}\label{tab:hetero-crossover}
\setlength{\tabcolsep}{4pt}
\fitwidth{\begin{tabular}{lrlrrrrrr}\toprule
Population & Months & Signal & Excl.\ (\%) & Above (\%) & Scalar & Joint, $\rho=0$ & Joint & Realized [95\% interval] \\
\midrule
Heterogeneous & 60 & weak & 72.9 & 8.2 & $\mathbf{-8.77}$ & $-9.56$ & $\mathbf{-9.21}$ & $-8.85\;[-9.51,-8.19]$ \\
Heterogeneous & 60 & strong & 54.7 & 24.7 & $\mathbf{-4.25}$ & $-4.36$ & $\mathbf{-4.04}$ & $-3.73\;[-4.34,-3.12]$ \\
Heterogeneous & 120 & weak & 64.3 & 16.1 & $-2.91$ & $-3.09$ & $-2.94$ & $-2.65\;[-2.90,-2.41]$ \\
Heterogeneous & 120 & strong & 40.5 & 32.8 & $+0.09$ & $\mathbf{+0.73}$ & $\mathbf{+0.83}$ & $+0.65\;[+0.37,+0.94]$ \\
Aligned & 60 & weak & 73.8 & 2.8 & $\mathbf{-7.50}$ & $-9.90$ & $-9.84$ & $-7.97\;[-8.59,-7.34]$ \\
Aligned & 60 & strong & 69.1 & 1.0 & $-6.65$ & $-9.54$ & $-9.45$ & $-7.85\;[-8.40,-7.30]$ \\
Aligned & 120 & weak & 70.3 & 1.6 & $\mathbf{-2.88}$ & $-4.00$ & $-3.98$ & $-3.11\;[-3.34,-2.87]$ \\
Aligned & 120 & strong & 68.4 & 0.3 & $-2.86$ & $-4.00$ & $-3.95$ & $-3.47\;[-3.69,-3.25]$ \\
Conflicting & 60 & weak & 75.2 & 0.4 & $-7.24$ & $-10.09$ & $-9.98$ & $-9.00\;[-9.47,-8.52]$ \\
Conflicting & 60 & strong & 71.3 & 1.4 & $-6.81$ & $-9.77$ & $\mathbf{-9.65}$ & $-9.15\;[-9.75,-8.54]$ \\
Conflicting & 120 & weak & 73.1 & 1.2 & $-3.00$ & $-4.17$ & $-4.12$ & $-3.74\;[-3.98,-3.50]$ \\
Conflicting & 120 & strong & 69.4 & 0.9 & $-2.87$ & $-4.05$ & $-4.00$ & $-3.68\;[-3.92,-3.43]$ \\
\bottomrule\end{tabular}}
\end{table}
\FloatBarrier

\paragraph{Single-factor evidence on the same heterogeneous loadings.}
We keep the learned partition, threshold two and the numerical penalty selected
by ungated HCGL fixed across the two screens. Each asset--factor position
contributes once per dataset. Among passing positions, the single-factor
direction opposes the true loading in 653,486 of 1,751,081 cases (37.3\%).
The multi-factor direction does so in 147,055 of 911,186 (16.1\%).
The screens select different sets of positions. Among positions for which both
pass, their directions disagree in 15.8\% of cases at threshold two and
25.3\% at threshold one (Table~\ref{tab:r2-signs}). With threshold two,
multi-factor evidence has the lower conditional sign-error rate for nine of
the eleven factors. The exceptions are equity and investment-grade credit.
\begin{table}[htbp]
\centering\small
\caption{Pooled sign errors and disagreements. Wrong and Pass count asset--factor positions at threshold two. The last three columns are percentages of jointly passing positions in multi-member groups. The two simulation columns use the indicated threshold. The backtest column uses threshold one (Table~\ref{tab:rolling-signs}).}\label{tab:r2-signs}
\setlength{\tabcolsep}{3pt}
\fitwidth{\begin{tabular}{@{}lrrrrrrr@{}}\toprule
& \multicolumn{2}{c}{Single-factor} & \multicolumn{2}{c}{Multi-factor} & \multicolumn{3}{c}{Opposite given both pass (\%)} \\
Factor & Wrong & Pass & Wrong & Pass & Sim., 1 & Sim., 2 & Backtest \\\midrule
Equity & 2,625 & 156,663 & 5,972 & 167,899 & 1.9 & 0.1 & 4.7 \\
Rates & 38,594 & 132,269 & 8,343 & 65,720 & 16.1 & 3.0 & 10.1 \\
Credit IG & 24,116 & 162,068 & 11,870 & 76,086 & 2.3 & 0.5 & 20.0 \\
Credit HY & 114,723 & 170,543 & 5,295 & 13,926 & 72.2 & 84.4 & 74.3 \\
Credit EM & 152,764 & 185,903 & 4,482 & 16,028 & 51.6 & 55.4 & 16.9 \\
Carry FX & 21,135 & 179,271 & 8,281 & 118,762 & 2.7 & 0.4 & 2.3 \\
Inflation & 126,189 & 178,145 & 25,348 & 94,278 & 96.4 & 98.7 & 32.7 \\
Commodities & 23,096 & 147,915 & 10,198 & 76,618 & 2.9 & 0.3 & 32.2 \\
Private Equity & 30,053 & 154,433 & 31,323 & 165,833 & 1.3 & 0.1 & 4.8 \\
Rates Vol & 74,892 & 130,826 & 14,639 & 39,707 & 78.3 & 82.6 & 62.4 \\
Fx & 45,299 & 153,045 & 21,304 & 76,329 & 2.7 & 0.2 & 7.5 \\
All & 653,486 & 1,751,081 & 147,055 & 911,186 & 25.3 & 15.8 & 19.9 \\
\bottomrule\end{tabular}}
\end{table}
\FloatBarrier

Table~\ref{tab:r2-loss} distinguishes component attribution from the
forecast obtained by summing the components. Replacing multi-factor
exclusion with single-factor exclusion raises component MSE in all four
conditions. Yet single-factor exclusion lowers expected-return MSE by
20.4\% and 21.4\% in the two weak-signal conditions and by 4.3\% at
120 strong-signal months. The interval in that last cell includes zero.
It also lowers unscaled reconstruction MSE by 2.5\% and 0.9\% in the
two weak-signal conditions (standardized reductions of 1.7\% and 0.5\%).

\paragraph{Learned group counts.}
Across the 3,200 common-sign datasets the learned partition has two groups
in 3,196 and three in four. Across the 800 heterogeneous datasets it has
two groups in 696 and three in 104. Neither design produces a
singleton. On the same December 2016 calibration panel, the simulation
cuts the Ward tree at 0.6 of its final merge height using equally weighted
chord distances. The backtest uses span-120 exponentially demeaned returns
and cuts at 0.6 of the largest pairwise dissimilarity $1-\rho$ from its
exponentially weighted correlation matrix. These rules yield two and eight
groups. Across its 116 origins the rolling backtest has a median of ten
groups and a range of 8 to 16 (Section~\ref{app:clustering-conventions}).
Neither simulation design was run with the finer partitions of the
backtest.

\begin{table}[!htbp]
\centering\small
\caption{Single-factor evidence at the matched penalty. Entries are percentage differences in mean loss, with paired pointwise 95\% Monte Carlo intervals. Each column compares single-factor release or exclusion to the same action using multi-factor evidence or to ungated HCGL. Positive values indicate greater loss. All four conditions share 200 seeds. The equal-cell comparison averages within seed first.}\label{tab:r2-loss}
\setlength{\tabcolsep}{3pt}
\fitwidth{\begin{tabular}{@{}lrrrr@{}}\toprule
& \multicolumn{2}{c}{Single-factor release versus} & \multicolumn{2}{c}{Single-factor exclusion versus}\\
History, signal & Multi-factor release & Ungated & Multi-factor exclusion & Ungated \\\midrule
\multicolumn{5}{l}{\textit{Factor-premium component MSE}} \\
60, weak & $+0.4\;[-0.2, +1.0]$ & $-0.2\;[-0.8, +0.4]$ & $+34.0\;[+30.1, +37.9]$ & $+4.0\;[+2.1, +5.9]$ \\
60, strong & $+2.1\;[+0.4, +3.8]$ & $+3.4\;[+1.8, +4.9]$ & $+21.7\;[+19.1, +24.4]$ & $+35.8\;[+31.5, +40.2]$ \\
120, weak & $+0.7\;[-0.7, +2.1]$ & $+0.4\;[-0.9, +1.8]$ & $+21.2\;[+18.2, +24.2]$ & $+13.1\;[+10.5, +15.8]$ \\
120, strong & $+8.2\;[+4.8, +11.7]$ & $+20.6\;[+17.0, +24.2]$ & $+25.3\;[+22.3, +28.2]$ & $+84.7\;[+78.0, +91.5]$ \\
Equal-cell mean & $+3.3\;[+1.9, +4.6]$ & $+6.6\;[+5.3, +8.0]$ & $+24.5\;[+22.6, +26.4]$ & $+38.9\;[+35.6, +42.1]$ \\
\multicolumn{5}{l}{\textit{Loading-implied expected-return MSE}} \\
60, weak & $+0.2\;[-1.6, +1.9]$ & $-3.1\;[-4.8, -1.4]$ & $-20.4\;[-26.2, -14.6]$ & $+18.1\;[+12.1, +24.2]$ \\
60, strong & $+3.8\;[+0.9, +6.8]$ & $+2.3\;[-0.3, +4.9]$ & $+6.8\;[-4.1, +17.7]$ & $+78.0\;[+60.7, +95.4]$ \\
120, weak & $+1.6\;[-1.4, +4.5]$ & $-1.8\;[-4.7, +1.0]$ & $-21.4\;[-26.8, -15.9]$ & $+16.8\;[+10.0, +23.5]$ \\
120, strong & $+3.0\;[-0.7, +6.6]$ & $+14.1\;[+9.9, +18.2]$ & $-4.3\;[-13.5, +4.8]$ & $+89.3\;[+71.1, +107.5]$ \\
Equal-cell mean & $+2.3\;[+0.5, +4.1]$ & $+2.3\;[+0.6, +4.1]$ & $-7.0\;[-13.1, -0.8]$ & $+53.0\;[+43.1, +62.9]$ \\
\multicolumn{5}{l}{\textit{Held-out reconstruction MSE}} \\
60, weak & $+0.3\;[+0.2, +0.4]$ & $+0.3\;[+0.2, +0.4]$ & $-2.5\;[-3.0, -2.0]$ & $+2.6\;[+2.4, +2.9]$ \\
60, strong & $+1.7\;[+1.3, +2.0]$ & $+1.8\;[+1.5, +2.1]$ & $+4.0\;[+3.0, +5.0]$ & $+14.3\;[+13.4, +15.2]$ \\
120, weak & $+0.6\;[+0.4, +0.7]$ & $+0.6\;[+0.4, +0.7]$ & $-0.9\;[-1.2, -0.6]$ & $+2.7\;[+2.5, +2.9]$ \\
120, strong & $+3.5\;[+3.1, +3.8]$ & $+4.2\;[+3.9, +4.6]$ & $+7.1\;[+6.4, +7.9]$ & $+15.2\;[+14.4, +16.0]$ \\
Equal-cell mean & $+1.5\;[+1.3, +1.7]$ & $+1.7\;[+1.5, +1.9]$ & $+2.0\;[+1.6, +2.5]$ & $+8.8\;[+8.4, +9.2]$ \\
\multicolumn{5}{l}{\textit{Standardized held-out reconstruction MSE}} \\
60, weak & $+0.6\;[+0.5, +0.7]$ & $+0.5\;[+0.4, +0.6]$ & $-1.7\;[-2.2, -1.2]$ & $+2.8\;[+2.6, +3.0]$ \\
60, strong & $+3.4\;[+3.0, +3.8]$ & $+3.7\;[+3.3, +4.1]$ & $+4.1\;[+3.2, +5.0]$ & $+14.6\;[+13.8, +15.4]$ \\
120, weak & $+1.1\;[+1.0, +1.2]$ & $+1.1\;[+1.0, +1.3]$ & $-0.5\;[-0.8, -0.2]$ & $+2.9\;[+2.7, +3.0]$ \\
120, strong & $+6.5\;[+6.0, +7.0]$ & $+7.5\;[+7.0, +7.9]$ & $+6.8\;[+6.2, +7.5]$ & $+15.4\;[+14.8, +16.0]$ \\
Equal-cell mean & $+2.1\;[+2.0, +2.3]$ & $+2.3\;[+2.1, +2.5]$ & $+1.0\;[+0.6, +1.4]$ & $+6.7\;[+6.4, +7.0]$ \\
\bottomrule\end{tabular}}
\end{table}
\FloatBarrier
\clearpage
\section{Rolling sign evidence and investment attribution}\label{app:rolling-evidence}
We use the 116 monthly estimation cutoffs, December 2016 through July 2026.
Each observed sign uses that cutoff's training sample, date weights and
HC1 threshold of one. In contrast, Table~\ref{tab:hetero-arms} uses a
simulation threshold of two. Here a difference between two screens is
observable. An ETF's true loading is unknown.

\begin{table}[htbp]\centering\small
\caption{Single-factor and multi-factor pooled directions, and individual evidence in multi-member groups. Rates are percentages.}\label{tab:rolling-signs}
\begin{tabular}{lrrrrrrr}\toprule
 & Both pass & Opposite & \multicolumn{2}{c}{Opposite, all} & Own vs. & Own strong, & Own vs.\\
Factor & (count) & if both & ETF & Group & pool opp. & pool weak & LOO opp.\\\midrule
Equity & 24,307 & 4.7 & 4.0 & 9.4 & 2.2 & 5.8 & 2.4 \\
Rates & 17,607 & 10.1 & 6.2 & 5.0 & 3.9 & 10.3 & 4.2 \\
Credit IG & 8,900 & 20.0 & 6.2 & 9.5 & 1.2 & 17.5 & 1.4 \\
Credit HY & 12,642 & 74.3 & 32.9 & 24.6 & 1.9 & 19.6 & 2.1 \\
Credit EM & 14,269 & 16.9 & 8.5 & 7.9 & 2.2 & 14.3 & 2.4 \\
Carry FX & 15,994 & 2.3 & 1.3 & 1.0 & 1.6 & 11.0 & 1.6 \\
Inflation & 14,635 & 32.7 & 16.8 & 9.1 & 1.7 & 13.7 & 1.8 \\
Commodities & 11,596 & 32.2 & 13.1 & 10.8 & 1.4 & 17.2 & 1.6 \\
Private Equity & 20,196 & 4.8 & 3.4 & 6.1 & 2.0 & 11.4 & 2.2 \\
Rates Vol & 9,100 & 62.4 & 19.9 & 16.4 & 2.3 & 21.0 & 2.5 \\
Fx & 18,469 & 7.5 & 4.8 & 4.7 & 2.0 & 11.3 & 2.2 \\
\bottomrule\end{tabular}
\end{table}
The conditional column uses the displayed count. Other ETF rates use all
28,541 ETF--origins per factor in non-singleton groups. The group rate gives
each group--origin equal weight. The last three columns compare an individual
multi-factor screen with the full or leave-one-out (LOO) multi-factor pool.
Opposition requires both signs to pass. All estimates were available.
Of 1,218 group--origins, 111 were singletons (9.1\% of groups, 0.39\%
of ETF--origins). Effective observations after masking and demeaning ranged
from 54.67 to 90.97. The mean adjusted Rand index against the three ETF
sleeves was 0.232.
The companion gives singleton shares, cluster sizes, weak individual screens,
LOO weak pools and the remaining rates under both weighting conventions.

\begin{table}[htbp]\centering\small
\caption{Baseline fixed-penalty HCGL with PE admitted. Entries give paired changes in annual benchmark alpha (percentage points) and cash-excess Sharpe. Brackets give pointwise 95\% stationary-bootstrap limits with six-month mean blocks.}\label{tab:rolling-alpha}
\begin{tabular}{llcc}\toprule
Premiums & Mandate & Benchmark alpha & Cash-excess Sharpe\\\midrule
Supplied & Conservative & $+0.76\;[+0.12,+1.40]$ & $+0.081\;[+0.013,+0.164]$ \\
 & Balanced & $+0.53\;[-0.34,+1.35]$ & $+0.034\;[-0.034,+0.100]$ \\
 & Growth & $+0.58\;[-0.43,+1.49]$ & $+0.032\;[-0.038,+0.095]$ \\
 & Equal-weight mean & $+0.63\;[-0.13,+1.34]$ & $+0.049\;[-0.010,+0.111]$ \\
Trailing & Conservative & $-0.27\;[-0.63,+0.06]$ & $-0.029\;[-0.078,+0.009]$ \\
 & Balanced & $-0.18\;[-0.79,+0.51]$ & $-0.012\;[-0.069,+0.039]$ \\
 & Growth & $-0.19\;[-0.80,+0.43]$ & $-0.013\;[-0.061,+0.026]$ \\
 & Equal-weight mean & $-0.21\;[-0.69,+0.28]$ & $-0.018\;[-0.064,+0.021]$ \\
\bottomrule\end{tabular}
\end{table}
We calculate each statistic within each annual calendar, pair gate-on with
ungated HCGL at the same penalty, then average the 12 differences. In each of
10,000 draws the same 105 months are resampled across portfolios, benchmarks,
cash and mandates. Alpha is twelve times the intercept in monthly cash-excess
returns. Sharpe is the annualized cash-excess mean divided by annualized
volatility. The last row for each premium rule weights mandates equally.
With supplied premiums, Conservative's pointwise intervals remain positive at
mean block lengths three and twelve. Its simultaneous six-month limits across
mandates are $[0.011,1.511]$ for alpha and $[-0.008,0.171]$ for Sharpe.
These limits condition on the selected comparison after exploration of 58
scenarios. The companion gives all block lengths and premium-rule contrasts.

\paragraph{From assigned premiums to realized returns.}
In the baseline HCGL fit, the average absolute gate-induced revision in an ETF's annual forecast is
43.8 basis points with supplied premiums and 104.8 with trailing premiums.
Over the same 247 ETFs and 116 origins, the 43.31 bp in
Table~\ref{tab:cma-stability} prices only the loading change at supplied
premiums, while 43.8 bp includes the change in residual alpha for the five metals ETFs.
For the five metals ETFs, admitting their own residual alpha changes the
trailing mean absolute revision from 271.5 to 80.0 basis points.
The mean within-origin correlation of the revision with the next investable
month's excess return is 0.029 supplied and 0.039 trailing.
For Balanced, DXJ's forecast revision changes from $+76.8$ to $-195.1$
basis points, its target weight gap from $+1.52$ to $-0.39$ percentage
points and its annual contribution to the gross return difference from
$+0.572$ to $-0.085$ percentage points. Across all three mandates, the gross gate-on minus gate-off
return difference changes from positive to negative before additional fees.
Table~\ref{tab:r2-onames-supplied} ranks the ETF contributions with supplied premiums. With supplied premiums the Balanced positions
with a positive contribution add 4.55 points to the gross return difference
of 0.82 points and the others subtract 3.73. SOXX is the largest
contributor in all three mandates.
The companion traces each ETF and factor through forecast revisions, weight
changes, gross contributions and fees. Earlier vintages of the capital
market assumptions are unavailable. Results use the dated entries of the
current vintage with the one-month lag stated in the article.

\begin{table}[htbp]\centering\small
\caption{How premium inputs price changes in factor loadings across ETFs and origins. Supplied (S) and trailing (T) premiums are annual percentages. Absolute revisions include the factor's offset from admitted residual alpha.}\label{tab:rolling-price}
\begin{tabular}{lrrrrrr}\toprule
 & \multicolumn{2}{c}{Mean premium} & \multicolumn{2}{c}{Mean abs.\ revision (bp)} & \multicolumn{2}{c}{Squared revision share (\%)}\\
Factor & S & T & S & T & S & T\\\midrule
Equity & $5.19$ & $11.02$ & $36.1$ & $74.1$ & $11.4$ & $-16.8$ \\
Rates & $0.95$ & $1.78$ & $13.2$ & $42.0$ & $-6.2$ & $-1.0$ \\
Credit IG & $1.45$ & $5.77$ & $46.9$ & $167.3$ & $-33.7$ & $13.5$ \\
Credit HY & $2.09$ & $5.95$ & $71.0$ & $178.6$ & $32.3$ & $37.6$ \\
Credit EM & $3.34$ & $5.34$ & $38.5$ & $74.4$ & $24.2$ & $-4.2$ \\
Carry FX & $1.22$ & $3.41$ & $20.2$ & $52.8$ & $5.7$ & $10.8$ \\
Inflation & $0.87$ & $2.06$ & $15.3$ & $40.8$ & $-12.2$ & $-11.8$ \\
Commodities & $2.24$ & $-1.39$ & $12.6$ & $20.6$ & $1.6$ & $6.1$ \\
Private Equity & $3.67$ & $8.10$ & $52.1$ & $102.9$ & $69.2$ & $58.3$ \\
Rates Vol & $1.28$ & $2.30$ & $12.2$ & $22.9$ & $7.5$ & $4.3$ \\
Fx & $0.00$ & $0.69$ & $0.7$ & $22.7$ & $0.1$ & $3.0$ \\
\bottomrule\end{tabular}
\end{table}
For ETF $k$ at origin $t$, let $d_{kt}$ be its gate-on minus gate-off
annual expected excess return, and let $d_{ktj}$ be factor $j$'s component,
including its offset from admitted residual alpha. Then $d_{kt}=\sum_j d_{ktj}$.
Table~\ref{tab:rolling-price} allocates the mean squared forecast revision as
\[
 s_j=\frac{\sum_{k,t}d_{ktj}d_{kt}}{\sum_{k,t}d_{kt}^{\,2}},
 \qquad \sum_j s_j=1 .
\]
Every ETF and origin receives equal weight. For baseline HCGL with supplied
premiums the PE replication factor receives $100s_{\rm PE}=69.2\%$.
A negative share means that the component offsets the total revision, as
investment-grade credit does under supplied premiums ($-33.7\%$). ETF
holdings and realized portfolio returns do not enter this calculation.

\paragraph{Fixing the private-equity loading at zero.}
We remove the PE coefficient from both the gated and ungated fits for
every ETF at every origin. We re-estimate the other ten loadings and each
fit's own metals alpha, then reoptimize each mandate. The primary control
retains the original eleven-factor weighted regression used to screen the
other ten loadings. A second control also omits PE from that regression.
This changes 20.2\% of the other ETF--factor sign or exclusion decisions.
Both screens share the same ungated fit. We keep the fixed penalty
($10^{-5}$), the 3\% tracking-error budget, the 10\% ETF cap, the class
bands, Conservative's metals exclusion and the 20 bp trading cost.

\begin{table}[htbp]\centering\small
\caption{Change in net CAGR from switching on the pooled sign and exclusion
gate at the same penalty, in annual percentage points. The baseline allows a
PE loading and uses supplied premiums. With PE fixed at zero, the column
headings identify the premium rule and the number of factors in the sign
screen. Point estimates use elapsed-time CAGR from the unrounded calendar
statistics in Tables~\ref{tab:cma-performance} and~\ref{tab:s-fcgl-performance}
and their trailing-premium counterparts. Brackets give pointwise 95\%
stationary-bootstrap intervals using monthly returns. Each
of 10,000 draws resamples the same months across both fits and all twelve
annual calendars, with mean block length six months.}\label{tab:pe-zero-cagr}
\begin{tabular}{@{}llrccc@{}}\toprule
 & & & \multicolumn{3}{c}{PE loading fixed at zero}\\
\cmidrule(l){4-6}
Family & Mandate & Baseline & Supplied, 11 & Supplied, 10 & Trailing, 11\\\midrule
HCGL & Conservative & $+0.795$ & $+0.498$ & $+0.442$ & $-0.405$ \\
 & & & $[-0.383,1.294]$ & $[-0.232,1.109]$ & $[-0.985,0.132]$ \\
 & Balanced & $+0.789$ & $+0.280$ & $+0.021$ & $-0.225$ \\
 & & & $[-0.813,1.393]$ & $[-1.018,1.050]$ & $[-0.703,0.276]$ \\
 & Growth & $+0.898$ & $+0.587$ & $+0.444$ & $-0.349$ \\
 & & & $[-0.669,1.848]$ & $[-0.789,1.636]$ & $[-0.973,0.246]$ \\
\addlinespace
FCGL & Conservative & $+0.785$ & $+0.559$ & $+0.570$ & $-0.415$ \\
 & & & $[-0.385,1.383]$ & $[-0.102,1.236]$ & $[-1.010,0.145]$ \\
 & Balanced & $+0.718$ & $+0.315$ & $+0.187$ & $-0.223$ \\
 & & & $[-0.867,1.489]$ & $[-0.792,1.184]$ & $[-0.711,0.287]$ \\
 & Growth & $+0.863$ & $+0.581$ & $+0.557$ & $-0.340$ \\
 & & & $[-0.716,1.868]$ & $[-0.641,1.721]$ & $[-0.927,0.220]$ \\
\bottomrule\end{tabular}
\end{table}

With supplied premiums and the original screen, the gate has higher net CAGR
in 11 of 12 calendars for Conservative, 8 for Balanced and 11 for Growth
in each family. The six point estimates shrink when PE is excluded.
All six paired intervals for the change from baseline include zero.
Re-estimating the screen on ten factors brings the Balanced HCGL gain to
0.021 points, down 0.769 from baseline (paired 95\% interval
$[-1.469,-0.055]$ for the change). The intervals for the gains themselves
all span zero. With trailing premiums, the original screen gives negative
point estimates for every mandate and family (Table~\ref{tab:pe-zero-cagr}).

The PE forecast share is zero by construction. For HCGL with supplied
premiums and the original screen, high-yield credit receives 97.4\%,
emerging-market credit 25.8\% and investment-grade credit $-35.7\%$.
The mean absolute ETF forecast revision is 47.5 bp. Under the same supplied
premiums and original screen, switching the gate on raises annual two-way
turnover by 14.2 to 21.6 percentage points across mandates and families.
Cash-excess Sharpe rises by 0.049 to 0.055 in Conservative and 0.010 to
0.011 in Growth. In Balanced it changes by less than 0.004 in either
family (Tables~\ref{tab:cma-performance} and~\ref{tab:s-fcgl-performance}).
Across all ETFs,
the mean absolute monthly change in the ten free loadings rises by 12.6\%
for HCGL and 12.1\% for FCGL. All 696 fits passed the stationarity check
(tolerance $2\times10^{-4}$, maximum residual $2.18\times10^{-5}$),
including the 212 flagged for solver accuracy. All 3,480 target portfolios
met their constraints.

\paragraph{Calibration and gate errors in the common-sign experiment.}
The eleven-factor correlation spectrum ranges from 0.0382 to 5.2504
(condition number 137.55). Equity and investment-grade credit have correlation
0.883 in the equity conflict pair. Investment-grade and high-yield credit
have correlation 0.951 in both fixed income and metals. The third loading
before rescaling is $+0.1$ on Private Equity, $-0.1$ on Rates, and $+0.1$ on
Commodities, respectively. Weak and strong designs use signal-variance
multipliers 0.25 and 1. The zero Fx premium gives its loading error zero
direct component weight. At threshold two the screen passes 2,808 of 47,769
truly null learned group--factor observations (5.88\%). It excludes 135,545
of 1,185,600 truly active member--factor observations (11.43\%) with stable
loadings and 612,376 of 1,185,600 (51.65\%) under synchronized reversal.
Table~\ref{tab:s-calibration-factors} gives the calibration premiums,
volatilities and correlations. In six of the eight stable conditions the
median penalty fraction selected by the sign-guided Lasso is 3 to 10 times
smaller than that of ungated HCGL, and it is equal in the other two. In the
backtest, tuning selects a zero penalty at 12 of 116 origins for sign-guided
exclusion, 2 for sign-guided release, 2 for ungated HCGL and 69 for the
single-factor sign-guided Lasso. The companion gives the units, all penalty
selections, partition agreement and all cell-level numerators and
denominators.
\begin{table}[htbp]
\centering\scriptsize
\caption{The credit factors are nearly collinear in the calibration window: annual premium and annualized volatility in percent, and pairwise correlations of the eleven factors, January 2012 to December 2016. The eigenvalues of the correlation matrix range from 0.038 to 5.250.}
\label{tab:s-calibration-factors}
\setlength{\tabcolsep}{3pt}
\fitwidth{\begin{tabular}{lrrrrrrrrrrrrr}
\toprule
Factor & Premium & Vol. & Eq & Ra & IG & HY & EM & CF & In & Co & PE & RV & Fx \\
\midrule
Equity (Eq) & 5.62 & 10.87 & 1.00 & -0.29 & 0.88 & 0.83 & 0.64 & 0.57 & 0.50 & 0.31 & 0.37 & -0.29 & -0.41 \\
Rates (Ra) & 0.97 & 5.45 & -0.29 & 1.00 & -0.19 & -0.11 & -0.02 & -0.04 & -0.54 & -0.21 & -0.08 & 0.52 & 0.19 \\
Credit IG (IG) & 1.51 & 3.55 & 0.88 & -0.19 & 1.00 & 0.95 & 0.72 & 0.63 & 0.48 & 0.40 & 0.48 & -0.22 & -0.44 \\
Credit HY (HY) & 2.12 & 3.32 & 0.83 & -0.11 & 0.95 & 1.00 & 0.72 & 0.62 & 0.46 & 0.41 & 0.52 & -0.18 & -0.44 \\
Credit EM (EM) & 3.40 & 7.99 & 0.64 & -0.02 & 0.72 & 0.72 & 1.00 & 0.74 & 0.42 & 0.46 & 0.18 & -0.25 & -0.58 \\
Carry FX (CF) & 1.11 & 3.77 & 0.57 & -0.04 & 0.63 & 0.62 & 0.74 & 1.00 & 0.47 & 0.47 & 0.16 & -0.15 & -0.31 \\
Inflation (In) & 0.78 & 4.78 & 0.50 & -0.54 & 0.48 & 0.46 & 0.42 & 0.47 & 1.00 & 0.53 & 0.17 & -0.33 & -0.33 \\
Commodities (Co) & 2.42 & 14.11 & 0.31 & -0.21 & 0.40 & 0.41 & 0.46 & 0.47 & 0.53 & 1.00 & 0.05 & -0.28 & -0.57 \\
Private Equity (PE) & 3.47 & 4.52 & 0.37 & -0.08 & 0.48 & 0.52 & 0.18 & 0.16 & 0.17 & 0.05 & 1.00 & 0.04 & 0.05 \\
Rates Vol (RV) & 1.43 & 5.20 & -0.29 & 0.52 & -0.22 & -0.18 & -0.25 & -0.15 & -0.33 & -0.28 & 0.04 & 1.00 & 0.50 \\
Fx & 0.00 & 6.35 & -0.41 & 0.19 & -0.44 & -0.44 & -0.58 & -0.31 & -0.33 & -0.57 & 0.05 & 0.50 & 1.00 \\
\bottomrule
\end{tabular}}
\end{table}
\FloatBarrier

\begin{table}[!htbp]
\centering\small
\caption{Supplied premiums. Annualized contributions to the gross gate-on minus gate-off difference (percentage points). Brackets give pointwise 95\% joint-calendar stationary-bootstrap intervals, conditional on the displayed rankings and signs. The totals include all ETFs.}\label{tab:r2-onames-supplied}
\setlength{\tabcolsep}{4pt}
\fitwidth{\begin{tabular}{rlll}\toprule
Rank & Conservative & Balanced & Growth \\
\midrule
\multicolumn{4}{l}{\textit{Largest positive contributions}} \\
1 & SOXX +0.418 [+0.077,+0.816] & SOXX +0.596 [+0.079,+1.298] & SOXX +0.347 [-0.028,+0.825] \\
2 & DXJ +0.389 [+0.092,+0.809] & DXJ +0.572 [+0.155,+1.155] & SIVR +0.274 [-0.094,+0.823] \\
3 & SKYY +0.342 [+0.019,+0.762] & SKYY +0.566 [+0.144,+1.129] & URA +0.264 [+0.042,+0.543] \\
4 & URA +0.282 [+0.035,+0.608] & URA +0.258 [+0.034,+0.559] & KBWB +0.253 [-0.055,+0.703] \\
5 & GDX +0.249 [-0.032,+0.664] & IGV +0.252 [+0.047,+0.527] & SMH +0.252 [+0.058,+0.519] \\
6 & SMH +0.205 [+0.002,+0.530] & KBWB +0.212 [-0.069,+0.633] & IGV +0.252 [+0.059,+0.508] \\
7 & IEF +0.186 [-0.001,+0.409] & SIVR +0.201 [-0.102,+0.649] & DXJ +0.234 [+0.051,+0.493] \\
8 & XBI +0.182 [-0.062,+0.430] & SMH +0.173 [-0.007,+0.455] & SKYY +0.211 [+0.040,+0.421] \\
9 & KBWB +0.125 [-0.033,+0.377] & XLP +0.141 [-0.042,+0.360] & XLF +0.180 [-0.136,+0.527] \\
10 & IGV +0.121 [+0.018,+0.258] & QQQ +0.138 [-0.132,+0.495] & EUFN +0.178 [-0.217,+0.541] \\
\multicolumn{4}{l}{\textit{Largest negative contributions}} \\
1 & VGLT -0.189 [-0.521,+0.118] & DBEF -0.467 [-0.802,-0.168] & VXF -0.359 [-0.797,-0.019] \\
2 & SIL -0.186 [-0.548,+0.058] & XLB -0.273 [-0.718,+0.050] & IUSG -0.301 [-0.718,+0.012] \\
3 & XLB -0.164 [-0.413,+0.015] & IUSG -0.262 [-0.621,+0.003] & XLB -0.231 [-0.536,-0.013] \\
4 & IYW -0.140 [-0.324,-0.001] & CWB -0.259 [-0.635,+0.001] & IHI -0.204 [-0.444,-0.022] \\
5 & IJT -0.122 [-0.333,+0.032] & IVW -0.196 [-0.391,-0.036] & VOOG -0.189 [-0.442,-0.014] \\
6 & CWB -0.120 [-0.252,+0.008] & VOOG -0.166 [-0.375,-0.022] & IVW -0.179 [-0.369,-0.024] \\
7 & EMB -0.107 [-0.273,+0.031] & IYF -0.154 [-0.377,+0.027] & SGOL -0.156 [-0.328,-0.015] \\
8 & VCIT -0.104 [-0.260,+0.013] & SGOL -0.140 [-0.328,+0.004] & GRID -0.147 [-0.380,+0.015] \\
9 & FTCS -0.102 [-0.365,+0.129] & EDV -0.129 [-0.445,+0.121] & IYF -0.131 [-0.327,+0.011] \\
10 & GVI -0.101 [-0.217,-0.005] & IHI -0.119 [-0.294,+0.008] & FTCS -0.106 [-0.403,+0.155] \\
\midrule
Positive & +3.367 [+2.190,+4.621] & +4.552 [+2.606,+6.546] & +4.157 [+2.178,+6.281] \\
Negative & -2.582 [-3.581,-1.635] & -3.731 [-5.474,-2.118] & -3.254 [-5.204,-1.485] \\
Gross & +0.786 [+0.140,+1.442] & +0.822 [-0.042,+1.685] & +0.903 [-0.012,+1.787] \\
\bottomrule\end{tabular}}
\end{table}
\FloatBarrier
\section{Evidence and reproduction boundary}\label{app:reproduction-status}
The empirical tables use the 3,200 common-sign simulations, the separate
800-dataset heterogeneous study and the 116-origin allocation study. The replication
inventory records the calibration, seeds, comparator inventory, financial
protocol, Python environments and source snapshots. The exercise is not
an independent holdout study or a claim of preregistration.

Saved outputs preserve the information needed to rebuild losses and
portfolios: final coefficients, scalar fold scores, selected penalties,
gates, per-asset losses, forecasts, targets and separate calendar NAVs.
Intermediate candidate coefficients and duplicate training matrices are
recomputable from the saved code and raw inputs. Completeness, chronology,
finite results, stationarity, feasibility and independent new-path cash
accounting are checked. Failures are not silently omitted and numerical
warnings remain disclosed in the associated computation report.

We ran the common-sign study and allocation backtest under recorded Python environments, source snapshots,
seeds, tuning grids and financial protocols, and we retain final
coefficients, fold scores, losses, forecasts, targets and calendar NAVs
for all 3,200 Monte Carlo datasets and all 116 backtest origins. Every
Monte Carlo fit passed the stationarity and feasibility tolerances of its
solver, and an independent scalar implementation reproduces the per-unit
reductions, regime tables and paired summaries. Every portfolio passed its
constraint, band and tracking-error certification, and an independent
units-and-cash ledger reproduces the NAV paths to $7.958\times10^{-13}$
together with the 20-basis-point cost identity. The original common-sign
study and baseline backtest recorded zero numerical warnings. The later
PE-zero sensitivity recorded 212 solver accuracy warnings among 696 fits.
All fits passed the stationarity check. Independent accounting verified its
360 strategy paths and 36 benchmark paths to within $9\times10^{-13}$ in NAV.
Candidate fits were not retained, so the per-fold
selection of the Monte Carlo study is certified by recomputing its saved
fold scores rather than by an independent refit. The method, the reference
theory and the forecast-loss formulation were developed after earlier
exploratory results on the same data. The Monte Carlo design, its
comparator set and the original 58 backtest scenarios were specified
before the corresponding runs. The pooled-slope backtest extension was
specified after the original backtest results were available.
The limit theorem of Section~\ref{sec:transfer} of the article, its
numerical check in Section~\ref{app:limit-check} and the sampling
inference of Table~\ref{tab:cma-inference} were added after the original
runs. The pooled-slope extension reproduced the parent training dates, cluster labels
and premium vectors at every origin, and all 36 benchmark NAV paths
matched exactly. The 36 extension panels each contain 106 month-end NAVs.
The first 18 inference rows were identical when the six extension
contrasts were added. Independent calculations from the saved panels
reproduced its 24 baseline and pooled-slope point estimates, HAC statistics and tracking errors to
six decimal places.

The heterogeneous study retains its generator, 800 seed--condition records,
7,200 fitted loss records and a full audit panel for the first seed in each
condition. The six original methods reproduce their first 40 seed-level
losses to numerical precision. Independent calculations recover all nine
methods' component and total forecast losses on the four audit panels.
Conic fits checked the four matched HCGL objectives, and a bounded
least-squares solver checked both zero-penalty fits for the first seed
in each of the twelve stable conditions. The numerical companion tables
give the seed losses, paired contrasts and all twelve crossover means.

The matched single-factor extension adds 1,600 final fits on the same 800
heterogeneous datasets. At their saved tuning selections, the original
7,200 fits reproduce their recorded losses. The reduced-rank comparison adds 3,200 selected fits. The joint-risk check
uses 2,400 saved zero-penalty contrasts across twelve stable conditions.
The calibrated limit experiment uses 244,000 replications. The holdings
accounting uses 36 saved calendar panels and both premium rules.

The reference-theory and fixed-design precision illustrations are separate
analytical diagnostics, not evidence of empirical outperformance. The
compact review materials and retained full final-fit outputs are listed
separately in the replication inventory. The planned archive and access
conditions for supplied market inputs are described in the main paper's
data and code availability statement.

\end{document}